\documentclass[a4paper,USenglish,cleveref, autoref, thm-restate]{lipics-v2021}

\pdfoutput=1 \hideLIPIcs

\title{A Polynomial-Time Algorithm for 2-SEFE}

\author{Simon D. Fink}{TU Wien, Austria}{sfink@ac.tuwien.ac.at}{https://orcid.org/0000-0002-2754-1195}{}

\author{Matthias Pfretzschner}{University of Passau, Germany}{pfretzschner@fim.uni-passau.de}{https://orcid.org/0000-0002-5378-1694}{}

\author{Ignaz Rutter}{University of Passau, Germany}{rutter@fim.uni-passau.de}{https://orcid.org/0000-0002-3794-4406}{}

\authorrunning{S.\ D.\ Fink, M.\ Pfretzschner, and I.\ Rutter} 

\Copyright{Simon D. Fink, Matthias Pfretzschner, and Ignaz Rutter} 



\category{} 

\relatedversion{}

\acknowledgements{
We acknowledge the use of Claude (Anthropic) for assistance with the write-up and producing many of the figures.
However, we emphasize that the algorithm itself was developed by the authors.
In a Master's thesis~\cite[Chapters~7 and~8]{Pfretzschner22}, one of the authors solved restricted cases of \SEFE using the same approach, i.e., by encoding partial constraints into \SyncPlan and establishing invariants that allow solving the resulting instances.
Over the last few years, this approach and its invariants have been gradually refined to handle the general case.}

\nolinenumbers 

\usepackage{tikz}
\usetikzlibrary{positioning,arrows.meta}
\usepackage{xspace}
\usepackage[shortlabels]{enumitem}
\usepackage{todonotes}
\usepackage{mathtools}
\usepackage{csquotes}
\usepackage{booktabs}
\usepackage{cleveref}
\newtheorem{invariant}{Invariant}
\Crefname{invariant}{Invariant}{Invariants}
\Crefname{observation}{Observation}{Observations}

\newcommand{\CCRl}{\textnormal{\textsc{Consistent Constrained Rotations}}\xspace}
\newcommand{\CCR}{\textnormal{\textsc{CCR}}\xspace}
\newcommand{\CRCFl}{\textnormal{\textsc{Consistent Rotations with Common Faces}}\xspace}
\newcommand{\CRCF}{\textnormal{\textsc{CRCF}}\xspace}
\let\origtexttt\texttt
\renewcommand{\texttt}[1]{\textup{\origtexttt{#1}}}

\newcommand{\SEFE}{\textnormal{\textsc{2-SEFE}}\xspace}
\newcommand{\SyncPlan}{\textnormal{\textsc{Synchronized Planarity}}\xspace}
\newcommand{\CSyncPlan}{\textnormal{\textsc{Constrained \SyncPlan}}\xspace}
\newcommand{\SEFEl}{\textnormal{\textsc{Simultaneous Embedding With Fixed Edges}}\xspace}

\newcommand{\mc}{\mathcal}
\newcommand{\excl}[2]{\ensuremath{#1_{#2}}\xspace}
\newcommand{\G}[1]{\excl{G}{#1}}
\newcommand{\GU}{\excl{G}{\cup}}
\newcommand{\GI}{\excl{G}{\cap}}

\newcommand{\CSyncPlanShort}{\textnormal{\textsc{CSyncPlan}}\xspace}
\newcommand{\cspi}{\ensuremath{(H, \psi, \mathcal P, \mathcal C, \mathcal X)}\xspace}
\newcommand{\acspi}{\ensuremath{(\mathcal I, \mathcal B)}\xspace}

\newcommand{\Emb}{\ensuremath{\mc E}\xspace}
\newcommand{\Embx}[1]{\excl{\Emb}{#1}}
\newcommand{\EmbU}{\excl{\Emb}{\cup}}
\newcommand{\EmbI}{\excl{\Emb}{\cap}}

\begin{document}

\maketitle

\begin{abstract}
  Given two planar graphs \G1 and \G2 on the same vertex set, the problem \SEFEl (\SEFE) asks whether \G1 and \G2 admit planar drawings that coincide on their shared graph, i.e., on the edges that belong to both graphs.
  We show that \SEFE can be solved in polynomial time. This settles a central question in graph drawing that has been open for two decades.
\end{abstract}

\section{Introduction}
\label{sec:intro}

\begin{figure}
  \centering
  \begin{subfigure}[b]{0.3\textwidth}
    \centering
    \includegraphics[page=1]{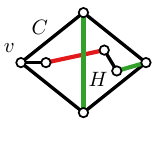}
    \caption{}
  \end{subfigure}

  \begin{subfigure}[b]{0.46\textwidth}
    \centering
    \includegraphics[page=2]{figures/sefeIntro}
    \caption{}
  \end{subfigure}
  \hfill
  \begin{subfigure}[b]{0.48\textwidth}
    \centering
    \includegraphics[page=3]{figures/sefeIntro}
    \caption{}
  \end{subfigure}
  \caption{Two graphs \G1 and \G2 whose shared graph consists of two connected components, the cycle $C$ with a pendant edge at $v$ and the edge $H$.
    Here and in the following figures, shared edges are black, and edges exclusive to \G1 and \G2 are red and green, respectively.
    \textbf{(a)}~A simultaneous drawing of \G1 and \G2, in which red and green edges may cross.
    \textbf{(b)}~Planar embeddings of \G1 and \G2 with inconsistent edge orderings, as the shared edges incident to $v$ appear in different cyclic orders.
    \textbf{(c)}~Planar embeddings with inconsistent relative positions, as $H$ lies inside $C$ in \G1 but outside $C$ in \G2.}
  \label{fig:intro}
\end{figure}

Let $\G1 = (V, E_1)$ and $\G2 = (V, E_2)$ be two planar graphs on the same vertex set.
A \emph{simultaneous drawing} of \G1 and \G2 consists of planar drawings of \G1 and \G2 that coincide on their \emph{shared graph} $\GI = (V, E_1 \cap E_2)$, i.e., every vertex is mapped to the same point and every shared edge is mapped to the same curve in both drawings; see \Cref{fig:intro}(a).
The problem \SEFEl (\SEFE) asks whether two given graphs admit a simultaneous drawing.
As the shared graph is drawn identically, a simultaneous drawing preserves the mental map of a viewer who switches between the two graphs.
This is useful, for example, for visualizing two snapshots of a network that changes over time.
The problem naturally generalizes to $k$ graphs, where every edge must be drawn the same in all drawings of graphs that contain it, and the \emph{sunflower} case requires that every two of the graphs have the same intersection; see the surveys~\cite{Blasius13,Rutter20} for an overview.
For $k \geq 3$, the problem is NP-complete~\cite{Gassner06}, even in the sunflower case~\cite{Angelini15}.
On the positive side, the sunflower case admits FPT-algorithms for several parameter combinations~\cite{FinkPR23,DepianFFGPR25,DepianFFGPR26}.

\begin{figure}[t]
  \centering
  \includegraphics{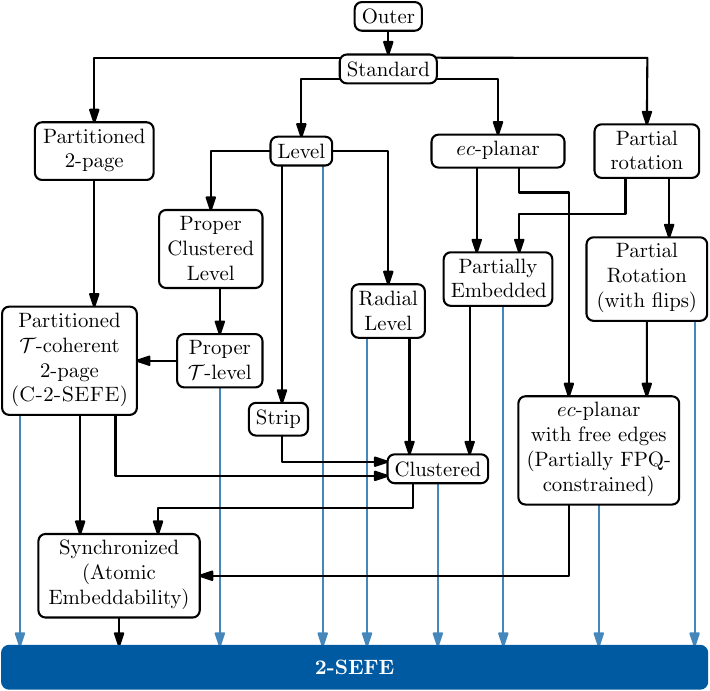}
  \caption{Constrained planarity problems that reduce to \SEFE, based on the overviews of Schaefer~\cite{Schaefer13}, Da Lozzo~\cite{DaLozzo15}, and Fink~\cite{Fink24}.
    An arrow from a problem~$A$ to a problem~$B$ indicates that $A$ reduces to $B$ in polynomial time, and C-\SEFE denotes \SEFE with a connected shared graph.
    Blue arrows are the direct reductions to \SEFE shown in the overview of Schaefer~\cite{Schaefer13}.}
  \label{fig:hierarchy}
\end{figure}

For two graphs, however, the complexity of the problem has been one of the central open questions in graph drawing for two decades~\cite{Blasius13,Rutter20}.
The interest in \SEFE goes beyond simultaneous drawings, as a wide range of well-known constrained planarity problems reduces to it; see \Cref{fig:hierarchy}.
The overview of Schaefer~\cite{Schaefer13} already shows direct reductions to \SEFE from eight such problems, among them Level Planarity, Clustered Planarity, and Partially Embedded Planarity, which makes \SEFE a convenient common target for reductions and places it at the bottom of a whole hierarchy of planarity variants.
Schaefer's aim was a unified theory of planarity variants based on the Hanani--Tutte theorem, which characterizes planar graphs via drawings in which no two independent edges cross an odd number of times.
For \SEFE, he conjectured the analogous characterization via drawings of the union graph in which no two independent edges of the same graph cross an odd number of times, which would yield a polynomial-time algorithm.
He proved this conjecture if every connected component of the shared graph is biconnected or has maximum degree~3.
However, the Hanani--Tutte theorem does not extend in a straightforward way to clustered graphs with three or more clusters~\cite{FulekKMP15}, which casts doubt on whether this approach can succeed for \SEFE in general.

By now, every other problem of the hierarchy is nevertheless known to be solvable in polynomial time, where the last cases were settled via Atomic Embeddability~\cite{Fulek20} and \SyncPlan~\cite{Blaesius23}.
As \SyncPlan in turn reduces to \SEFE~\cite{Fink24}, this leaves \SEFE as the most general problem of this hierarchy, and as the only one whose complexity remained open.

The search for an algorithm has motivated several techniques for constrained planarity, such as Simultaneous PQ-Ordering~\cite{Blaesius16} and \SyncPlan, but so far, only restricted cases of \SEFE are known to be solvable in polynomial time.
Apart from the results of Schaefer, most of these cases are handled with the \emph{constraint-based} approach~\cite{Rutter20}, which we also follow.
It builds on the following characterization by Jünger and Schulz~\cite{Juenger09}.
Two graphs admit a simultaneous drawing if and only if they admit planar embeddings with \emph{consistent edge orderings}, i.e., every vertex has the same cyclic order of its incident shared edges in both embeddings, and \emph{consistent relative positions}, i.e., every connected component of the shared graph lies in the same face of every other connected component of the shared graph in both embeddings; see \Cref{fig:intro}(b) and~(c).

These two requirements are of a different nature.
Consistent edge orderings are a local requirement, in the sense that they can be checked for each vertex individually.
In contrast, consistent relative positions are a global requirement, as the position of one shared component relative to another depends on the embedding of large parts of both graphs.
Moreover, the faces of a shared component are not fixed, but depend on its edge orderings, such that the two requirements cannot be treated independently~\cite{BlasiusKR18}.

Most constraint-based algorithms only address one of these two requirements.
If the shared graph is connected, relative positions are trivially consistent, and only consistent edge orderings must be ensured.
For this case, linear-time algorithms are known if the shared graph is biconnected~\cite{Angelini12,Haeupler13}, and Bläsius and Rutter~\cite{Blaesius16} give a quadratic-time algorithm if the shared graph is only connected, but \G1 and \G2 are biconnected.
Fulek and Tóth~\cite{Fulek20} were the first to solve the case of a connected shared graph in polynomial time, by combining their algorithm for Atomic Embeddability with a reduction of Angelini and Da Lozzo~\cite{AngeliniD16}.
Bläsius, Fink, and Rutter~\cite{Blaesius23} improved the running time to quadratic by a reduction to \SyncPlan.
Roughly speaking, an instance of \SyncPlan consists of a graph in which prescribed pairs of vertices must have consistent rotations under given bijections between their incident edges, and groups of vertices whose rotations are fixed up to reversal must be flipped consistently.
For a disconnected shared graph, Bläsius and Rutter~\cite{Blaesius15} handle consistent relative positions if the edge orderings are trivial or fixed, i.e., if the shared graph consists of disjoint cycles or of connected components with fixed planar embeddings.
To the best of our knowledge, the only constraint-based algorithm that combines both requirements is due to Bläsius, Karrer, and Rutter~\cite{BlasiusKR18}, and it requires in particular that, for every P-node of the SPQR-tree of a block of \G1 or \G2, at most three of its virtual edges contain shared edges incident to the same pole.
In summary, consistent edge orderings and consistent relative positions can each be handled in isolation, but all results that handle both are limited to restricted cases.

\subparagraph{Contribution.}
In this work, we settle the complexity of \SEFE by showing that it can be solved in polynomial time.
\begin{restatable}{theorem}{thmSefeCubic}
  \label{thm:sefeCubic}
  \SEFE can be solved in $O(n^3)$ time, where $n$ denotes the number of vertices of the given instance.
\end{restatable}
As all problems of \Cref{fig:hierarchy} reduce to \SEFE, this yields a single polynomial-time algorithm for the whole hierarchy, which reaches one of the goals of the unified theory that Schaefer~\cite{Schaefer13} aimed at, albeit in a different way.
To prove \Cref{thm:sefeCubic}, we extend the approach of Bläsius, Fink, and Rutter~\cite{Blaesius23} for a connected shared graph by also encoding consistent relative positions into \SyncPlan.
The key idea is to express relative positions as partial constraints on the edge orderings, i.e., as constraints on the rotations of single vertices that only concern some of their incident edges.
The global nature of relative positions is then captured by synchronizing the partial constraints at different vertices.
Making this work requires a set of carefully designed invariants, which we motivate in the following overview of our approach.

\subsection{Technical Overview}
\label{sec:overview}
We start by describing the algorithm for \SyncPlan by Bläsius et al.~\cite{Blaesius23} and how we use it for \SEFE.
All claims are made precise in the subsequent sections, to which we refer throughout.

\begin{figure}[t]
  \centering
  \begin{subfigure}[b]{\textwidth}
    \centering
    \includegraphics[page=1]{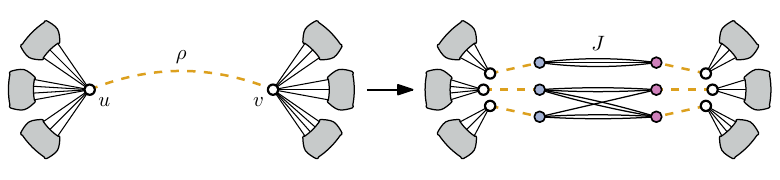}
    \caption{}
  \end{subfigure}

  \begin{subfigure}[b]{\textwidth}
    \centering
    \includegraphics[page=2]{figures/syncPlanOverview}
    \caption{}
  \end{subfigure}

  \begin{subfigure}[b]{0.32\textwidth}
    \centering
    \includegraphics{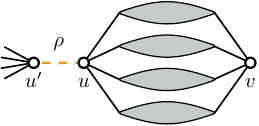}
    \caption{}
  \end{subfigure}
  \hfill
  \begin{subfigure}[b]{0.23\textwidth}
    \centering
    \includegraphics{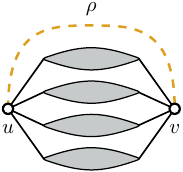}
    \caption{}
  \end{subfigure}
  \hfill
  \begin{subfigure}[b]{0.41\textwidth}
    \centering
    \includegraphics{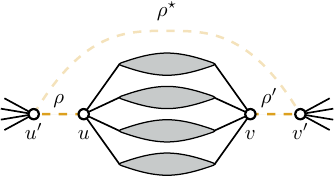}
    \caption{}
  \end{subfigure}
  \caption{The main operations of the algorithm for \SyncPlan~\cite{Blaesius23}, where the shaded regions are split components.
    Here and in the following figures, pipes are orange dashed curves that map the edges at their two endpoints to each other in the same order from top to bottom.
    \textbf{(a)}~\texttt{EncapsulateAndJoin}, where $J$ has two connected components.
    \textbf{(b)}~\texttt{PropagatePQ}, where, on the right, the green disks contain the two copies $T_u$ and $T_v$ of the embedding tree, and the flips of the two purple and of the two yellow C-vertices are synchronized.
    \textbf{(c)--(e)}~The terminal, the toroidal, and the transitive case of \texttt{SimplifyMatching}, where the new pipe $\rho^\star$ is drawn transparently.}
  \label{fig:syncPlanOverview}
\end{figure}

\subparagraph{Synchronized Planarity.}
An instance of \SyncPlan consists of a graph together with \emph{pipes}, which match pairs of vertices and require their rotations to correspond to each other under a given bijection of their incident edges.
Moreover, the rotations of \emph{C-vertices} are fixed up to reversal, where the reversals of given groups of C-vertices are synchronized, i.e., either all or none of them are reversed.
The algorithm of Bläsius et al.~\cite{Blaesius23} removes the pipes one by one, mainly using the three operations \texttt{EncapsulateAndJoin}, \texttt{PropagatePQ}, and \texttt{SimplifyMatching}; see \Cref{fig:syncPlanOverview}.
\texttt{EncapsulateAndJoin} removes a pipe that matches two cutvertices $u$ and $v$.
It splits $u$ and $v$ along their split components and matches the resulting vertices by new pipes with the vertices of a bipartite graph $J$ that mimics the original pipe; see \Cref{fig:syncPlanOverview}(a).
To describe sets of rotations, we use \emph{PC-trees}, which represent the cyclic orders of their leaves that satisfy certain consecutivity constraints, where the edges incident to a \emph{P-node} can be permuted arbitrarily, whereas those incident to a \emph{C-node} are fixed up to reversal, i.e., up to a \emph{flip}.
\texttt{PropagatePQ} removes a pipe at a block-vertex $u$ whose rotation is restricted by the planarity of its block.
It replaces $u$ by a copy of its \emph{embedding tree}, i.e., a PC-tree that represents its possible rotations, and the other endpoint of the pipe by a mirrored copy.
The corresponding P-nodes of the two copies are then matched by new pipes, and the flips of the corresponding C-nodes are synchronized; see \Cref{fig:syncPlanOverview}(b).
\texttt{SimplifyMatching} removes a pipe at a block-vertex $u$ whose embedding tree is trivial, i.e., the rotation of $u$ is not restricted by the planarity of its block; see \Cref{fig:syncPlanOverview}(c)--(e).
Then $u$ is one of the two poles of a parallel structure, where every edge incident to $u$ lies in a different split component, and we denote the other pole by $v$.
In the \emph{terminal} case, $v$ is unmatched, and the pipe is removed, as every rotation of $u$ can be realized by reordering the split components of the parallel.
In the \emph{toroidal} case, the pipe matches $u$ and $v$, and it is removed after checking that it can be satisfied.
In the \emph{transitive} case, $v$ is matched by a second pipe, and the two pipes are replaced by a single pipe between their other endpoints.

A potential function bounds the number of operations by $O(m)$, and an instance without pipes is solved via 2-SAT, as it then only remains to choose the flips of the C-vertices consistently with their synchronizations and with the flips of the triconnected components that contain them.

\begin{figure}[t]
  \centering
  \begin{subfigure}[b]{0.3\textwidth}
    \centering
    \includegraphics[page=1]{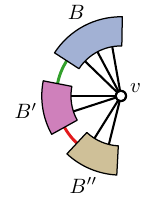}
    \caption{}
  \end{subfigure}
  \hfill
  \begin{subfigure}[b]{0.62\textwidth}
    \centering
    \includegraphics[page=2]{figures/blockRepsOverview}
    \caption{}
  \end{subfigure}

  \begin{subfigure}[b]{\textwidth}
    \centering
    \includegraphics[page=3]{figures/blockRepsOverview}
    \caption{}
  \end{subfigure}
  \caption{Block representatives at a vertex $v$.
    \textbf{(a)}~A \SEFE instance with a vertex $v$ incident to shared blocks $B$, $B'$, and $B''$.
    \textbf{(b)}~The copies $\kappa_1(v)$ and $\kappa_2(v)$ of $v$ in the copy of \G1 (left) and in the mirrored copy of \G2 (right), which are matched by a pipe.
    Each block representative consists of the edges of one of these blocks and has its color.
    Here and in the following figures, we draw every block representative as a colored arc around its vertex that crosses exactly its edges.
    The exclusive edges merge shared blocks into common split components (gray), such that only the block representatives distinguish them.
    \textbf{(c)}~The instance after applying \texttt{EncapsulateAndJoin} to this pipe and \texttt{PropagatePQ} to the new pipe at the split component that contains $B$ and $B'$, whose endpoints are replaced by copies of an embedding tree (green disks).
    At every matched vertex, the block representatives still indicate which edges stem from the same shared block, where representatives with a single edge are dropped.}
  \label{fig:blockRepsOverview}
\end{figure}

\subparagraph{Our approach.}
Similar to the reduction by Bläsius et al.\ for a connected shared graph~\cite{Blaesius23}, an instance of \SEFE yields an instance of \SyncPlan that consists of a copy of \G1 and a copy of \G2, where pipes between the copies of the vertices ensure consistent edge orderings; see \Cref{fig:blockRepsOverview}(a) and~(b).
We express consistent relative positions by \emph{partial constraints}, i.e., PC-trees whose leaves are some of the edges incident to a vertex, which we attach to the pipes.
As relative positions are not a local property of single vertices, partial constraints at different vertices have to communicate.
To this end, we synchronize the flips of their C-nodes as for C-vertices, and we add \emph{P-node synchronizations}, which, similar to pipes, require the rotations of two P-nodes to correspond to each other under a given bijection.
The resulting problem \CSyncPlan (\CSyncPlanShort, \Cref{sec:csp}) is NP-complete in general, and the main challenge is to restrict the partial constraints such that the operations of the \SyncPlan algorithm remain applicable.

We present the remaining steps in reverse order, as the requirements of the later steps motivate the earlier ones.
We first describe how partial constraints affect the operations of the \SyncPlan algorithm and which problems arise.
In light of these problems, we then describe the invariants that we need to overcome them.
Finally, we describe how we preprocess the instance such that it initially satisfies these invariants.

\subparagraph{Obstacles.}
To handle partial constraints, we have to extend the three operations of the \SyncPlan algorithm accordingly.
Consider a pipe at a vertex $u$ where one of the operations is applicable, as in \Cref{fig:syncPlanOverview}.
\texttt{PropagatePQ} is comparatively easy.
It breaks down every partial constraint of the removed pipe into partial constraints at the copies of the inner nodes of the embedding tree, where only updating P-node synchronizations requires some care.
The difficulties lie in three places, namely in \texttt{EncapsulateAndJoin} and in the terminal and the toroidal case of \texttt{SimplifyMatching}.

In \texttt{EncapsulateAndJoin}, a partial constraint whose leaves belong to several split components falls apart, as none of the new pipes sees all of its leaves.
This is a fundamental obstacle if $J$ is disconnected (as in \Cref{fig:syncPlanOverview}(a)), since such a constraint restricts how the split components are arranged around $u$.
This arrangement then depends on how the connected components of $J$ are placed relative to each other, which is not reflected in the rotation of any vertex and can thus not be expressed by partial constraints at all.

In the terminal case of \texttt{SimplifyMatching}, the pipe can no longer simply be removed, as the rotation of $u$ also has to satisfy all partial constraints of the pipe.
Even deciding whether such a rotation exists is NP-complete in general, as already the partial constraints at a single vertex with an unconstrained rotation can encode \textsc{Betweenness} (\Cref{lm:ccrHard}).
In the toroidal case, the parallel and the pipe together induce a permutation $\pi$ of the edges incident to $u$, and a rotation of $u$ satisfies the pipe if and only if it is invariant under $\pi$.
Without partial constraints, the pipe can be removed as soon as some $\pi$-invariant rotation exists, which is the case if and only if all cycles of $\pi$ have the same length, as the rotation of $u$ does not affect the rest of the instance.
With partial constraints, we need a $\pi$-invariant rotation that also satisfies them, which, roughly speaking, asks for cyclic orders with prescribed consecutive sets under a symmetry.
Moreover, the rotation of $u$ then does affect the rest of the instance, as the nodes of its partial constraints may be synchronized with those of other partial constraints.

In contrast, in the transitive case, the partial constraints can simply be moved across the parallel.
Repeated transitive cases thus shorten chains of pipes that are linked by parallels, and the toroidal case arises when such a chain closes up into a cycle.

\subparagraph{The invariants.}
To overcome these obstacles, we identify a set of \emph{invariants}, i.e., properties that hold for the \CSyncPlanShort instance obtained from \SEFE, that are designed to control the problematic situations above, and that every operation maintains.
Hence, all instances that the algorithm encounters belong to a tractable slice of \CSyncPlanShort.
At the beginning, the instance carries a lot of information that is specific to \SEFE, which gets lost as the operations modify the graph.
Most importantly, we need to know which edges at a vertex stem from the same non-trivial shared block of the original instance, i.e., from a shared block that is not a single edge.
We therefore annotate every pipe with \emph{block representatives}, i.e., sets of edges at its endpoints that keep track of this information, and we formulate the invariants in terms of them (\Cref{sec:invariants}).
Initially, every non-trivial shared block incident to a vertex $v$ yields the set of its edges incident to $v$ as a block representative at both copies of $v$, and the operations update the block representatives accordingly; see \Cref{fig:blockRepsOverview}.

\Cref{tab:invariants} lists all invariants in the order of \Cref{sec:invariants}, together with what they are needed for, and we now briefly discuss them in this order.

\begin{table}[t]
  \centering
  \footnotesize
  \renewcommand{\arraystretch}{1.25}
  \begin{tabularx}{\textwidth}{@{}>{\raggedright\arraybackslash}p{2.7cm}>{\raggedright\arraybackslash}X>{\raggedright\arraybackslash}X@{}}
    \toprule
    Invariant & Intuition & Purpose \\
    \midrule
    \ref{inv:singleBlock}~(single block) & A block representative lies in a single split component of its vertex. & Tracking block representatives in \texttt{SimplifyMatching} and \texttt{PropagatePQ}, and confining partial constraints in \texttt{EncapsulateAndJoin}. \\ \addlinespace
    \ref{inv:partialConstraints}~(block-local constraints) & The leaves of a partial constraint are a block representative and at most one further edge. & Only one edge per partial constraint has to be exchanged or dropped in \texttt{EncapsulateAndJoin} and in the toroidal case, and the number of partial constraints stays polynomial. \\ \addlinespace
    \ref{inv:pipestructure}~(pipe structure) & Both endpoints of a pipe have at most one block representative, possibly only after \texttt{PropagatePQ}, or they are cutvertices whose split components tie all edges of the pipe together. & A single block representative in the toroidal case, and confining partial constraints in \texttt{EncapsulateAndJoin}. \\ \addlinespace
    \ref{inv:terminal}~(terminal) & Parallels have zero or two matched poles. & No terminal case in \texttt{SimplifyMatching}. \\ \addlinespace
    \ref{inv:parallelBlocks}~(parallel blocks) & A block representative spread over a parallel is mirrored at the other pole. & Moving partial constraints across parallels in \texttt{SimplifyMatching} while preserving \Cref{inv:partialConstraints}. \\ \addlinespace
    \ref{inv:sync}~(block-local synchronizations) & P-node synchronizations only fix the position of the further edge. & Updating P-node synchronizations in \texttt{PropagatePQ}, and dropping them in \texttt{SimplifyMatching} and \texttt{EncapsulateAndJoin}. \\ \addlinespace
    \ref{inv:toroidal}~(toroidal) & If a block representative has edges in more than two strands of a circular rope, the closing pipe maps some strand to itself. & Solving the toroidal case of \texttt{SimplifyMatching}. \\
    \bottomrule
  \end{tabularx}
  \caption{Overview of the invariants.}
  \label{tab:invariants}
\end{table}

\Cref{inv:singleBlock} (single block) states that every block representative lies in a single split component of its vertex, as the edges of a shared block do, which allows us to track the block representatives through the operations.

\Cref{inv:partialConstraints} (block-local constraints) states that the leaves of every partial constraint are the edges of a block representative and at most one further edge. This keeps the partial constraints simple and their number polynomial.

\Cref{inv:pipestructure} (pipe structure) distinguishes three cases, which provide the structure for pipes that the operations need.
The toroidal case and \texttt{EncapsulateAndJoin} rely on the first case, where both endpoints of a pipe have at most one block representative.
As this does not hold initially, the second case only requires that one endpoint is a block-vertex at which no two block representatives are spread over several split components of a common parallel.
This suffices, as such a block-vertex has at most one block representative if its embedding tree is trivial, and otherwise, applying \texttt{PropagatePQ} to it yields only pipes that satisfy the first case.
The third case covers pipes between two cutvertices that do not satisfy the first case.
No operation creates such pipes, so they all stem from the initial instance.
For such a pipe, the split components of both endpoints together tie all edges of the pipe to each other (see \Cref{fig:pipeEquivalenceA}), which ensures that the bipartite graph $J$ of \texttt{EncapsulateAndJoin} is connected.
Each of the first and the third case, together with \Cref{inv:singleBlock,inv:partialConstraints}, allows us to confine every partial constraint of a pipe before applying \texttt{EncapsulateAndJoin}, i.e., to replace it by an equivalent constraint whose leaves belong to a single split component, which resolves the obstacle above.
In the first case, $J$ may still be disconnected, but a partial constraint then reaches into another connected component of $J$ at most with its further edge, whose position can be chosen freely, so that we can drop it from the constraint.

\Cref{inv:terminal} (terminal) states that the poles of a parallel are either both matched or both unmatched, which rules out the problematic terminal case.

\Cref{inv:parallelBlocks} (parallel blocks) states that a block representative that is spread over several split components of a parallel is mirrored by a block representative at the other pole, which allows us to move partial constraints across the parallel in the transitive case without violating~\Cref{inv:partialConstraints}.

\Cref{inv:sync} (block-local synchronizations) states that every P-node synchronization only decides where the further edge of a partial constraint goes, while the remaining order is already enforced by the partial constraints and planarity; see \Cref{fig:encodingGap}.
This allows us to update the P-node synchronizations in \texttt{PropagatePQ} and to drop them in certain cases.

\begin{figure}
  \centering
  \includegraphics{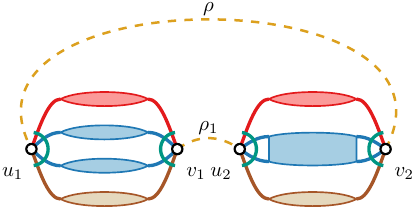}
  \caption{A circular rope with the pairs $\{u_1, v_1\}$ and $\{u_2, v_2\}$, which are linked by the pipe $\rho_1$ and closed up by the pipe $\rho$.
    The shaded regions are split components of these pairs, colored by the strands that they belong to.
    The two blue split components of the first pair belong to the same strand, as $\rho_1$ maps their edges into a common split component of the second pair.
    The block representative at $u_1$ thus has edges in four split components, but in three strands, and $\rho$ maps, e.g., the brown strand to itself.}
  \label{fig:ropeOverview}
\end{figure}

Finally, \Cref{inv:toroidal} (toroidal) handles the toroidal case, which requires some more preparation.
Here, we want to ensure that $\pi$ is the identity whenever the pipe has a partial constraint with a large block representative.
To capture potential toroidal cases throughout the algorithm, we use \emph{ropes}, i.e., chains of vertex pairs that are linked by pipes, which are \emph{circular} if they close up into a cycle (\Cref{sec:ropes}).
Roughly speaking, following the split components of these pairs along the pipes yields the \emph{strands} of the rope.
\Cref{inv:toroidal} states that, if a block representative has edges in more than two strands of a circular rope, the closing pipe maps some strand to itself; see \Cref{fig:ropeOverview}.
In the toroidal case, the two poles of the parallel form the single pair of a circular rope that the pipe closes up, and every edge incident to $u$ lies in a strand of its own.
A block representative with at least three edges then has edges in more than two strands.
By \Cref{inv:toroidal}, the pipe maps some strand to itself, i.e., $\pi$ has a fixpoint.
Since all cycles of $\pi$ have the same length in a yes-instance, $\pi$ is the identity.
Every rotation of $u$ then satisfies the pipe, and the further edges of its partial constraints can again be placed freely and dropped, after which the pipe can be removed.
Block representatives with two edges are harmless, as their partial constraints consist of a single C-node with three leaves, which only leads to binary decisions.

Overall, these invariants provide the structure that allows us to overcome all the obstacles mentioned above, although exploiting it within the operations still requires considerable work.
In addition, every operation has to maintain all invariants, which accounts for a significant part of our effort in \Cref{sec:ops}, especially for \Cref{inv:toroidal}, where we lift circular ropes of the resulting instance to circular ropes of the original instance.

\subparagraph{Preprocessing and obtaining the invariants.}
In light of the above, it suffices to construct from a given \SEFE instance an equivalent \CSyncPlan instance that satisfies the invariants.
We do this in \Cref{sec:preprocessing,sec:relPos,sec:csp} using two intermediate problems, and we show that the invariants hold in \Cref{sec:invariants}.

As a preparation, we ensure that every vertex of degree at least~3 in the union graph is incident only to shared edges, such that consistent edge orderings become equal rotations in \G1 and \G2, which also allows us to match the two copies of a vertex directly by a pipe.
Moreover, we ensure that \G1 and \G2 are connected, such that relative positions can be read off paths in \G1 and \G2 (\Cref{sec:preprocessing}).
Ideally, the instance would also be locally biconnected, i.e., \G1 and \G2 would together tie all edges around every vertex to each other, which yields the third case of \Cref{inv:pipestructure} for the initial pipes between two cutvertices.
However, for the instance of \SEFE itself, we can only ensure this up to certain bridges of the shared graph, which we cannot remove without affecting relative positions.
We therefore first express relative positions by constraints that are easier to modify.

Consider two components $C$ and $H$ of the shared graph.
By the preprocessing above, a path in \G{i} from $C$ to $H$ exists for $i \in \{1,2\}$ and leaves $C$ at a vertex $v_i$ of degree at most~1 in $C$, and $H$ has consistent relative positions with respect to $C$ if and only if $v_1$ and $v_2$ lie on a common face of $C$ (\Cref{lm:fixationEdges}).
This yields the problem \CRCFl (\CRCF), in which consistent relative positions are replaced by \emph{common-face constraints}, i.e., sets of vertices of a shared component that have to lie on a common face (\Cref{sec:commonFace}).
In an instance of \CRCF, we can remove the remaining bridges and merge the common-face constraints that they affect, which establishes local biconnectivity (\Cref{lm:normalization}).
Moreover, we replace every common-face constraint with more than two vertices that does not lie in a single block of the shared graph by constraints on pairs of its vertices (\Cref{lm:decompose}), as our translation into partial constraints requires this.

Next, we translate the common-face constraints into partial constraints together with synchronizations between them, which yields the problem \CCRl (\CCR) (\Cref{sec:partialConstraints,sec:ccr}).
Every resulting partial constraint only concerns the edges of a single shared block and at most one further edge, and every P-node synchronization only constrains the position of this further edge (\Cref{lm:CCR2}).
Finally, we reduce \CCR to \CSyncPlan as described above (\Cref{sec:csp}).

In \Cref{sec:invariants}, we annotate the resulting instance with the non-trivial shared blocks and show that it satisfies all invariants.
\Cref{inv:singleBlock} holds as shared blocks are biconnected, and \Cref{inv:partialConstraints,inv:sync} carry over from \CCR.
For \Cref{inv:pipestructure}, at most one shared block can be spread over several split components of a parallel, and the pipes between two cutvertices satisfy the third case by local biconnectivity.
\Cref{inv:terminal} holds as every vertex of degree at least~3 is matched, and \Cref{inv:parallelBlocks} holds as a shared block that is spread over several split components of a parallel passes through both of its poles in the same split components.
For \Cref{inv:toroidal}, a block representative with edges in more than two strands of a circular rope stems from a shared block that forces the rope to alternate between the two copies of a single vertex pair and that preserves one of its strands along the whole rope (\Cref{sec:ropes}).

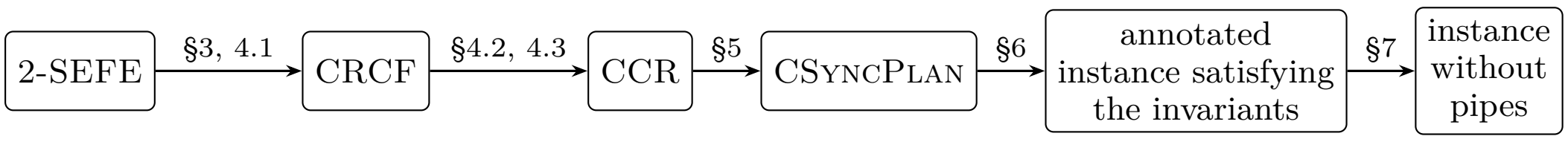
\begin{figure}
  \centering
  \begin{tikzpicture}[
      box/.style={draw, rounded corners=2pt, inner sep=3pt, font=\footnotesize, align=center, minimum height=7mm},
      arr/.style={-{Stealth[length=4pt]}, semithick},
      lab/.style={font=\scriptsize, above, inner sep=2pt},
      node distance=6mm]
    \node[box] (sefe) {\SEFE};
    \node[box, right=13mm of sefe] (crcf) {\CRCF};
    \node[box, right=14mm of crcf] (ccr) {\CCR};
    \node[box, right=of ccr] (csp) {\CSyncPlanShort};
    \node[box, right=of csp] (wf) {annotated\\instance satisfying\\the invariants};
    \node[box, right=of wf] (pf) {instance\\without\\pipes};
    \draw[arr] (sefe) -- (crcf) node[lab, midway] {\textsection\ref{sec:preprocessing},~\ref{sec:commonFace}};
    \draw[arr] (crcf) -- (ccr) node[lab, midway] {\textsection\ref{sec:partialConstraints},~\ref{sec:ccr}};
    \draw[arr] (ccr) -- (csp) node[lab, midway] {\textsection\ref{sec:csp}};
    \draw[arr] (csp) -- (wf) node[lab, midway] {\textsection\ref{sec:invariants}};
    \draw[arr] (wf) -- (pf) node[lab, midway] {\textsection\ref{sec:ops}};
  \end{tikzpicture}
  \caption{The steps of our algorithm, where every arrow is labeled with the sections that describe the corresponding step.
    The final instance without pipes is solved via 2-SAT.}
  \label{fig:roadmap}
\end{figure}

\subparagraph{Outline.}
The remainder of the paper presents these steps in the reverse order of this overview; see \Cref{fig:roadmap}.
After the preliminaries in \Cref{sec:prelims}, we construct the initial instance in \Cref{sec:preprocessing,sec:relPos,sec:csp} and establish the invariants in \Cref{sec:invariants}.
We then adapt the \SyncPlan operations to handle partial constraints and their synchronizations in \Cref{sec:ops}.
Finally, we show in \Cref{sec:runningTime} that the algorithm runs in cubic time.

\section{Preliminaries}
\label{sec:prelims}

For a positive integer $k$, we let $[k] \coloneqq \{1, \dots, k\}$.

\subparagraph{Graphs.}
All graphs may contain multi-edges, but no loops.
A \emph{cutvertex} of a graph $G$ is a vertex whose removal increases the number of connected components of $G$, and all other vertices are \emph{block-vertices}.
A connected graph without cutvertices is \emph{biconnected}, and the \emph{blocks} of $G$ are its maximal connected subgraphs without cutvertices.
An edge that forms a block on its own is a \emph{bridge}, and a block is \emph{non-trivial} if it contains at least two edges.
Every block-vertex belongs to a unique block.
The \emph{block-cut tree} of a connected graph $G$ is the tree that has a node for every block and every cutvertex of $G$, where a cutvertex is adjacent to the blocks that contain it.
For a vertex $v$ of a graph $G$, we let $E_G(v)$ denote the set of edges of $G$ incident to $v$ and $\deg_G(v) \coloneqq |E_G(v)|$ its degree, where we omit the subscript if~$G$ is clear from the context.
For a set $X \subseteq V(G)$, a \emph{split component} of $X$ is either a single edge whose endpoints are in $X$, or a connected component $C$ of $G - X$ that has a neighbor in~$X$, together with the edges between $C$ and $X$ and their endpoints in $X$.
A pair $\{u, v\}$ of vertices is a \emph{split pair} if it has at least two split components.
Note that two edges incident to a vertex~$v$ belong to the same split component of $v$ if and only if they belong to the same block of $G$.

\subparagraph{Cyclic orders and permutations.}
For a cyclic order $\sigma$, we denote its reversal by $\overline{\sigma}$, and for a bijection $\lambda$ from the elements of $\sigma$ to another set, we denote by $\lambda(\sigma)$ the cyclic order obtained from $\sigma$ by replacing every element $x$ with $\lambda(x)$.
For a set $X$ of elements of $\sigma$, we denote the restriction of $\sigma$ to $X$ by $\sigma\vert_{X}$, and a \emph{gap} of $\sigma\vert_{X}$ is a pair $(a, b)$ of elements of $X$ such that $b$ directly follows $a$ in $\sigma\vert_{X}$.
An element of $\sigma$ not in $X$ \emph{lies} in this gap if it lies after~$a$ and before $b$ in $\sigma$.
For two sets $X$ and $Y$ of elements of $\sigma$, we say that $X$ is \emph{consecutive with respect to} $Y$ in $\sigma$ if the elements of $X$ are consecutive in $\sigma\vert_{X \cup Y}$.
If $X$ and $Y$ are disjoint, this means that all elements of $X$ lie in a single gap of $\sigma\vert_{Y}$.
For a permutation $\pi$ of a finite set, the \emph{cycle} of an element $a$ consists of the elements $a, \pi(a), \pi^2(a), \dots$, and its \emph{length} is their number.
An element $a$ with $\pi(a) = a$ is a \emph{fixpoint} of $\pi$, and we say that $\pi$ \emph{fixes} $a$.
A permutation $\pi$ of the elements of $\sigma$ \emph{preserves} $\sigma$ if $\pi(\sigma) = \sigma$, and it \emph{reverses} $\sigma$ if $\pi(\sigma) = \overline{\sigma}$.
In the latter case, $\pi$ maps every gap $(a, b)$ of $\sigma$ to the gap $(\pi(b), \pi(a))$, and we call $\pi$ a \emph{reflection}.
Whether a permutation preserves or reverses some cyclic order can be read off its cycles.

\begin{proposition}[{\cite[Lemmas~2.2 and~2.3]{Blaesius16}}]
  \label{prop:permutations}
  Let $\pi$ be a permutation of a finite set $L$ with $|L| \geq 2$.
  \begin{enumerate}
    \item\label{it:permPreserve} $\pi$ preserves some cyclic order of $L$ if and only if all cycles of $\pi$ have the same length.
    \item\label{it:permReverse} $\pi$ reverses some cyclic order of $L$ if and only if all cycles of $\pi$ have length~2, except for at most two cycles of length~1.
    \item\label{it:permReflection} If $\pi$ reverses a cyclic order $\sigma$ of $L$, then $\pi^2$ is the identity, and among the elements and gaps of $\sigma$, $\pi$ maps exactly two to themselves.
  \end{enumerate}
\end{proposition}
The third statement holds as $\pi$ acts as a reflection on the regular polygon whose vertices and edges are the elements and gaps of $\sigma$, respectively~\cite{Blaesius16}, and the axis of such a reflection passes through exactly two vertices and edge midpoints in total.

\subparagraph{Planar embeddings.}
A \emph{rotation system} of a graph assigns to every vertex a cyclic order of its incident edges, its \emph{rotation}.
A \emph{planar embedding} \Emb of a graph is an equivalence class of planar drawings, where two drawings are equivalent if they have the same rotation at every vertex and, for any two distinct connected components $C$ and $H$, $H$ lies in the same face of $C$ in both drawings.
For a vertex $v$, we denote by $\Emb(v)$ the rotation of $v$ in \Emb, and for a subgraph $H$, we denote by $\Emb[H]$ the planar embedding of $H$ induced by \Emb.
A vertex or an edge is \emph{incident} to a face of \Emb if it lies on the boundary of this face, and a gap $(a, b)$ of $\Emb(v)$ \emph{lies in} the face between the edges $a$ and $b$ at $v$.
A rotation system of a connected graph is \emph{planar} if it corresponds to a planar embedding.
Two blocks incident to a common cutvertex~$c$ \emph{alternate} around $c$ if the edges of neither of them are consecutive with respect to the edges of the other one in the rotation of $c$.
Note that a rotation system of a connected graph is planar if and only if its restriction to every block is planar and no two blocks alternate around a common cutvertex.

\subparagraph{Simultaneous embeddings.}
Let \G1 and \G2 be two graphs on the same vertex set.
We refer to the pair $(\G1, \G2)$ as a \emph{simultaneous graph}, to $\GI = \G1 \cap \G2$ as its \emph{shared graph}, and to $\GU = \G1 \cup \G2$ as its \emph{union graph}.
The edges of $\GI$ are \emph{shared}, and all other edges of \GU are \emph{exclusive}.
The connected components of $\GI$ are called \emph{shared components}, and the blocks of $\GI$ are called \emph{shared blocks}.
A pair $\EmbU = (\Embx1, \Embx2)$ of planar embeddings of \G1 and \G2 has \emph{consistent edge orderings} if, for every vertex $v$, $\Embx1(v)$ and $\Embx2(v)$ coincide on the shared edges incident to $v$.
In this case, $\Embx1$ and $\Embx2$ induce the same planar embedding $\EmbI[H]$ on every connected subgraph $H$ of $\GI$ and the same rotation $\EmbI(v)$ of the shared edges incident to every vertex $v$.
For two distinct shared components $C$ and $H$, we say that $H$ has \emph{consistent relative positions with respect to $C$} in \EmbU if $H$ lies in the same face of $\EmbI[C]$ in~\Embx1 and in~\Embx2.
The pair \EmbU has \emph{consistent relative positions} if this holds for any two distinct shared components.
If \EmbU has consistent edge orderings and consistent relative positions, it is a \emph{simultaneous embedding} of $(\G1, \G2)$.
Jünger and Schulz~\cite{Juenger09} showed that $(\G1, \G2)$ admits a simultaneous drawing if and only if it admits a simultaneous embedding.
We thus treat \SEFE combinatorially as the problem of deciding whether a given simultaneous graph admits a simultaneous embedding.
If \GU is disconnected, $(\G1, \G2)$ admits a simultaneous embedding if and only if the simultaneous graphs induced by the connected components of~\GU do, as their simultaneous embeddings can be placed next to each other.
Similarly, if \GU has a cutvertex, $(\G1, \G2)$ admits a simultaneous embedding if and only if the simultaneous graphs induced by its split components do~\cite[Lemma~1]{BlasiusKR18}.
Throughout, we thus assume that the union graph of every given instance of \SEFE is biconnected.

\subparagraph{SPQR-trees.}
The \emph{SPQR-tree} of a biconnected graph $G$ represents the decomposition of $G$ along its split pairs into its triconnected components~\cite{Battista96}, and it can be computed in linear time~\cite{Gutwenger00}.
Its leaves, the \emph{Q-nodes}, correspond bijectively to the edges of $G$.
Every node $\mu$ is associated with a multigraph, its \emph{skeleton}, which consists of \emph{virtual edges} and, for a Q-node, its edge of $G$.
The virtual edges correspond to the tree edges incident to $\mu$, and each of them represents the subgraph of $G$ on the other side of its tree edge.
We say that a virtual edge \emph{contains} a vertex or an edge of $G$ if the subgraph it represents does.
Every inner node is a \emph{series}, whose skeleton is a cycle, a \emph{parallel}, whose skeleton consists of two vertices, its \emph{poles}, and at least three edges between them, or a \emph{rigid}, whose skeleton is a simple triconnected graph.\footnote{These nodes are usually called S-, P-, and R-nodes, but we use different names to avoid confusion with the P-nodes of PC-trees.}
If $G$ is planar, the skeleton of every rigid has exactly two planar embeddings, which are the reverse of each other, and we call the choice between them the \emph{flip} of the rigid.
The planar embeddings of $G$ correspond bijectively to the combinations of a cyclic order of the virtual edges of every parallel and a flip of every rigid~\cite{Battista96}.
The parallels of an arbitrary graph are the parallels of the SPQR-trees of its blocks.
For a parallel $\mu$ with poles $u$ and $v$, we let $\mathcal S_\mu$ denote the set of split components of $\{u, v\}$ that contain edges incident to both $u$ and $v$.
Even if the graph is not biconnected, these split components correspond bijectively to the edges of the skeleton of $\mu$.
The following lemma shows that at most one block of a subgraph has edges in several split components of a split pair.
\begin{lemma}
  \label{lm:pnodeblocks}
  Let $H$ be a graph, let $G \subseteq H$ be a subgraph, and let $\{u, v\}$ be a split pair of $H$.
  For a block $B$ of $G$, let $\mc S_B$ denote the set of split components of $\{u, v\}$ that contain edges of~$B$.
  If $|\mc S_B| \geq 2$, then $B$ contains a $uv$-path in $S$ for every $S \in \mc S_B$.
  Moreover, $B$ is the only block $B'$ of $G$ with $|\mc S_{B'}| \geq 2$.
\end{lemma}
\begin{proof}
  Distinct split components of $\{u, v\}$ share only $u$ and $v$, and hence every path in $B$ between edges of distinct split components of $\mc S_B$ contains $u$ or $v$.
  As $|\mc S_B| \geq 2$, the connected graph $B - u$ contains such a path, which avoids $u$ and hence contains $v$.
  Symmetrically, $B$ also contains $u$.

  Now let $S \in \mc S_B$.
  If $S$ is the single edge $uv$, this edge is the desired path.
  Otherwise, $S$ contains a vertex $x \notin \{u, v\}$ of $B$.
  As $B - u$ is connected, it contains an $xv$-path, which lies in $S$ since it cannot leave $S$ without passing through $u$ or $v$.
  Symmetrically, $B - v$ contains an $xu$-path in $S$, and combining both paths yields a $uv$-path in $B$ that lies in $S$.

  Finally, by the above, every other block $B'$ of $G$ with $|\mc S_{B'}| \geq 2$ contains $u$ and $v$, which is impossible as distinct blocks share at most one vertex.
\end{proof}

\begin{figure}
  \centering
  \begin{subfigure}[b]{0.24\textwidth}
    \centering
    \includegraphics[page=1]{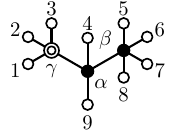}
    \caption{}
  \end{subfigure}
  \hfill
  \begin{subfigure}[b]{0.24\textwidth}
    \centering
    \includegraphics[page=2]{figures/pcTrees}
    \caption{}
  \end{subfigure}
  \hfill
  \begin{subfigure}[b]{0.24\textwidth}
    \centering
    \includegraphics[page=3]{figures/pcTrees}
    \caption{}
  \end{subfigure}
  \hfill
  \begin{subfigure}[b]{0.2\textwidth}
    \centering
    \includegraphics[page=4]{figures/pcTrees}
    \caption{}
  \end{subfigure}
  \caption{PC-trees, where, here and in the following figures, P-nodes are drawn as black disks and C-nodes as double circles.
    \textbf{(a)}~A PC-tree $T$ with the P-nodes $\alpha$ and $\beta$ and the C-node $\gamma$.
    It represents, e.g., the cyclic order $1, \dots, 9$ of its leaves, and in every represented order, $\gamma$ keeps $1$, $2$, and $3$ in this order or its reverse.
    \textbf{(b)}~Applying the restriction $S = \{3, 4\}$ (blue) to $T$ attaches the leaf~$4$ to $\gamma$ next to~$3$, which yields a refinement $T'$ of $T$.
    \textbf{(c)}~The projection $T\vert_{X}$ for $X = \{1, 3, 5, 6, 7\}$ (blue), where $\alpha$ is suppressed as it has degree~2 after removing the leaves $4$ and~$9$.
    The nodes $\beta'$ and $\gamma'$ stem from $\beta$ and $\gamma$, respectively, and the flip constraint of $T\vert_{X}$ synchronizes the flips of $\gamma'$ and~$\gamma$.
    \textbf{(d)}~The subtree $K_\alpha$ of $T'$, whose leaves are the edges incident to $\alpha$ in $T$, each labeled with the leaves that it separates from $\alpha$.
    It requires the edges of $\alpha$ towards $\gamma$ and towards the leaf~$4$ to be consecutive.}
  \label{fig:pcTrees}
\end{figure}

\subparagraph{PC-trees.}
PC-trees~\cite{Hsu01,Hsu03} represent the cyclic orders of a ground set in which certain subsets are consecutive.
We use them to represent sets of rotations of a vertex, where the ground set consists of its incident edges.
Formally, a \emph{PC-tree} $T$ is a tree without nodes of degree~2 whose inner nodes are either \emph{P-nodes} or \emph{C-nodes}, where every C-node is equipped with a cyclic order of its incident edges, its \emph{default rotation}; see \Cref{fig:pcTrees}(a).
We denote the set of leaves of $T$ by $L(T)$.
A cyclic order of $L(T)$ is \emph{represented} by $T$ if it is the order of the leaves around a planar drawing of $T$ in which the edges around every C-node appear in the order given by its default rotation or in the reverse order.
We denote the set of cyclic orders represented by $T$ by $\omega(T)$, and we say that a cyclic order of a superset of $L(T)$ \emph{satisfies}~$T$ if its restriction to $L(T)$ belongs to $\omega(T)$.
Let $\mu$ be an inner node of $T$, and for every edge $e$ incident to $\mu$, let $L_\mu(e)$ denote the set of leaves that $e$ separates from $\mu$.
In every~$\sigma \in \omega(T)$, each of these sets is consecutive, and their order in $\sigma$ yields a cyclic order of the edges incident to $\mu$, the \emph{rotation} of $\mu$ in $\sigma$.
A C-node is \emph{flipped} in $\sigma$ if its rotation in $\sigma$ is the reverse of its default rotation.
PC-trees are equivalent to PQ-trees~\cite{Booth76} for cyclic orders, and we use the former throughout.
We additionally use the \emph{null tree}, which represents the empty set of orders.

We use the following operations on a PC-tree $T$~\cite[Section~2.3]{Blaesius16}.
For a set $S \subseteq L(T)$, \emph{applying the restriction} $S$ to $T$ yields a PC-tree that represents exactly the orders of $\omega(T)$ in which $S$ is consecutive, and it can be computed in linear time~\cite{Booth76,Hsu01}; see \Cref{fig:pcTrees}(b).
For a set $X \subseteq L(T)$, the \emph{projection} $T\vert_{X}$ is obtained from $T$ by removing all leaves not in $X$, iteratively removing inner nodes that become leaves, and suppressing nodes of degree~2; see \Cref{fig:pcTrees}(c).
It represents exactly the restrictions of the orders of $\omega(T)$ to $X$.
Every inner node of $T\vert_{X}$ \emph{stems} from a unique inner node of $T$, whose rotation determines its rotation~\cite{Blaesius16}.
The \emph{flip constraints} of $T\vert_{X}$ are the equations that synchronize the flip of every C-node of~$T\vert_{X}$ that stems from a C-node $\nu$ of $T$ with the flip of $\nu$, analogous to the Q-constraints of Bläsius and Rutter~\cite{Blaesius16}.
For two PC-trees $T$ and $T'$ with $L(T) = L(T')$, their \emph{intersection}~$T \cap T'$ is the PC-tree that represents $\omega(T) \cap \omega(T')$.
It is obtained by applying the restrictions given by $T$ to $T'$, which can be done in linear time~\cite{Booth75}.

For two PC-trees $T$ and $T'$ with $L(T') = L(T)$, we call $T'$ a \emph{refinement} of $T$ if ${\omega(T') \subseteq \omega(T)}$, and a \emph{strict refinement} if $\omega(T') \subsetneq \omega(T)$.
Note that applying restrictions to $T$ yields a refinement of $T$.
For a refinement $T'$ of $T$, every inner node $\mu$ of $T$ corresponds to the subtree $K_\mu$ of $T'$ that is obtained from $T'$ by contracting, for each edge $e$ incident to $\mu$, the leaves $L_\mu(e)$ into a single leaf, which we identify with $e$; see \Cref{fig:pcTrees}(b) and~(d).
Equivalently, $K_\mu$ is the projection of $T'$ to a set that contains exactly one leaf of every set~$L_\mu(e)$, where we identify this leaf with $e$, and it represents exactly the rotations of $\mu$ that the orders of $\omega(T')$ induce.
If $\mu$ is a C-node, $K_\mu$ consists of a single C-node $\mu'$, whose rotation determines the rotation of $\mu$ in every order of $\omega(T')$.

\begin{proposition}
  \label{prop:strictRefinement}
  Let $T_1, \dots, T_k$ be PC-trees other than the null tree such that $T_{i+1}$ is a strict refinement of $T_i$ for every $i \in [k-1]$.
  Then $k \in O(|L(T_k)|)$.
\end{proposition}
\begin{proof}
  For a PC-tree $T$, let $\Phi(T) \coloneqq c(T) + \sum_\mu (2\deg(\mu) - 5)$, where $c(T)$ denotes the number of C-nodes of $T$ and $\mu$ ranges over the P-nodes of $T$.
  As every inner node has degree at least~3, we have $0 \leq \Phi(T) \in O(|L(T)|)$.
  We show that strict refinements decrease $\Phi$, i.e., that $\Phi(T_{i+1}) < \Phi(T_i)$ for every $i \in [k-1]$, which implies $k \leq \Phi(T_1) + 1 \in O(|L(T_k)|)$, as all~$T_i$ have the same leaves.
  To this end, we first consider a single restriction.

  For a set $S \subseteq L(T)$ with $\emptyset \neq S \neq L(T)$, a neighbor of an inner node $\mu$ is \emph{full} or \emph{empty} if all or none, respectively, of the leaves that the edge to this neighbor separates from $\mu$ belong to $S$, and an edge of $T$ is \emph{terminal} if both of its sides contain leaves in $S$ and leaves not in $S$.
  If applying the restriction $S$ to $T$ does not yield the null tree, the terminal edges form a path, the \emph{terminal path}, which consists of a single inner node if there are no terminal edges~\cite{Hsu03}.
  Applying the restriction $S$ to $T$ splits every P-node on the terminal path into one P-node with its full and one with its empty neighbors, where a part with a single neighbor is omitted, and then contracts the terminal path into a single C-node~\cite{Hsu03}.
  Note that every endpoint of the terminal path has both a full and an empty neighbor.
  One can check that each node on the terminal path decreases $\Phi$ by at least~1 in this process, whereas the new C-node increases it by~1.
  Moreover, if the terminal path consists of a single node, then either $S$ is already consecutive, or this node is a P-node that is split without creating a C-node.
  Hence, every restriction either does not change $T$ or decreases $\Phi$.
  Now let $i \in [k-1]$.
  As~$T_{i+1}$ is a strict refinement of $T_i$, there is a set~$S_i$ that is consecutive in every cyclic order of~$\omega(T_{i+1})$, but not of $\omega(T_i)$~\cite{Hsu03}.
  Applying the restriction $S_i$ to $T_i$ yields a PC-tree $T'_i$ with $\Phi(T'_i) < \Phi(T_i)$ of which $T_{i+1}$ is a refinement, so $T'_i$ is transformed into $T_{i+1}$ by applying further restrictions.
  As no restriction increases $\Phi$, we obtain $\Phi(T_{i+1}) \leq \Phi(T'_i) < \Phi(T_i)$.
\end{proof}

\begin{figure}
  \centering
  \begin{subfigure}[b]{0.55\textwidth}
    \centering
    \includegraphics[page=1]{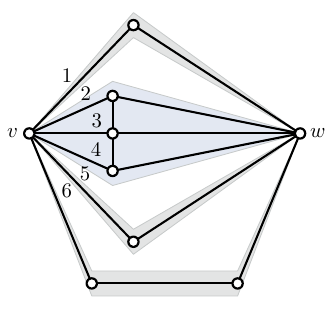}
    \caption{}
  \end{subfigure}
  \hfill
  \begin{subfigure}[b]{0.35\textwidth}
    \centering
    \includegraphics[page=2]{figures/embeddingTree}
    \caption{}
  \end{subfigure}
  \caption{\textbf{(a)}~A vertex $v$ of a biconnected planar graph that is a pole of a parallel $\mu$ with four split components (shaded), one of which contains a rigid (blue) with the edges $2$, $3$, and $4$ of $v$.
    \textbf{(b)}~The embedding tree of $v$, where $\mu$ yields the P-node $\alpha$ and the rigid yields the C-node~$\gamma$.
    The edge between $\alpha$ and $\gamma$ corresponds to the blue split component, as it separates exactly the edges $2$, $3$, and $4$ from $\alpha$.}
  \label{fig:embeddingTree}
\end{figure}

For a vertex $v$ of a biconnected planar graph, the \emph{embedding tree} of $v$ is a PC-tree that represents the rotations of $v$ in all planar embeddings of the graph, and it can be obtained from the SPQR-tree~\cite[Section~2.5]{Blaesius16}.
More precisely, every parallel $\mu$ with pole $v$ yields a P-node $\alpha$ whose incident edges $e$ correspond bijectively to the split components in $\mc S_\mu$ such that $L_\alpha(e)$ is the set of edges incident to $v$ in the corresponding split component; see \Cref{fig:embeddingTree}.
Moreover, every rigid whose skeleton contains $v$ yields a C-node, and the embedding tree has no further inner nodes.
We call the embedding tree \emph{trivial} if it consists of a single P-node.
For a block-vertex of a graph that is not biconnected, we consider its embedding tree in its block.

\section{Preprocessing}
\label{sec:preprocessing}

In this section, we introduce three structural properties of a simultaneous graph $(\G1, \G2)$ that simplify the following sections.
We show that we may assume that an instance of \SEFE has the first two properties and a weaker form of the third.
The third property itself is established in \Cref{sec:commonFace} on the level of \CRCF, where additional common-face constraints are available.

The first two properties can be established using known techniques.
We call a vertex \emph{purely shared} if all edges incident to it are shared.
The simultaneous graph $(\G1, \G2)$ is \emph{tidy} if every vertex $v$ with $\deg_{\GU}(v) \geq 3$ is purely shared, and it is \emph{exclusive-connected} if \G1 and \G2 are both connected.
Intuitively, tidiness reduces consistent edge orderings to equal rotations in \G1 and \G2, and exclusive connectivity allows us to describe relative positions by paths in~\G1 and \G2 in \Cref{sec:commonFace}.

\begin{figure}
  \centering
  \begin{subfigure}[t]{0.31\textwidth}
    \centering
    \includegraphics[page=1]{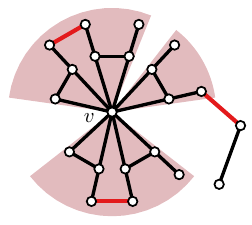}
    \caption{}
  \end{subfigure}
  \hfill
  \begin{subfigure}[t]{0.31\textwidth}
    \centering
    \includegraphics[page=2]{figures/switchEquivalence}
    \caption{}
  \end{subfigure}
  \hfill
  \begin{subfigure}[t]{0.31\textwidth}
    \centering
    \includegraphics[page=3]{figures/switchEquivalence}
    \caption{}
  \end{subfigure}
  \caption{A purely shared vertex $v$ with five split components in \GI.
    The shaded regions group the edges incident to $v$ into the equivalence classes of \textbf{(a)}~$\equiv^1_v$ in \G1, \textbf{(b)}~$\equiv^2_v$ in \G2, and \textbf{(c)}~$\equiv_v$.
    As~$\equiv_v$ has two non-trivial classes, the instance is not almost locally biconnected.
    The path on the right contains exclusive edges of both graphs, so it connects the two classes in $\GU - v$, but neither in $\G1 - v$ nor in $\G2 - v$, and $v$ is not a cutvertex of \GU.}
  \label{fig:switchEquivalence}
\end{figure}

The third property concerns how \G1 and \G2 together tie the edges around a vertex to each other.
Let $v$ be a purely shared vertex.
For $i \in \{1,2\}$, we write $e \equiv^i_v e'$ for two edges~$e, e' \in E(v)$ if they belong to the same split component of $v$ in \G{i}.
We let $\equiv_v$ denote the transitive closure of ${\equiv^1_v} \cup {\equiv^2_v}$, and we call an equivalence class of $\equiv_v$ \emph{trivial} if it has size~1; see \Cref{fig:switchEquivalence}.
Intuitively, the edges of a split component of $v$ in \G{i} are tied to each other, as distinct split components of $v$ cannot alternate around $v$ in a planar embedding of \G{i}, and the classes of $\equiv_v$ group the edges incident to $v$ that \G1 and \G2 jointly tie to each other.

We say that $(\G1, \G2)$ is \emph{locally biconnected} if $\equiv_v$ has at most one equivalence class for every purely shared vertex $v$, and \emph{almost locally biconnected} if at most one equivalence class of $\equiv_v$ is non-trivial for every purely shared vertex $v$.
For example, if $\G1 = \G2$, then $(\G1, \G2)$ is locally biconnected if and only if \G1 has no cutvertex.
Local biconnectivity will be crucial to establish \Cref{inv:pipestructure} for cutvertices in the \CSyncPlan instance.
We now show that every instance of \SEFE can be made tidy, exclusive-connected, and almost locally biconnected.

\begin{lemma}
  \label{lm:preprocessing}
  Let $I$ be an instance of \SEFE.
  In polynomial time, we can compute an equivalent instance of \SEFE that is tidy, exclusive-connected, and almost locally biconnected.
\end{lemma}
\begin{proof}
  Recall from \Cref{sec:prelims} that we may assume \GU to be biconnected.
  We first make~$I$ tidy and exclusive-connected.
  As long as \G1 is disconnected, there exists an edge $uv$ exclusive to~\G2 that joins two distinct connected components of \G1, since \GU is connected.
  Adding a new vertex $w$, a shared edge $uw$, and an edge $wv$ exclusive to \G1 yields an equivalent instance in which \G1 has one connected component less~\cite[Lemma~1]{Blaesius15}.
  Since $u$ and $v$ are adjacent, adding the path $uwv$ keeps \GU biconnected.
  We proceed symmetrically for~\G2, which keeps~\G1 connected.
  Afterwards, for every edge $uv$ exclusive to \G{i} and every endpoint~$x \in \{u, v\}$ with $\deg_{\GU}(x) \geq 3$, we subdivide $uv$ with a new vertex $s$ next to $x$ and add the edge $xs$ to \G{3-i}, such that $xs$ becomes a shared edge, similar to Angelini et al.~\cite[Lemma~13]{Angelini12}.
  As this only subdivides an edge of \G{i} and attaches a vertex of degree~1 to \G{3-i}, the resulting instance is equivalent, and it is tidy.
  Note that this keeps \G1 and \G2 connected, and \GU biconnected as its edges are only subdivided.

  To make $I$ almost locally biconnected, we repeatedly split a purely shared vertex with two non-trivial classes into two vertices joined by a new shared edge that separates these classes.
  To this end, let $v$ be a purely shared vertex.
  For an edge $e \in E(v)$, we let $S(e)$ denote the split component of $v$ in \GI that contains $e$, and for a set $X \subseteq E(v)$, we let $S(X) = \bigcup_{e \in X} S(e)$.
  Since \GI is a subgraph of \G1, the edges of $E(v)$ that belong to a common split component of $v$ in \GI are equivalent with respect to $\equiv_v$.

  Now let $A$ be an equivalence class of $\equiv_v$ and let $e \in E(v) \setminus A$.
  By the above, $S(e)$ is a split component of $v$ in \GI that is distinct from $S(f)$ for every $f \in A$.
  As distinct split components of $v$ share only $v$, the connected graph $S(e) - v$ is disjoint from $S(A)$, and it is contained in a unique connected component $Z_e$ of $\GU - S(A)$.
  For two edges $e, e' \in E(v) \setminus A$, we write $e \equiv^A_v e'$ if $Z_e = Z_{e'}$.
  Intuitively, $e$ and $e'$ are equivalent if the parts of the graph they lead to can reach each other in \GU without passing through $S(A)$; see \Cref{fig:equivA}.
  Note that the restriction of $\equiv_v$ to $E(v) \setminus A$ is a refinement of $\equiv^A_v$, as a split component of $v$ in \G{i} without edges of $A$ is disjoint from $S(A) - v$.
  For an equivalence class $K$ of $\equiv^A_v$, we let $Z_K$ denote the component $Z_e$ for $e \in K$.

  \begin{figure}
    \centering
    \begin{subfigure}[t]{0.45\textwidth}
      \centering
      \includegraphics[page=1]{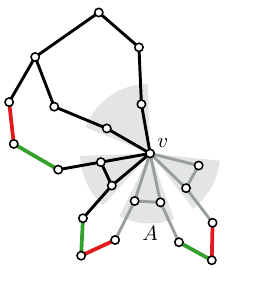}
      \caption{}
    \end{subfigure}
    \hfill
    \begin{subfigure}[t]{0.45\textwidth}
      \centering
      \includegraphics[page=2]{figures/equivA}
      \caption{}
    \end{subfigure}
    \caption{\textbf{(a)}~A purely shared vertex $v$ whose four equivalence classes of $\equiv_v$ are shaded, one of which is $A$.
      \textbf{(b)}~The connected components $Z_K$ (blue) and $Z_{K'}$ (orange) of $\GU - S(A)$.
      The two classes of $\equiv_v$ on the left are connected by a path that avoids $S(A)$.
      Hence, their edges form a single class $K$ of $\equiv^A_v$, and the edges of the triangle on the right form a second class $K'$.
      As \GU is biconnected, both $Z_K$ and $Z_{K'}$ are adjacent to $S(A) - v$.
      In both panels, the edges of $S(K)$ are drawn in black, and all other shared edges are gray.}
    \label{fig:equivA}
  \end{figure}

  \begin{figure}
    \centering
    \begin{subfigure}[t]{0.32\textwidth}
      \centering
      \includegraphics[page=1]{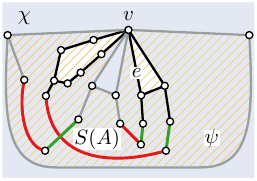}
      \caption{}
    \end{subfigure}
    \hfill
    \begin{subfigure}[t]{0.32\textwidth}
      \centering
      \includegraphics[page=2]{figures/consecutiveMove2}
      \caption{}
    \end{subfigure}
    \hfill
    \begin{subfigure}[t]{0.32\textwidth}
      \centering
      \includegraphics[page=3]{figures/consecutiveMove2}
      \caption{}
    \end{subfigure}
    \caption{The proof of \Cref{cl:consecutive} and the subsequent split of $v$ for the instance of \Cref{fig:equivA} and the class $K$.
      The shared edges of $S(K)$ are black and those of $S(\bar K)$ are gray.
      The face $\chi$ of $\EmbI[S(K)]$, which is the outer face here, is shaded, and the face $\psi$ of $\EmbI[S(\bar K)]$ is hatched.
      \textbf{(a)}~A simultaneous embedding in which the predecessor of $e$ belongs to $\bar K$.
      \textbf{(b)}~Moving the other edges of $K$ directly behind $e$ makes $K$ consecutive and keeps $\bar K$ in $\chi$ and $K$ in $\psi$.
      \textbf{(c)}~Expanding $v$ into the new shared edge $h$ (blue) then separates the edges of $K$ from the other edges incident to $v$.}
    \label{fig:consecutive}
  \end{figure}

  \begin{claim}
    \label{cl:consecutive}
    Let $I$ be a tidy and exclusive-connected yes-instance whose union graph is biconnected, let $v$ be a purely shared vertex, let $A$ be an equivalence class of $\equiv_v$, and let $K$ be an equivalence class of $\equiv^A_v$.
    Then $I$ admits a simultaneous embedding in which the edges of $K$ are consecutive in $\EmbI(v)$.
  \end{claim}
  \begin{claimproof}
    Let $\EmbU = (\Embx1, \Embx2)$ be a simultaneous embedding of $I$, let $\bar K = E(v) \setminus K$, and let $C_v = S(K) \cup S(\bar K)$ be the shared component that contains $v$; see \Cref{fig:consecutive}(a).

    As $Z_K$ is connected and disjoint from $S(\bar K)$, and no edge crosses a shared edge in a simultaneous drawing that realizes $\EmbU$, all edges of $K$ lie in a single face $\psi$ of $\EmbI[S(\bar K)]$.
    Moreover, a split component of $v$ in \G{i} that contains an edge of $A$ contains no edge of $K$ and is thus disjoint from $S(K) - v$.
    By the definition of $\equiv_v$, $S(A) - v$ belongs to a single connected component of $\GU - S(K)$.
    The remaining part of $S(\bar K) - v$ lies in the components~$Z_{K'}$ with $K' \neq K$, each of which is disjoint from $S(K)$ and adjacent to $S(A) - v$ since \GU is biconnected; see \Cref{fig:equivA}(b).
    Hence, $S(\bar K) - v$ belongs to a single connected component of~$\GU - S(K)$, and all edges of $\bar K$ lie in a single face $\chi$ of $\EmbI[S(K)]$.

    Now choose an edge $e \in K$ whose predecessor in $\EmbI(v)$ belongs to $\bar K$; see \Cref{fig:consecutive}(a).
    We obtain $\Embx1'$ and $\Embx2'$ from \Embx1 and \Embx2 by moving all other edges of $K$ directly behind $e$ in the rotation of $v$, without changing the cyclic orders of $K$ and of $\bar K$; see \Cref{fig:consecutive}(b).
    Since \G1 and \G2 are connected, this defines embeddings, which have consistent edge orderings.
    As $K$ is a union of classes of $\equiv_v$, every split component of $v$ in \G{i} has its edges at $v$ either all in~$K$ or all in $\bar K$.
    The embeddings are therefore planar, as the rotation of $v$ within every such split component does not change and no two of them alternate around $v$ after the change.

    It remains to show that relative positions remain consistent.
    Note that $\EmbI[S(K)]$ and~$\EmbI[S(\bar K)]$ do not change.
    The edges of $K$ still lie in $\psi$, as they are moved next to~$e$, and the edges of $\bar K$ still lie in $\chi$, as they end up in the gap between the edges of $K$ that contains the predecessor of $e$.
    Hence, $\EmbI[C_v]$ still has the faces of $\EmbI[S(K)]$ and $\EmbI[S(\bar K)]$ with $\chi$ and $\psi$ merged into one, i.e., a set of vertices of $C_v$ shares a face after the change if and only if it does before; see \Cref{fig:consecutive}(a) and~(b).
    Now consider a shared component $H \neq C_v$ and, for~$i \in \{1,2\}$, a path in \G{i} from $H$ to $C_v$ whose only vertex in $C_v$ is its endpoint $x_i$.
    As~$I$ is tidy and the last edge of this path is exclusive, $x_i$ has degree at most~1 in $C_v$, and~$H$ lies in the unique face of $\EmbI[C_v]$ incident to $x_i$, both before and after the change.
    As $x_1$ and $x_2$ share a face of $\EmbI[C_v]$ before the change, they still do afterwards, i.e., $H$ still has consistent relative positions with respect to $C_v$.
    All other relative positions do not change, as they only depend on the rotations of vertices other than~$v$.
  \end{claimproof}

  Now, as long as some purely shared vertex $v$ has two non-trivial equivalence classes~$A$ and~$A'$ of~$\equiv_v$, we proceed as follows.
  Since $\equiv_v$ refines $\equiv^A_v$ on $E(v) \setminus A$, the class $A'$ is contained in an equivalence class $K$ of $\equiv^A_v$ with $|K| \geq 2$.
  We replace $v$ by two new vertices~$v'$ and $v''$ joined by a new shared edge $h$ such that $v'$ is incident to the edges of $K$ and $v''$ is incident to all other edges of $E(v)$; see \Cref{fig:consecutive}(c).
  If $I$ admits a simultaneous embedding, it admits one in which the edges of $K$ are consecutive around $v$ by \Cref{cl:consecutive}, and expanding~$v$ into~$h$ yields a simultaneous embedding of the new instance.
  Conversely, contracting $h$ in a simultaneous embedding of the new instance yields one of $I$.
  The new instance is tidy, as~$v'$ and~$v''$ are purely shared, and exclusive-connected, as contracting $h$ in \G1 and \G2 yields the original graphs.
  Its union graph is again biconnected, since contracting $h$ yields \GU and $\GU - v$ is connected.

  It remains to show that the procedure terminates after polynomially many steps.
  Since $|K| \geq 2$ and $|E(v) \setminus K| \geq |A| \geq 2$, both $v'$ and $v''$ have degree at least~3, and their degrees sum up to $\deg_{\GU}(v) + 2$.
  Hence, the sum $\sum_{u \in V(\GU)} \max(\deg_{\GU}(u) - 3, 0) \leq 2|E(\GU)|$ decreases by one in every step, while every step adds only one vertex and one edge.
  After $O(|E(\GU)|)$ steps, each of which takes polynomial time, we thus obtain an equivalent instance of linear size that is tidy, exclusive-connected, and almost locally biconnected.
\end{proof}

\section{From \SEFE to Consistent Constrained Rotations}
\label{sec:relPos}

In this section, we first express consistent relative positions by requiring that certain sets of vertices of a shared component lie on a common face, which yields the problem \CRCFl.
We then simplify these requirements, which also allows us to establish local biconnectivity.
Finally, we translate them into constraints on the rotations of the shared graph and collect all of them in the problem \CCRl.

\subsection{Common-Face Constraints}
\label{sec:commonFace}

Let $(\G1, \G2)$ be a simultaneous graph.
A \emph{common-face constraint}\footnote{Bläsius et al.~\cite[Section~3.4]{BlasiusKR18} use the same notion under the name \emph{common-face requirements}.
However, they only consider requirements whose vertices lie in a single block of the shared graph, and they use them to remove certain bridges, whereas we use them to express all relative positions.} is a set $F$ of vertices of a shared component $C$.
A pair $\EmbU = (\Embx1, \Embx2)$ of planar embeddings of \G1 and \G2 with consistent edge orderings \emph{satisfies} $F$ if some face $f$ of $\EmbI[C]$ is incident to all vertices of $F$, in which case we also say that $f$ \emph{satisfies} $F$.
As a constraint with at most one vertex is trivially satisfied, we always assume $|F| \geq 2$.

In the problem \CRCFl (\CRCF), we are given an instance $(\G1, \G2, \mc F)$, where $(\G1, \G2)$ is a simultaneous graph and $\mc F$ is a set of common-face constraints.
A pair \EmbU of planar embeddings of \G1 and \G2 is a \emph{solution} of this instance if it has consistent edge orderings and satisfies every constraint in $\mc F$.
This problem keeps the requirement of consistent edge orderings, but replaces consistent relative positions with common-face constraints.
In particular, a solution need not have consistent relative positions, and only the rotations of \Embx1 and \Embx2 matter.

\begin{figure}
  \centering
  \includegraphics{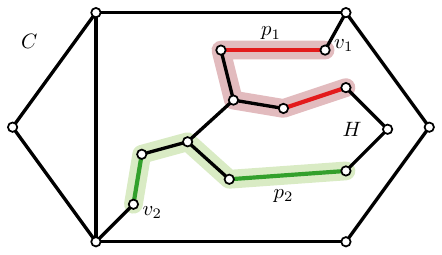}
  \caption{Two shared components $C$ and $H$ with fixation pair $f(C, H) = (v_1, v_2)$ and the highlighted fixation paths $p_1$ in \G1 and $p_2$ in \G2.
    Both fixation paths pass through a third shared component.
    As $v_1$ and $v_2$ lie on a common face of $C$, $H$ has consistent relative positions with respect to $C$.}
  \label{fig:fixpoints}
\end{figure}

Now let $I = (\G1, \G2)$ be a tidy and exclusive-connected instance of \SEFE, and let~$C$ and~$H$ be two distinct shared components.
For $i \in \{1,2\}$, since \G{i} is connected, there is a path \excl{p}{i} in \G{i} from a vertex \excl{v}{i} of $C$ to $H$ whose inner vertices belong to neither $C$ nor~$H$.
We call $f(C, H) = (\excl{v}{1}, \excl{v}{2})$ the \emph{fixation pair} of $H$ with respect to $C$, and \excl{p}{i} the \emph{fixation path} of \excl{v}{i}; see \Cref{fig:fixpoints}.
The first edge of \excl{p}{i} leaves $C$ and is thus exclusive.
As $I$ is tidy, \excl{v}{i} hence has degree at most~2 in \GU and thus degree at most~1 in \GI.
We let $\mc F_I$ denote the set of common-face constraints $\{\excl{v}{1}, \excl{v}{2}\}$ with $f(C, H) = (\excl{v}{1}, \excl{v}{2})$ for all ordered pairs of distinct shared components $C$ and $H$.

\begin{lemma}
  \label{lm:fixationEdges}
  Let $I = (\G1, \G2)$ be a tidy and exclusive-connected instance of \SEFE and let $\EmbU = (\Embx1, \Embx2)$ be planar embeddings of \G1 and \G2 with consistent edge orderings.
  Then \EmbU is a simultaneous embedding of $I$ if and only if it satisfies every constraint in $\mc F_I$.
  In particular, $I$ and $(\G1, \G2, \mc F_I)$ are equivalent.
\end{lemma}
\begin{proof}
  Consider two distinct shared components $C$ and $H$, and let $f(C, H) = (\excl{v}{1}, \excl{v}{2})$.
  For~$i \in \{1,2\}$, let \excl{h}{i} be the face of $\EmbI[C]$ incident to \excl{v}{i}, which is unique as \excl{v}{i} has degree at most~1 in $C$.
  Since the fixation path \excl{p}{i} starts at \excl{v}{i} and contains no further vertex of~$C$, $H$ lies in \excl{h}{i} in \Embx{i}.
  Hence, $H$ has consistent relative positions with respect to $C$ if and only if $\excl{h}{1} = \excl{h}{2}$, which in turn holds if and only if \EmbU satisfies the common-face constraint $\{\excl{v}{1}, \excl{v}{2}\}$.
\end{proof}

Next, we use common-face constraints to establish local biconnectivity.
Note that we no longer require $(\G1, \G2)$ to be exclusive-connected, as this property was only needed to define fixation pairs, and, in fact, the following reduction does not preserve it.

\begin{lemma}
  \label{lm:normalization}
  Let $(\G1, \G2, \mc F)$ be an instance of \CRCF such that $(\G1, \G2)$ is tidy and almost locally biconnected.
  In polynomial time, we can compute an equivalent instance $(\G1', \G2', \mc F')$ of \CRCF such that $(\G1', \G2')$ is tidy and locally biconnected.
\end{lemma}
\begin{proof}
  Let $v$ be a purely shared vertex such that $\equiv_v$ has at least two equivalence classes.
  As~$(\G1, \G2)$ is almost locally biconnected, one of them is trivial, say $\{e\}$ with $e = vw$.
  Then the split component of $v$ that contains $e$ has no other edge at $v$, both in \G1 and in \G2, i.e., $e$ is a bridge of \G1, of \G2, and thus of \GI.
  Let $C$ be the shared component that contains $e$, and let $C_v$ and $C_w$ be the connected components of $C - e$ that contain $v$ and $w$, respectively.
  We call a constraint in $\mc F$ \emph{crossing} if it contains vertices of both $C_v$ and $C_w$.
  We remove $e$ and replace all crossing constraints by the two constraints
  \begin{equation*}
    F_v \coloneqq \{v\} \cup \bigcup_{F} (F \cap V(C_v)), \qquad
    F_w \coloneqq \{w\} \cup \bigcup_{F} (F \cap V(C_w)),
  \end{equation*}
  where $F$ ranges over all crossing constraints in $\mathcal F$; see \Cref{fig:deleteBridge}.
  Note that $F_v$ and $F_w$ may contain more than two vertices even if all constraints in $\mc F$ have only two, as they combine all crossing constraints.
  If $F_v$ or $F_w$ consists of a single vertex, e.g., if no constraint is crossing, we omit it, as it is trivially satisfied.
  Let $(\G1', \G2', \mc F')$ denote the resulting instance.

  \begin{figure}
    \centering
    \begin{subfigure}[t]{0.48\textwidth}
      \centering
      \includegraphics[page=1]{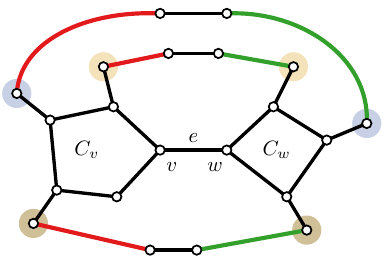}
      \caption{}
    \end{subfigure}
    \hfill
    \begin{subfigure}[t]{0.48\textwidth}
      \centering
      \includegraphics[page=2]{figures/deleteBridge}
      \caption{}
    \end{subfigure}
    \caption{Establishing local biconnectivity at a vertex $v$ with the trivial equivalence class $\{e\}$, where $e = vw$ is a bridge.
      \textbf{(a)}~The fixation pairs of the three other shared components with respect to $C$ form crossing constraints, whose vertices are shaded blue, orange, and brown, respectively.
      \textbf{(b)}~After removing $e$, the crossing constraints are replaced by the constraints $F_v$ and $F_w$, whose vertices are shaded purple and light blue, respectively.}
    \label{fig:deleteBridge}
  \end{figure}

  \begin{claim}
    \label{cl:deleteBridge}
    The instance $(\G1', \G2', \mc F')$ is equivalent to $(\G1, \G2, \mc F)$.
    Moreover, $(\G1', \G2')$ is tidy, and for every purely shared vertex $u$, the equivalence relation $\equiv_u$ is obtained from the one in $(\G1, \G2)$ by removing the class $\{e\}$ if $u \in \{v, w\}$, and is unchanged otherwise.
  \end{claim}
  \begin{claimproof}
    For the equivalence, first let \EmbU be a solution of $(\G1, \G2, \mc F)$.
    Removing $e$ from~\Embx1 and~\Embx2 preserves planarity and consistent edge orderings.
    As $e$ is a bridge of $C$, it is incident to a single face $f_e$ of $\EmbI[C]$, which is the only face incident to vertices of both $C_v$ and $C_w$.
    Removing $e$ splits $f_e$ into a face of $\EmbI[C_v]$ and a face of $\EmbI[C_w]$ that are incident to all vertices of $f_e$ in $C_v$ and in $C_w$, respectively, and it keeps all other faces.
    Hence, every constraint that is not crossing remains satisfied, and, as every crossing constraint is satisfied by $f_e$, so are~$F_v$ and $F_w$.

    Conversely, let $\EmbU' = (\Embx1', \Embx2')$ be a solution of $(\G1', \G2', \mc F')$, and let $f_v$ and $f_w$ be faces of~$\EmbI'[C_v]$ and $\EmbI'[C_w]$ that satisfy $F_v$ and $F_w$, respectively.
    We choose a gap of $\EmbI'(v)$ that lies in~$f_v$ and a gap of $\EmbI'(w)$ that lies in $f_w$, and we reinsert $e$ into these two gaps in both~$\Embx1'$ and $\Embx2'$.
    This is possible, as $v$ is purely shared and thus $\Embx1'(v) = \Embx2'(v) = \EmbI'(v)$, and analogously for $w$ if $w$ is purely shared.
    Otherwise, $w$ is incident to an exclusive edge, which, as $\deg_{\GU}(w) \leq 2$ by tidiness, is its only edge other than $e$.
    Hence, $C_w = \{w\}$, and we may reinsert $e$ at $w$ arbitrarily.
    As $v$ and $w$ lie in distinct connected components of~$\G{i}'$, the resulting embeddings are planar. 
    Moreover, they have consistent edge orderings by construction.
    The reinsertion merges $f_v$ and $f_w$ into a single face $f$ of $\EmbI[C]$ that is incident to all vertices of both faces, and it keeps all other faces.
    Hence, every crossing constraint is satisfied by $f$, as it is contained in $F_v \cup F_w$, and all other constraints remain satisfied.

    It remains to show that $(\G1', \G2')$ is tidy and that the equivalence relations $\equiv_u$ change as stated.
    Removing a shared edge preserves tidiness.
    Let $u$ be a purely shared vertex, let~$i \in \{1,2\}$, and let $a$ and $b$ be neighbors of $u$ via edges other than $e$.
    As $a$ and $b$ are connected via $u$ in $\G{i} - e$, they lie in the same connected component of $\G{i} - e$, and thus no path between them in $\G{i} - u$ uses the bridge $e$.
    Hence, $\equiv^i_u$ does not change on the edges other than $e$.
    As $e$ is a bridge of \G1 and \G2, $\{e\}$ is an equivalence class not only of $\equiv_v$ but also of~$\equiv_w$.
  \end{claimproof}

  By \Cref{cl:deleteBridge}, the resulting instance is again tidy and almost locally biconnected, and the number of equivalence classes of $\equiv_v$ decreases.
  We repeat this step as long as some purely shared vertex has at least two equivalence classes.
  As each step removes an edge, we obtain after at most $|E(\GU)|$ steps an equivalent instance that is tidy and locally biconnected.
\end{proof}

Recall that the reduction of \Cref{lm:normalization} creates constraints with more than two vertices, which may be spread over several blocks of their shared component.
For the translation into well-behaved partial constraints in \Cref{sec:partialConstraints}, we additionally ensure that every constraint with more than two vertices lies in a single block of its shared component.
To this end, we replace every constraint that does not lie in a single block by pairs of its vertices.

\begin{lemma}
  \label{lm:decompose}
  Let $(\G1, \G2, \mc F)$ be an instance of \CRCF.
  In polynomial time, we can compute an equivalent instance $(\G1, \G2, \mc F')$ of \CRCF such that every constraint in $\mc F'$ with more than two vertices lies in a single block of its shared component.
\end{lemma}
\begin{proof}
  Let $F \in \mc F$ be a constraint of a shared component $C$ whose vertices do not all belong to a common block of $C$.
  We replace $F$ by the constraints $\{x, y\}$ for all $x, y \in F$ that do not belong to a common block of $C$.
  This yields polynomially many constraints and does not change the graphs.
  It remains to show that a planar embedding \Emb of $C$ has all vertices of $F$ on a common face if and only if, for all $x, y \in F$ that do not belong to a common block of $C$, the vertices $x$ and $y$ lie on a common face of \Emb.

  The condition is clearly necessary.
  Conversely, assume that it holds, and let $c$ be a cutvertex of $C$ that separates two vertices of $F$.
  Let $S_1, \dots, S_l$ denote the split components of $c$ that contain vertices of $F \setminus \{c\}$.
  By assumption, each pair of vertices in $F$ that are separated by $c$ lies on a common face of \Emb, as they belong to distinct blocks.
  Consider a pair of distinct split components $S_i, S_j$.
  Note that, because $c$ is a cutvertex, at most one face of~\Emb is incident to vertices of both $S_i - c$ and $S_j - c$, and this face is also incident to $c$.
  Hence, all vertices of $F$ that are contained in $S_i$ or $S_j$ share a unique face $f_{i, j}$.
  It remains to show that this face coincides for all pairs of the split components $S_1, \dots, S_l$.
  To this end, consider pairwise distinct split components $S_i, S_j, S_k$.
  Because $S_j - c$ and $S_k - c$ share a face of \Emb, they lie in the same face $\varphi$ of $\Emb[S_i]$.
  Since $c$ is not a cutvertex of $S_i$, at most one face of \Emb that lies in $\varphi$ is incident to vertices of $S_i - c$.
  Both $f_{i,j}$ and $f_{i,k}$ are such faces, and thus~$f_{i,j} = f_{i,k}$.
  Hence, $f_{i,j}$ is the same face $f$ for all $i \neq j$.
  As every vertex of $F \setminus \{c\}$ lies in one of $S_1, \dots, S_l$ and $f$ is also incident to $c$, $f$ is incident to all vertices of $F$.
\end{proof}

By \Cref{lm:preprocessing,lm:fixationEdges,lm:normalization,lm:decompose}, every instance of \SEFE can thus be reduced in polynomial time to an equivalent instance $(\G1, \G2, \mc F)$ of \CRCF such that $(\G1, \G2)$ is tidy and locally biconnected and every constraint with more than two vertices lies in a single block of its shared component.

\subsection{From Common Faces to Partial Constraints}
\label{sec:partialConstraints}
\begin{figure}
  \centering
  \begin{subfigure}[t]{0.48\textwidth}
    \centering
    \includegraphics[page=1]{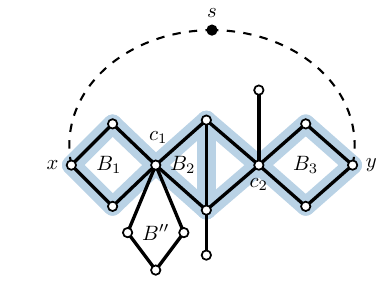}
    \caption{}
  \end{subfigure}
  \hfill
  \begin{subfigure}[t]{0.48\textwidth}
    \centering
    \includegraphics[page=2]{figures/sharedConstraints}
    \caption{}
  \end{subfigure}
  \caption{A connected graph $G$ and $F = \{x, y\}$, where the blocks $B_1$, $B_2$, and $B_3$ that an~$x$-$y$-path visits are highlighted.
    \textbf{(a)}~An embedding in which $x$ and $y$ share a face, and the vertex~$s$ used to encode the second property of \Cref{lm:sharedConstraints}.
    \textbf{(b)}~An embedding with the same embedding of~$U$, in which the edges of $B_1$ and $B_2$ lie in distinct gaps between the edges of $B''$ around $c_1$.
    This violates the first property of \Cref{lm:sharedConstraints}, and $x$ and $y$ do not share a face.}
  \label{fig:sharedConstraints}
\end{figure}

We now translate the constraints of \Cref{lm:decompose} into constraints on the rotations of the shared graph.
To this end, consider a connected graph $G$ and a set $F \subseteq V(G)$ with $|F| \geq 2$ such that $F$ has only two vertices or lies in a single block of $G$.
Let $x, y \in F$ be distinct, and let~$P$ be an $x$-$y$-path in $G$.
Let $B_1, \dots, B_k$ be the blocks of $G$ that contain edges of $P$, in the order in which $P$ visits them, and, for $i \in \{1, \dots, k-1\}$, let $c_i$ be the cutvertex of $G$ shared by $B_i$ and $B_{i+1}$; see \Cref{fig:sharedConstraints}.
These definitions depend neither on $P$ nor on the choice of~$x$ and~$y$.
Indeed, if $|F| = 2$, the pair $x, y$ is unique, and $B_1, \dots, B_k$ are the blocks on the path between~$x$ and~$y$ in the block-cut tree of $G$.
Otherwise, $F$ lies in a single block of~$G$, and we have~$k = 1$.
We let $U \coloneqq B_1 \cup \dots \cup B_k$.
Note that the cutvertices of $U$ are exactly $c_1, \dots, c_{k-1}$, that each of them belongs to exactly two blocks of $U$, and that none of them belongs to $F$.

\begin{lemma}
  \label{lm:sharedConstraints}
  A planar embedding \Emb of $G$ has all vertices of $F$ on a common face if and only if the following two properties hold.
  \begin{enumerate}
    \item\label{it:gapProperty} For every $i \in \{1, \dots, k-1\}$ and every block $B'' \notin \{B_i, B_{i+1}\}$ of $G$ incident to $c_i$, the edges of $B_i$ and $B_{i+1}$ lie in the same gap between the edges of $B''$.
    \item\label{it:faceProperty} All vertices of $F$ lie on a common face of $\Emb[U]$.
  \end{enumerate}
\end{lemma}
\begin{proof}
  The second property is clearly necessary, and so is the first, as a violating block $B''$ would contain a cycle through $c_i$ that separates $x$ from $y$.
  Conversely, assume that they hold, and let $f$ be a face of $\Emb[U]$ that is incident to all vertices of $F$.
  As $U$ is a connected union of blocks of $G$, every connected component $X$ of $G - V(U)$ is attached to a single vertex $v$ of~$U$, and the edges between $v$ and $X$ belong to a single block $B_X$ of $G$.
  In \Emb, $X$ lies in a single face of $\Emb[U]$, and, as $X$ is attached only at $v$, it can split this face only if two gaps of the rotation of $v$ in $\Emb[U]$ lie in this face and $X$ has edges in both of them.
  Two gaps at the same vertex lie in a common face of $\Emb[U]$ only at a cutvertex $c_i$ of $U$, where they separate the edges of~$B_i$ from those of~$B_{i+1}$, so this would contradict the first property for $B'' = B_X$.
  Hence, no component splits $f$, and $f$ yields a face of \Emb that is incident to all vertices of~$F$.
\end{proof}

We refer to the first property of \Cref{lm:sharedConstraints} as the \emph{gap property} and to the second one as the \emph{face property}.

\subsubsection{Partial Constraints and Synchronizations}
\label{sec:constraintDefs}
Whether a set of vertices shares a face depends on the embedding of large parts of the graph, i.e., common-face constraints are somewhat global.
Our goal is to reformulate them as local constraints on the rotations of single vertices, which communicate via synchronizations.

For a vertex $v$ of a graph $G$, a \emph{partial constraint} is a PC-tree $T$ whose leaves are (not necessarily all) edges incident to $v$.
A planar embedding $\Emb$ of $G$ \emph{satisfies} $T$ if $\Emb(v)$ satisfies $T$, and the \emph{rotation} of an inner node of $T$ in \Emb is its rotation in the restriction of $\Emb(v)$ to $L(T)$.

A \emph{binary constraint system} is a set of equations $a = b$ and inequations $a \neq b$ between binary variables.
We use binary constraint systems over the flips of C-nodes (and later also of additional vertices whose rotation is fixed up to reversal), where the variable of a C-node is~1 if and only if it is flipped.
Note that a variable $y$ can be eliminated by replacing the constraints that contain $y$ with the equations and inequations they imply between the variables that $y$ is related to.
Whenever a C-node is removed from an instance, we implicitly eliminate its variable.

A \emph{P-node synchronization} is a tuple $\omega = (\mu_1, \mu_2, \lambda, x)$, where $\mu_1$ and $\mu_2$ are P-nodes of partial constraints, $\lambda$ is a bijection from the edges incident to $\mu_1$ to the edges incident to~$\mu_2$, and $x \in \{0,1\}$.
We call $\omega$ \emph{order-preserving} if $x = 0$ and \emph{order-reversing} otherwise.
Two rotations of $\mu_1$ and $\mu_2$ \emph{satisfy} $\omega$ if $\lambda$ maps the rotation of $\mu_1$ to the rotation of $\mu_2$ (if $x = 0$) or to its reverse (if $x = 1$), and we then also say that $\mu_1$ and $\mu_2$ are ordered \emph{$x$-consistently} under $\lambda$.
Let $\Emb$ be a planar embedding that satisfies a set of partial constraints.
Then $\Emb$ \emph{satisfies} a binary constraint system over the flips of their C-nodes if the flips induced by $\Emb$ satisfy it, and $\Emb$ \emph{satisfies} a P-node synchronization between their P-nodes if the rotations induced by $\Emb$ satisfy it.
We refer to the equations and inequations of a binary constraint system and to P-node synchronizations as \emph{synchronization constraints}.

\subsubsection{From the Gap and Face Property to Partial Constraints}
We now encode the gap property and the face property by partial constraints at the vertices of $G$ together with synchronization constraints.
More precisely, every partial constraint should have as leaves the edges of a single block at its vertex plus at most one further edge, and every P-node synchronization should only relate nodes at the same vertex or at two vertices of a common block, thus catering to \Cref{inv:partialConstraints,inv:sync}. 
We translate both properties separately.

\begin{figure}
  \centering
  \begin{subfigure}[t]{0.48\textwidth}
    \centering
    \includegraphics[page=1]{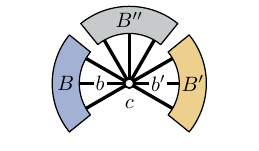}
    \caption{}
  \end{subfigure}
  \hfill
  \begin{subfigure}[t]{0.48\textwidth}
    \centering
    \includegraphics[page=2]{figures/encoding}
    \caption{}
  \end{subfigure}
  \caption{Encoding the gap property at the cutvertex $c = c_i$ of the blocks $B = B_i$ and $B' = B_{i+1}$, where $B''$ is another block of $G$ incident to $c$.
    \textbf{(a)}~A rotation of $c$ in which the edges of $B$ and~$B'$ lie in the same gap between the edges of $B''$, where the blocks are shaded.
    \textbf{(b)}~The partial constraints~$R_B^{B''}$ and $R_{B'}^{B''}$, whose leaves are colored according to the block of their edge and whose P-nodes are synchronized such that $b$ and $b'$ lie in the same gap between the edges of $B''$.
    Here and in the following figures, P-node synchronizations are drawn as light green dashed curves.}
  \label{fig:encodingGap}
\end{figure}

\subparagraph{The gap property.}
Consider $i \in \{1, \dots, k-1\}$, let $c \coloneqq c_i$, $B \coloneqq B_i$, and $B' \coloneqq B_{i+1}$, and fix edges $b \in E_B(c)$ and $b' \in E_{B'}(c)$; see \Cref{fig:encodingGap}(a).
For every other block $B''$ of $G$ incident to~$c$ with $|E_{B''}(c)| \geq 2$, let $R_B^{B''}$ be the partial constraint at $c$ that consists of a single P-node~$p_B$ with leaves $E_{B''}(c) \cup \{b\}$, and let $R_{B'}^{B''}$ be defined analogously for $b'$ with P-node $p_{B'}$.
We synchronize $p_B$ and $p_{B'}$ by the order-preserving P-node synchronization~$(p_B, p_{B'}, \lambda, 0)$, where~$\lambda$ is the identity on $E_{B''}(c)$ and maps $b$ to $b'$; see \Cref{fig:encodingGap}(b).
We let $\mc T^1_F$ contain the partial constraints $R_B^{B''}$ and $R_{B'}^{B''}$ for all such $i$ and $B''$, and we let $\mc X^1_F$ contain their synchronizations.

\begin{lemma}
  \label{lm:gapProperty}
  A planar embedding \Emb of $G$ has the gap property if and only if it satisfies $\mc T^1_F$ and $\mc X^1_F$.
\end{lemma}
\begin{proof}
  The gap property always holds for a block $B''$ with $|E_{B''}(c)| = 1$, and every partial constraint of $\mc T^1_F$ is satisfied by every rotation.
  Now consider $c$, $B$, $B'$, and $B''$ as in the construction.
  As $B''$ does not alternate with $B$ around $c$, the edges of $B$ lie in the gap between the edges of $B''$ that contains $b$, which is determined by the rotation of~$p_B$, and analogously for~$B'$.
  Hence, the gap property holds for $B''$ if and only if the rotations of $p_B$ and $p_{B'}$ correspond to each other under $\lambda$, i.e., if and only if \Emb satisfies the synchronization~$(p_B, p_{B'}, \lambda, 0)$.
\end{proof}

\subparagraph{The face property.}
Let $H \coloneqq U + s$, where $s$ is a new vertex that is adjacent to all vertices of $F$.
Note that $H$ is biconnected, and that \Emb has the face property if and only if $\Emb[U]$ extends to a planar embedding of $H$.
Let $\mc S$ be the SPQR-tree of $H$, whose parallels have the following structure.
\begin{lemma}
  \label{lm:parallelsH}
  Let $\mu$ be a parallel of $\mc S$.
  Then the poles $u$ and $w$ of $\mu$ are vertices of $U$ that belong to a common block $B_\mu$ of $U$, and every virtual edge of $\mu$ that does not contain $s$ is a split component of $\{u, w\}$ in $B_\mu$.
\end{lemma}
\begin{proof}
  For every vertex $a$ of $U$, the graph $H - \{a, s\} = U - a$ is connected unless $a$ is a cutvertex of~$U$, in which case it has two connected components and $a \notin F$.
  Hence, $\{a, s\}$ has at most two split components in $H$, and $s$ is no pole of $\mu$.
  The virtual edges of $\mu$ yield at least three internally disjoint $u$-$w$-paths in $H$, at most one of which contains $s$, and thus~$u$ and $w$ belong to a common block $B_\mu$ of $U$.
  Now let $X$ be a virtual edge of $\mu$ that does not contain $s$.
  As $H$ is biconnected, every edge of $X$ lies on a cycle of $U$ through another virtual edge of $\mu$ that does not contain $s$, and hence $X$ is contained in $B_\mu$.
  Since $X$ is a split component of $\{u, w\}$ in $H$, it is also one in $B_\mu$.
\end{proof}

\begin{figure}[t]
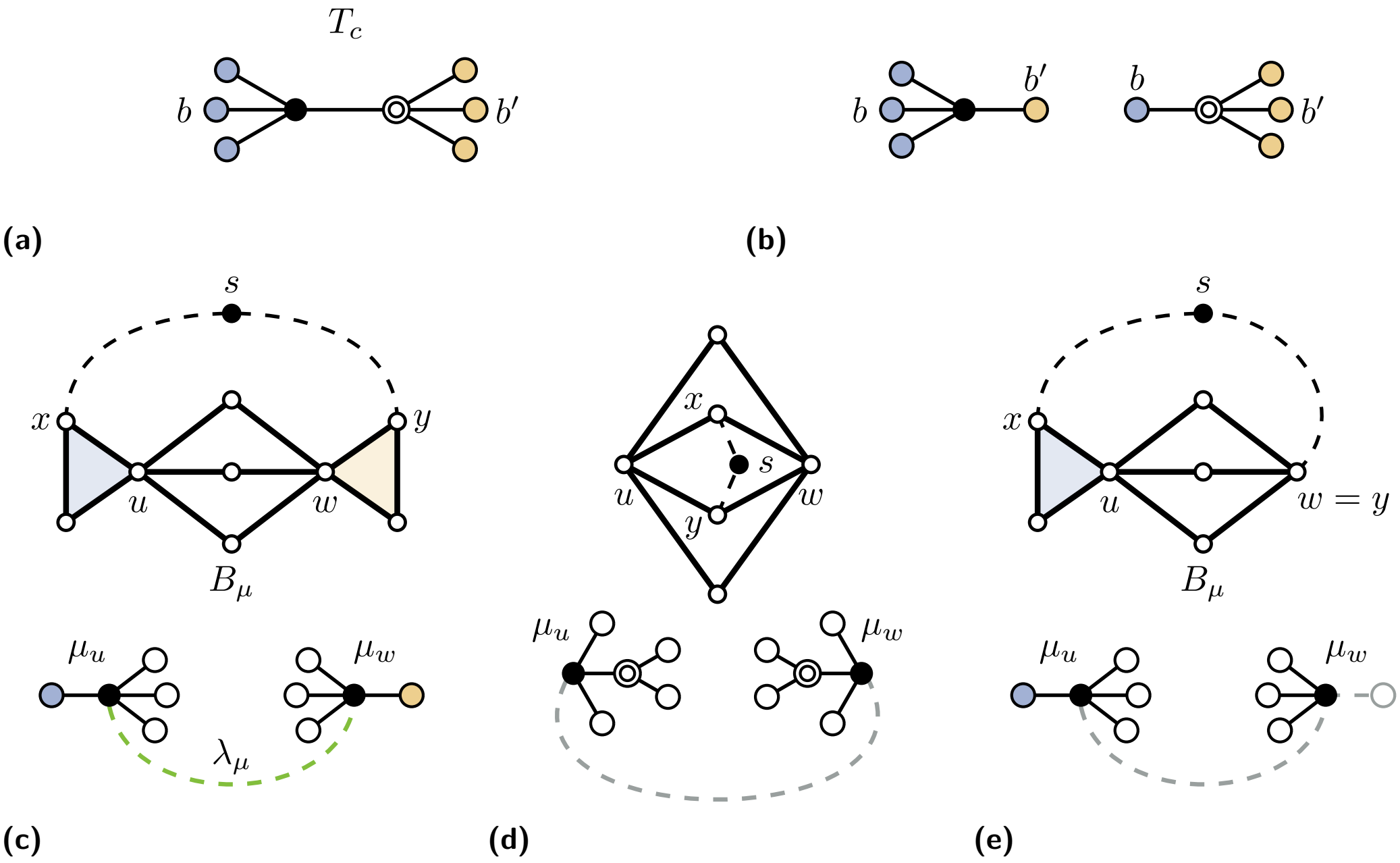

  \centering
  \begin{subfigure}[t]{0.48\textwidth}
    \centering
    \includegraphics[page=3]{figures/encoding}
    \caption{}
  \end{subfigure}
  \hfill
  \begin{subfigure}[t]{0.48\textwidth}
    \centering
    \includegraphics[page=4]{figures/encoding}
    \caption{}
  \end{subfigure}

  \begin{subfigure}[t]{0.32\textwidth}
    \centering
    \includegraphics[page=5]{figures/encoding}
    \caption{}
  \end{subfigure}
  \hfill
  \begin{subfigure}[t]{0.32\textwidth}
    \centering
    \includegraphics[page=6]{figures/encoding}
    \caption{}
  \end{subfigure}
  \hfill
  \begin{subfigure}[t]{0.32\textwidth}
    \centering
    \includegraphics[page=7]{figures/encoding}
    \caption{}
  \end{subfigure}
  \caption{Encoding the face property, where the leaves are colored according to the block of their edge and the edges of $s$ are dashed.
    \textbf{(a)}~A possible embedding tree $T_c$ of $c$ in $H$ for the cutvertex $c$ of \Cref{fig:encodingGap}, in which an edge separates the edges of $B$ from the edges of $B'$.
    \textbf{(b)}~The two projections of $T_c$ to $E_B(c) \cup \{b'\}$ and to $E_{B'}(c) \cup \{b\}$, which replace $T_c$.
    \textbf{(c)}~A block $B_\mu$ of $U$, where the poles~$u$ and $w$ of $\mu$ are cutvertices of $U$ and the adjacent blocks of $U$ are shaded.
    The parallel $\mu$ with poles~$u$ and $w$ yields the P-nodes $\mu_u$ and $\mu_w$, whose order-reversing synchronization ensures that the adjacent blocks lie in the same face of $B_\mu$.
    \textbf{(d)}~A block that contains both vertices of $F = \{x, y\}$.
    The virtual edge $\varepsilon_s$ of $\mu$ that contains $s$ also contains edges of the block, and the synchronization (gray) is implied by the planarity of the block and thus omitted.
    \textbf{(e)}~A block $B_\mu$ of~$U$, where the pole $u$ of $\mu$ is a cutvertex of $U$ and the pole $w = y$ belongs to $F$.
    The only edge of~$\varepsilon_s$ at $w$ is $ws$, so~$\varepsilon_s$ disappears from $\mu_w$ by the projection, and the synchronization is omitted.}
  \label{fig:encodingExt}
\end{figure}

We use the embedding representation of $H$~\cite[Section~4.1]{Blaesius16}, which we briefly recall in the following.
For $v \in V(H)$, let $T_v$ be the embedding tree of $v$.
The P-nodes of $T_v$ stem from the parallels of $\mc S$ with pole $v$, and the C-nodes of $T_v$ stem from the rigids of $\mc S$ that contain~$v$.
For a P-node $\mu_v$ of $T_v$ that stems from a parallel $\mu$, we identify the edges incident to $\mu_v$ with the virtual edges of $\mu$ that they correspond to.
As $s$ is no pole of $\mu$, exactly one virtual edge of $\mu$ contains $s$, and we denote it by $\varepsilon_s$.
A rotation system of $H$ is planar if and only if it satisfies every embedding tree, the flips of all C-nodes that stem from the same rigid of~$\mc S$ are synchronized, and, for every parallel $\mu$ of $\mc S$ with poles $u$ and $w$, the two P-nodes $\mu_u$ and $\mu_w$ that stem from $\mu$ satisfy the order-reversing P-node synchronization $(\mu_u, \mu_w, \lambda_\mu, 1)$, where $\lambda_\mu$ is the bijection defined by the virtual edges of $\mu$.
We turn this representation into constraints on the planar embeddings of $G$ as follows.
First, we derive the partial constraints from the embedding trees.
\begin{itemize}
  \item As $s$ and its incident edges do not belong to $G$, we omit $T_s$, and, for every $v \in F$, we replace $T_v$ with its projection to the edges of $U$ incident to $v$.
    Nodes of degree~3 may disappear due to the projection, and P-nodes may lose the virtual edge that contains $s$.
  \item Consider $i \in \{1, \dots, k-1\}$ and $c$, $B$, $B'$, $b$, and $b'$ as above.
    We replace $T_c$ with its projections to $E_B(c) \cup \{b'\}$ and to $E_{B'}(c) \cup \{b\}$; see \Cref{fig:encodingExt}(a) and~(b).
    This loses no information, for the following reason.
    As $B - c$ and $B' - c$ are connected only via $s$ in $H - c$, the edges of $E_B(c)$ are consecutive around $c$ in every planar embedding of $H$.
    Moreover, for every rigid of $\mc S$ that contains $c$, the virtual edges at $c$ that do not contain $s$ are all on the side of $B$ or all on the side of $B'$, as the skeleton remains connected after removing $c$ and $s$ (or the virtual edge containing $s$).
    Hence, no C-node of $T_c$ splits $E_B(c)$ and $E_{B'}(c)$, and an edge of $T_c$ separates the leaves $E_B(c)$ from the leaves $E_{B'}(c)$.
    Since $B$ and $B'$ do not alternate around $c$ in a planar embedding of $G$, such an embedding satisfies $T_c$ if and only if it satisfies both projections.
    Moreover, every inner node of $T_c$ corresponds to a node of exactly one of these projections, which has the same rotation.
\end{itemize}
We let $\mc T^2_F$ contain the resulting trees for all vertices of $U$.
Next, we translate the synchronizations between the nodes of these trees.
\begin{itemize}
  \item For every rigid of $\mc S$, we add to $\mc C_F$ the equations and inequations that synchronize the flips of its remaining C-nodes (after the projections).
  \item Consider a parallel $\mu$ of $\mc S$ with poles $u$ and $w$, and let $B_\mu$ be the block of $U$ that contains $u$ and $w$ (\Cref{lm:parallelsH}).
    We add $(\mu_u, \mu_w, \lambda_\mu, 1)$ to $\mc X^2_F$ if and only if $u$ and $w$ are cutvertices of $U$ and the virtual edge $\varepsilon_s$ of $\mu$ contains no edge of $B_\mu$.
    Intuitively, $U$ then enters and leaves $B_\mu$ at $u$ and $w$, and, at each of the two poles, $\varepsilon_s$ contains exactly the edges of the other block of $U$, which are represented by a single leaf after the replacement above.
    As we show below, all other synchronizations are implied by the planarity of the embedding; see \Cref{fig:encodingExt}(c)--(e).
\end{itemize}

\begin{lemma}
  \label{lm:faceProperty}
  A planar embedding \Emb of $G$ has the face property if and only if it satisfies $\mc T^2_F$, $\mc C_F$, and $\mc X^2_F$.
\end{lemma}
\begin{proof}
  By construction, \Emb satisfies $\mc T^2_F$ if and only if it satisfies the projections of the embedding trees $T_v$ to the edges of $U$, where corresponding nodes have the same rotations.
  We therefore work with these projections in the following.
  If \Emb has the face property, a planar embedding of $H$ that extends $\Emb[U]$ satisfies the embedding representation of $H$, i.e., all embedding trees and all synchronizations between their nodes.
  As corresponding nodes have the same rotations, \Emb thus satisfies $\mc T^2_F$, and it satisfies $\mc C_F$ and $\mc X^2_F$, as they consist of some of these synchronizations.

  Conversely, assume that \Emb satisfies these constraints.
  We construct a planar embedding~$\Emb_H$ of $H$ by choosing an embedding of the skeleton of each node $\mu$ of $\mc S$.
  Our goal is that every node of the projected embedding trees has the same rotation in $\Emb_H$ as in \Emb, which implies that $\Emb_H$ extends $\Emb[U]$.
  Skeletons of series and Q-nodes have a unique embedding, and thus it remains to consider rigids and parallels.

  If $\mu$ is a rigid, we choose the flip of its remaining C-nodes in \Emb, which is well-defined by~$\mc C_F$, or an arbitrary flip if none of them remains.

  Let $\mu$ be a parallel with poles $u$ and $w$.
  We need a cyclic order $\sigma$ of its virtual edges that induces the rotation of $\mu_u$ and the reverse of the rotation of $\mu_w$ in \Emb.
  The projection removes $\varepsilon_s$ from $\mu_u$ if and only if the only edge of $\varepsilon_s$ at $u$ is $us$.
  If $\mu_u$ keeps only two virtual edges, it is suppressed, and we then consider its rotation to be the unique cyclic order of these two.
  The same applies to $\mu_w$.
  If only one of $\mu_u$ and $\mu_w$ loses $\varepsilon_s$, we assume without loss of generality that it is $\mu_w$.
  We let $\sigma$ be the order induced by the rotation of $\mu_u$, where we insert $\varepsilon_s$ at an arbitrary position if $\mu_u$ lost it.
  It remains to show that $\sigma$ also induces the reverse of the rotation of $\mu_w$, for which we distinguish the following three cases.

  \emph{Case~1.}
  If the synchronization of $\mu_u$ and $\mu_w$ was kept, the claim holds by $\mc X^2_F$; see \Cref{fig:encodingExt}(c).

  In the remaining two cases, the synchronization was omitted, and we use the split components of $\{u, w\}$ in $B_\mu$, whose orders around $u$ and around $w$ are reverse to each other in $\Emb[B_\mu]$.
  By \Cref{lm:parallelsH}, every virtual edge of $\mu$ other than $\varepsilon_s$ is one of these split components.

  \emph{Case~2.}
  If $\varepsilon_s$ contains edges of $B_\mu$, the split components in $\varepsilon_s$ have consecutive edges around $u$ and around $w$ by the projections of $T_u$ and $T_w$, and thus the rotations of $\mu_u$ and~$\mu_w$ are reverse to each other under $\lambda_\mu$; see \Cref{fig:encodingExt}(d).

  \emph{Case~3.}
  Otherwise, $\varepsilon_s$ contains no edge of $B_\mu$, and, as the synchronization was omitted, some pole $a$ of $\mu$ is not a cutvertex of $U$.
  All edges of $a$ in $U$ belong to $B_\mu$, so its only edge in $\varepsilon_s$ is $as$, i.e., $a$ lies in $F$ and $\mu_a$ loses $\varepsilon_s$.
  As we assumed that $\mu_w$ loses $\varepsilon_s$ if only one P-node does, $\mu_w$ thus loses $\varepsilon_s$.
  Hence, the virtual edges at $\mu_w$, and those at $\mu_u$ except possibly $\varepsilon_s$, correspond exactly to the split components, which again yields the claim; see \Cref{fig:encodingExt}(e).
\end{proof}

\subparagraph{Summary.}
We let $\mc T_F \coloneqq \mc T^1_F \cup \mc T^2_F$ and $\mc X_F \coloneqq \mc X^1_F \cup \mc X^2_F$.
Note that $\mc C_F$ needs no such union, as the gap property yields no equations or inequations.
Combining \Cref{lm:sharedConstraints,lm:gapProperty,lm:faceProperty} yields the following.

\begin{lemma}
  \label{lm:constraints}
  Let $G$ be a connected graph and let $F \subseteq V(G)$ with $|F| \geq 2$ such that $F$ has only two vertices or lies in a single block of $G$.
  A planar embedding \Emb of $G$ has all vertices of $F$ on a common face if and only if \Emb satisfies $\mc T_F$, $\mc C_F$, and $\mc X_F$.
\end{lemma}

\subsection{Consistent Constrained Rotations}
\label{sec:ccr}

In this subsection, we collect the constraints derived in \Cref{sec:partialConstraints} in a single problem.
This problem keeps the requirement of consistent edge orderings, but replaces common-face constraints with partial constraints and synchronizations between them as described above.

In the problem \CCRl (\CCR), we are given an instance $I = (\G1, \G2, \mc T, \mc C, \mc X)$, where
\begin{enumerate}
  \item $(\G1, \G2)$ is a tidy simultaneous graph,
  \item $\mc T$ is a set of partial constraints whose leaves are shared edges, where $\mc T(v)$ denotes the set of partial constraints in $\mc T$ at a vertex $v$,
  \item $\mc C$ is a binary constraint system over the flips of the C-nodes of the partial constraints in~$\mc T$, and
  \item $\mc X$ is a set of P-node synchronizations between P-nodes of partial constraints in $\mc T$.
\end{enumerate}
A pair $\EmbU = (\Embx1, \Embx2)$ of planar embeddings of \G1 and \G2 is a \emph{solution} of $I$ if
\begin{enumerate}
  \item \EmbU has consistent edge orderings (as $(\G1, \G2)$ is tidy, this holds if and only if $\Embx1(v) = \Embx2(v)$ for every vertex $v$ with $\deg_{\GU}(v) \geq 3$),
  \item \Embx1 satisfies every partial constraint in $\mc T$, and
  \item \Embx1 satisfies $\mc C$ and $\mc X$.
\end{enumerate}
Since the leaves of all partial constraints are shared edges, the first condition implies that replacing \Embx1 by \Embx2 in the last two conditions yields an equivalent definition.

It is easy to show that \CCR is NP-complete in general.
\begin{lemma}
  \label{lm:ccrHard}
  \CCRl is NP-complete.
\end{lemma}
\begin{proof}
  We reduce from \textsc{Betweenness}~\cite{Opatrny79}, which asks whether a ground set $X$ admits a linear order that contains every triple $(a, b, c)$ of a given set $T$ in the order $a, b, c$ or its reverse.
  We let $\G1 = \G2$ be a star whose center $v$ has an edge $e_x$ for every $x \in X$ and one further edge $e_\infty$, and, for every triple $(a, b, c) \in T$, we add a partial constraint at $v$ that consists of a single C-node with the leaves $e_a, e_b, e_c, e_\infty$ in this cyclic order.
  Cutting the rotation of $v$ at~$e_\infty$ yields a linear order of $X$, and the rotation satisfies the partial constraint of a triple if and only if this linear order contains the triple in its order or its reverse.
  Membership in NP is clear, as a solution can be verified in polynomial time.
\end{proof}

However, we will show that instances of \CCR that we obtain from \CRCF are well-behaved, as their partial constraints and synchronization constraints have a very restricted structure.

We now describe the reduction from \CRCF to \CCR.
Let $I = (\G1, \G2, \mc F)$ be an instance of \CRCF such that $(\G1, \G2)$ is tidy and every constraint in $\mc F$ with more than two vertices lies in a single block of its shared component.
For every $F \in \mc F$, applying the construction of \Cref{sec:partialConstraints} to the shared component $C$ of $F$ and to $F$ yields the sets $\mc T_F$, $\mc C_F$, and $\mc X_F$. 
Note that the leaves of the partial constraints in $\mc T_F$ are edges of $C$ and thus shared edges.
We define the instance $\mathrm{CCR}(I) \coloneqq (\G1, \G2, \mc T, \mc C, \mc X)$ of \CCR with
\begin{equation*}
  \mc T \coloneqq \bigcup_{F \in \mc F} \mc T_F, \qquad
  \mc C \coloneqq \bigcup_{F \in \mc F} \mc C_F, \qquad
  \mc X \coloneqq \bigcup_{F \in \mc F} \mc X_F.
\end{equation*}
We treat partial constraints obtained for distinct constraints as distinct, even if they are identical PC-trees.
Clearly, $\mathrm{CCR}(I)$ can be computed in polynomial time.

\begin{lemma}
  \label{lm:ccrEquivalence}
  Let $I = (\G1, \G2, \mc F)$ be an instance of \CRCF such that $(\G1, \G2)$ is tidy and every constraint in $\mc F$ with more than two vertices lies in a single block of its shared component.
  Then the solutions of $I$ are exactly the solutions of $\mathrm{CCR}(I)$.
\end{lemma}
\begin{proof}
  Consider a pair $\EmbU = (\Embx1, \Embx2)$ of planar embeddings of \G1 and \G2 with consistent edge orderings, and let $F \in \mc F$ belong to a shared component $C$.
  Since the leaves of the partial constraints in $\mc T_F$ are edges of $C$, \Embx1 satisfies $\mc T_F$, $\mc C_F$, and $\mc X_F$ if and only if $\EmbI[C]$ does.
  By \Cref{lm:constraints}, this is the case if and only if all vertices of $F$ are incident to a common face of $\EmbI[C]$, i.e., if \EmbU satisfies $F$.
\end{proof}

The P-node synchronizations of $\mathrm{CCR}(I)$ have a very specific structure, which we capture with the following definition.
Let $I = (\G1, \G2, \mc T, \mc C, \mc X)$ be an instance of \CCR.
Consider a P-node synchronization $\omega = (\mu_1, \mu_2, \lambda, x) \in \mc X$, where $\mu_i$ is a P-node of $R_i \in \mc T(v_i)$ for~$i \in \{1,2\}$.
We say that $\omega$ is \emph{block-local} if, for some shared block $B$ incident to $v_1$ and $v_2$, each $R_i$ has the leaves $L(R_i) = E_B(v_i) \cup \{\ell_i\}$, where $\ell_i \notin E_B(v_i)$ is an edge whose leaf is adjacent to $\mu_i$, and $\lambda$ maps the edge $\mu_1 \ell_1$ to the edge $\mu_2 \ell_2$; see \Cref{fig:encodingGap,fig:encodingExt}.
In this case, the \emph{block part} of $\omega$ is its restriction to the edges incident to $\mu_1$ and $\mu_2$ other than $\mu_1 \ell_1$ and $\mu_2 \ell_2$, i.e., the requirement that the rotations of $\mu_1$ and $\mu_2$ restricted to these edges are $x$-consistent under $\lambda$.

The following lemma summarizes the overall reduction from \SEFE to \CCR.

\begin{lemma}
  \label{lm:CCR2}
  For an instance $I$ of \SEFE, we can compute in polynomial time an equivalent instance $\mathrm{CCR}^*(I) = (\G1, \G2, \mc T, \mc C, \mc X)$ of \CCR that has the following properties.
  \begin{enumerate}
    \item $(\G1, \G2)$ is tidy and locally biconnected,
    \item for every partial constraint $R \in \mc T(v)$ at a vertex $v$, there is a shared block $B$ incident to $v$ such that $L(R) = E_B(v)$ or $L(R) = E_B(v) \cup \{\ell\}$ for an edge $\ell \in E(v) \setminus E_B(v)$, and
    \item every P-node synchronization in $\mc X$ is block-local, and every planar embedding of \G1 that satisfies $\mc T$ satisfies its block part.
  \end{enumerate}
\end{lemma}
\begin{proof}
  By \Cref{lm:preprocessing,lm:fixationEdges,lm:normalization,lm:decompose}, we can compute in polynomial time an equivalent instance~$I' = (\G1, \G2, \mc F)$ of \CRCF such that $(\G1, \G2)$ is tidy and locally biconnected and every constraint in $\mc F$ with more than two vertices lies in a single block of its shared component.
  We let $\mathrm{CCR}^*(I) \coloneqq \mathrm{CCR}(I')$, which is equivalent to $I'$ by \Cref{lm:ccrEquivalence}.
  By construction, it satisfies Property~1.
  To show that it satisfies Properties~2 and~3, consider a constraint $F \in \mc F$.

  Every partial constraint $R_B^{B''} \in \mc T^1_F$ at a cutvertex $c$ has the leaves $E_{B''}(c) \cup \{b\}$.
  Its node~$p_B$ is involved only in the P-node synchronization $(p_B, p_{B'}, \lambda, 0)$, where $p_{B'}$ is the P-node of~$R_{B'}^{B''}$.
  As $\lambda$ maps $b$ to $b'$ and is the identity on $E_{B''}(c)$, this synchronization is block-local with the shared block $B''$.
  Its block part requires that $p_B$ and $p_{B'}$ order the edges of $E_{B''}(c)$ in the same way, which holds for every rotation of $c$, as both P-nodes belong to partial constraints at $c$.

  Every partial constraint in $\mc T^2_F$ at a vertex $v$ has the leaves $E_B(v)$ for the unique block~$B$ of $U$ incident to $v$, or, if $v$ is a cutvertex of $U$, the leaves $E_B(v) \cup \{\ell\}$ for one of the two blocks $B$ of $U$ incident to $v$ and an edge $\ell$ of the other one.
  Consider a P-node synchronization~$(\mu_u, \mu_w, \lambda_\mu, 1) \in \mc X^2_F$, where $\mu$ is a parallel of the SPQR-tree of $H$ with poles~$u$ and $w$.
  By construction, $u$ and $w$ are cutvertices of $U$, and at both of them the virtual edge $\varepsilon_s$ of $\mu$ contains exactly the edges of the other block of $U$, which have been replaced with a single leaf $\ell_u$ and $\ell_w$, respectively.
  Moreover, $\lambda_\mu$ maps the edges $\mu_u \ell_u$ and~$\mu_w \ell_w$ to each other.
  By \Cref{lm:parallelsH}, every other virtual edge of $\mu$ is a split component of~$\{u, w\}$ in~$B_\mu$, and, by definition, $\lambda_\mu$ maps the edges incident to $\mu_u$ and $\mu_w$ that stem from the same virtual edge of $\mu$ to each other.
  Hence, this synchronization is block-local with the shared block $B_\mu$.
  Its block part requires that the split components of $\{u, w\}$ in $B_\mu$ appear in reverse orders around $u$ and around $w$, which holds in every planar embedding of $B_\mu$.
\end{proof}

\section{Constrained Synchronized Planarity}
\label{sec:csp}

In this section, we reduce \CCR to a constrained variant of \SyncPlan.
Bläsius et al.~\cite{Blaesius23} reduce \SEFE instances with a connected shared graph to \SyncPlan by synchronizing the rotations of the two copies of every shared vertex, which ensures consistent edge orderings.
To additionally encode the constraints of \CCR, we attach its partial constraints to the pipes and keep its synchronization constraints.

In the problem \CSyncPlan (\CSyncPlanShort), we are given an instance $\mc I = \cspi$, where
\begin{enumerate}
  \item $H$ is a graph whose vertices are partitioned into P-vertices and C-vertices,
  \item $\psi$ assigns to every C-vertex $c$ a rotation $\psi(c)$, its \emph{default rotation},
  \item $\mc P$ is a set of \emph{(constrained) pipes} $\rho = (u, v, \varphi_{uv}, \mc R_\rho)$, where $u$ and $v$ are distinct P-vertices of the same degree, $\varphi_{uv} \colon E(u) \to E(v)$ is a bijection, and $\mc R_\rho$ is a set of partial constraints at $u$, such that every P-vertex belongs to at most one pipe,
  \item $\mc C$ is a binary constraint system over the flips of the C-vertices and of the C-nodes of the partial constraints of all pipes, and
  \item $\mc X$ is a set of P-node synchronizations between P-nodes of the partial constraints of all pipes.
\end{enumerate}
A planar embedding \Emb of $H$ is a \emph{solution} of $\mc I$ if
\begin{enumerate}
  \item $\Emb(c) \in \{\psi(c), \overline{\psi(c)}\}$ for every C-vertex $c$, which is \emph{flipped} in the latter case,
  \item every pipe $\rho = (u, v, \varphi_{uv}, \mc R_\rho) \in \mc P$ is \emph{satisfied}, which means that $\varphi_{uv}(\Emb(u)) = \overline{\Emb(v)}$ and that \Emb satisfies every partial constraint in $\mc R_\rho$, and
  \item \Emb satisfies $\mc C$ and $\mc X$.
\end{enumerate}

For a pipe $\rho = (u, v, \varphi_{uv}, \mc R_\rho) \in \mc P$, we say that $u$ and $v$ are \emph{matched} by $\rho$, and we call $u$ the \emph{anchor} of $\rho$.
We let $\varphi_{vu} \coloneqq \varphi_{uv}^{-1}$, i.e., for two vertices $x$ and $y$ that are matched by a pipe, $\varphi_{xy} \colon E(x) \to E(y)$ denotes its bijection in this direction.
All other vertices are \emph{unmatched}.
We let $\deg(\rho) \coloneqq \deg(u) = \deg(v)$.

The anchor is only relevant for the partial constraints of $\rho$, which are stated at $u$.
In particular, $\mc C$ and $\mc X$ refer to the rotations that $\Emb(u)$ induces on the nodes of these partial constraints.
For $R \in \mc R_\rho$, let $\varphi_{uv}(R)$ denote the PC-tree obtained from $R$ by replacing every leaf $e$ with $\varphi_{uv}(e)$.
If $\rho$ is satisfied, then $\Emb(v)$ is the reverse of $\varphi_{uv}(\Emb(u))$.
As the orders represented by a PC-tree are closed under reversal, \Emb then satisfies $R$ if and only if it satisfies~$\varphi_{uv}(R)$.
However, the rotation that $\Emb(v)$ induces on a node of $\varphi_{uv}(R)$ is the reverse of the rotation that $\Emb(u)$ induces on the corresponding node of $R$.
Hence, changing the anchor of $\rho$ to $v$, i.e., replacing $\rho$ with $(v, u, \varphi_{vu}, \{\varphi_{uv}(R) \mid R \in \mc R_\rho\})$, reverses the rotations of all inner nodes of its partial constraints.
We compensate for this by replacing the variable of every such C-node in $\mc C$ by its negation and by toggling the parity of every P-node synchronization between such a P-node and a P-node of another pipe, which yields an instance with the same solutions.
For a matched vertex $x$ of $H$, we let $\mc R_x \coloneqq \mc R_\rho$ if $x$ is the anchor of a pipe $\rho$, and we let $\mc R_x \coloneqq \{\varphi_{uv}(R) \mid R \in \mc R_\rho\}$ if $x = v$ is matched by a pipe~$\rho = (u, v, \varphi_{uv}, \mc R_\rho)$.

\begin{figure}
  \centering
  \begin{subfigure}[b]{0.28\textwidth}
    \centering
    \includegraphics[page=1]{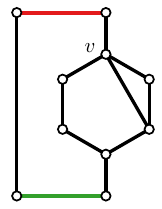}
    \caption{}
  \end{subfigure}
  \hfill
  \begin{subfigure}[b]{0.7\textwidth}
    \centering
    \includegraphics[page=2]{figures/syncReduction}
    \caption{}
  \end{subfigure}
  \caption{\textbf{(a)}~A tidy simultaneous graph $(\G1, \G2)$.
    \textbf{(b)}~The graph $H$ of $\mathrm{Sync}(J)$ for an instance $J$ of \CCR on $(\G1, \G2)$, which consists of a copy of \G1 and a copy of \G2, where the latter is drawn mirrored.
    For every vertex $v$ of degree at least~3, a pipe matches the copies $\kappa_1(v)$ and $\kappa_2(v)$ of $v$, where its partial constraints are not shown.}
  \label{fig:syncPlanReduction}
\end{figure}

Let $J = (\G1, \G2, \mc T, \mc C, \mc X)$ be an instance of \CCR.
We construct an instance $\mathrm{Sync}(J) = (H, \psi, \mc P, \mc C, \mc X)$ of \CSyncPlanShort as follows; see \Cref{fig:syncPlanReduction}.
The graph $H \coloneqq \G1 + \G2$ is the disjoint union of \G1 and \G2, and all its vertices are P-vertices.
In particular, $\psi$ is empty.
For $i \in \{1,2\}$, let $\kappa_i$ denote the inclusion map of \G{i} into $H$.
Now consider a vertex $v$ with~$\deg_{\GU}(v) \geq 3$.
As $(\G1, \G2)$ is tidy, $v$ is purely shared, and thus $E(\kappa_i(v)) = \kappa_i(E(v))$ for~$i \in \{1,2\}$.
For a partial constraint $T \in \mc T(v)$, let $\kappa_1(T)$ denote the PC-tree obtained from~$T$ by replacing every leaf $e$ with $\kappa_1(e)$.
The inner nodes of $\kappa_1(T)$ and the default rotations of its C-nodes are those of $T$, and thus $\mc C$ and $\mc X$ also refer to the nodes of the partial constraints of $\mathrm{Sync}(J)$.
For every such vertex $v$, $\mc P$ contains the pipe
\begin{equation*}
  \rho_v \coloneqq (\kappa_1(v), \kappa_2(v), \varphi_v, \{\kappa_1(T) \mid T \in \mc T(v)\}),
\end{equation*}
where $\varphi_v(\kappa_1(e)) = \kappa_2(e)$ for every $e \in E(v)$.
Note that the anchor of $\rho_v$ is the copy $\kappa_1(v)$ of~$v$ in~\G1.

\begin{lemma}
  \label{lm:cspEquivalence}
  Let $J$ be an instance of \CCR.
  Then $\mathrm{Sync}(J)$ can be computed in polynomial time, and $J$ admits a solution if and only if $\mathrm{Sync}(J)$ admits a solution.
\end{lemma}
\begin{proof}
  Clearly, $\mathrm{Sync}(J)$ can be computed in polynomial time.
  First observe that a partial constraint at a vertex $v$ with $\deg_{\GU}(v) \leq 2$ has at most two leaves, and it thus has no inner node and is satisfied by every embedding.
  For a planar embedding \Emb, let $\overline{\Emb}$ denote its \emph{mirror image}, i.e., $\overline{\Emb}(v) = \overline{\Emb(v)}$ for every vertex $v$.

  Let $(\Embx1, \Embx2)$ be a solution of $J$, and let \Emb be the planar embedding of $H$ that consists of~$\kappa_1(\Embx1)$ and $\kappa_2(\overline{\Embx2})$.
  Consider a pipe $\rho_v$.
  As $(\Embx1, \Embx2)$ has consistent edge orderings and $v$ is purely shared, we have $\Embx1(v) = \Embx2(v)$, and hence $\varphi_v(\Emb(\kappa_1(v))) = \kappa_2(\Embx1(v)) = \kappa_2(\Embx2(v)) = \overline{\Emb(\kappa_2(v))}$.
  Moreover, as $\Emb(\kappa_1(v)) = \kappa_1(\Embx1(v))$, \Emb satisfies $\kappa_1(T)$ for every $T \in \mc T(v)$ and induces the same rotations of its nodes as \Embx1 does for $T$.
  Hence, \Emb satisfies every pipe as well as $\mc C$ and $\mc X$.

  Conversely, let \Emb be a solution of $\mathrm{Sync}(J)$, and let \Embx1 and \Embx2 be the planar embeddings of \G1 and \G2 such that $\kappa_1(\Embx1)$ and $\kappa_2(\overline{\Embx2})$ are induced by \Emb.
  For every vertex $v$ with $\deg_{\GU}(v) \geq 3$, the pipe $\rho_v$ yields $\kappa_2(\Embx1(v)) = \varphi_v(\Emb(\kappa_1(v))) = \overline{\Emb(\kappa_2(v))} = \kappa_2(\Embx2(v))$, i.e.,~$\Embx1(v) = \Embx2(v)$.
  As every other vertex is incident to at most two edges, $(\Embx1, \Embx2)$ has consistent edge orderings.
  Since $\Emb(\kappa_1(v)) = \kappa_1(\Embx1(v))$ for every vertex $v$ with $\deg_{\GU}(v) \geq 3$, \Embx1 satisfies $\mc T$, $\mc C$, and $\mc X$ as above.
\end{proof}

For an instance $I$ of \SEFE, we let $\mathrm{Sync}(I) \coloneqq \mathrm{Sync}(\mathrm{CCR}^*(I))$.
By \Cref{lm:CCR2,lm:cspEquivalence}, $\mathrm{Sync}(I)$ is equivalent to $I$ and can be computed in polynomial time.

\section{Annotated Instances}
\label{sec:invariants}

We now have an instance $\mathrm{Sync}(I) = (H, \psi, \mathcal P, \mathcal C, \mathcal X)$ of \CSyncPlan that is equivalent to the initial instance $I$ of \SEFE.
Unfortunately, we cannot simply use the algorithm for \SyncPlan to solve this instance.
In fact, \Cref{lm:ccrHard,lm:cspEquivalence} yield the following.
\begin{proposition}
  \label{prop:cspHard}
  \CSyncPlan is NP-complete.
\end{proposition}
However, the instances that stem from the reduction from \SEFE exhibit additional structure.
We capture this structure by a set of invariants, which hold in $\mathrm{Sync}(I)$ due to the properties of $\mathrm{CCR}^*(I)$ guaranteed by \Cref{lm:CCR2} and which allow us to adapt the operations of the \SyncPlan algorithm to the partial constraints and synchronization constraints.
In return, we have to show that every operation maintains these invariants, which we do in \Cref{sec:ops}.
As these properties stem from the shared blocks of the \SEFE instance, which the operations do not preserve, we first annotate the instance with block representatives that keep track of them.
In \Cref{sec:parallels}, we describe how block representatives interact with the parallels of $H$, in \Cref{sec:invariantList}, we state the first six invariants, and in \Cref{sec:ropes}, we introduce ropes, which we need for the last one.

Let $\mathcal I = (H, \psi, \mathcal P, \mathcal C, \mathcal X)$ be an instance of \CSyncPlanShort.
To keep track of where the non-trivial blocks of the shared graph are situated in $\mathcal I$ throughout the algorithm, we annotate its pipes with sets of edges.
Formally, an \emph{annotation} $\mathcal B$ of $\mathcal I$ assigns to every pipe $\rho = (u, v, \varphi_{uv}, \mc R_\rho) \in \mathcal P$ a set $\mathcal B(\rho)$ of pairwise disjoint subsets of $E(u)$ with at least two elements each.
We refer to the pair \acspi as an \emph{annotated instance} of \CSyncPlanShort.
For a matched vertex $x$ of $H$, we let $\mathcal B_x \coloneqq \mathcal B(\rho)$ if $x$ is the anchor of a pipe $\rho$, and we let $\mathcal B_x \coloneqq \{\varphi_{uv}(X) \mid X \in \mathcal B(\rho)\}$ if $x = v$ is matched by a pipe $\rho = (u, v, \varphi_{uv}, \mc R_\rho)$.
We call the elements of $\mathcal B_x$ the \emph{block representatives} of $x$.
When changing the anchor of $\rho$, we replace~$\mathcal B(\rho)$ with $\{\varphi_{uv}(X) \mid X \in \mathcal B(\rho)\}$, which does not change $\mathcal B_u$ and $\mathcal B_v$.

\begin{figure}
  \centering
  \begin{subfigure}[b]{0.3\textwidth}
    \centering
    \includegraphics[page=1]{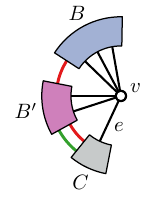}
    \caption{}
  \end{subfigure}
  \hfill
  \begin{subfigure}[b]{0.62\textwidth}
    \centering
    \includegraphics[page=2]{figures/blockRepresentatives}
    \caption{}
  \end{subfigure}
  \caption{The initial block representatives at a vertex $v$.
    \textbf{(a)}~A \SEFE instance with a vertex~$v$ incident to non-trivial shared blocks $B$ and $B'$ and to the shared bridge $e$, which leads to a further part $C$ of the shared graph.
    \textbf{(b)}~The copies $\kappa_1(v)$ and $\kappa_2(v)$ of $v$, which are matched by the pipe $\rho_v$, where the gray regions are their split components.
    The exclusive edges merge $B$, $B'$, and $C$ in the copy of \G1 and $B'$ and $C$ in the copy of \G2, such that only the block representatives $\kappa_i(E_B(v))$ (blue) and $\kappa_i(E_{B'}(v))$ (purple) distinguish the shared blocks, whereas $e$ belongs to no block representative.}
  \label{fig:blockRepresentatives}
\end{figure}

For an instance $I$ of \SEFE, recall that $\mathrm{Sync}(I) = \mathrm{Sync}(\mathrm{CCR}^*(I))$ contains a pipe $\rho_v$ with anchor $\kappa_1(v)$ for every vertex $v$ with $\deg_{\GU}(v) \geq 3$, where \GI and \GU now refer to the simultaneous graph of $\mathrm{CCR}^*(I)$.
The \emph{initial annotation} $\mathcal B$ of $\mathrm{Sync}(I)$ is given by
\begin{equation*}
  \mathcal B(\rho_v) \coloneqq \{\kappa_1(E_B(v)) \mid B \text{ is a shared block incident to $v$ with } |E_B(v)| \geq 2\}.
\end{equation*}
In other words, the block representatives of $\kappa_1(v)$ and of $\kappa_2(v)$ correspond to the non-trivial shared blocks incident to $v$; see \Cref{fig:blockRepresentatives}.

\subsection{Parallels and Block Properties}
\label{sec:parallels}

We next introduce some notions that describe how block representatives interact with the structure of $H$.
As in \SyncPlan~\cite{Blaesius23}, whenever we compute an SPQR-tree or an embedding tree, we temporarily replace every C-vertex $c$ with a wheel, i.e., we subdivide every edge incident to $c$ and connect two subdivision vertices if the edges they subdivide are consecutive in $\psi(c)$.
As the center of a wheel has exactly two planar rotations, the resulting SPQR-trees and embedding trees represent exactly the planar embeddings of $H$ in which every C-vertex $c$ has rotation $\psi(c)$ or $\overline{\psi(c)}$.
Moreover, every wheel lies within the skeleton of a single rigid, and thus the poles of every parallel of $H$ are P-vertices.
As the wheels are connected, this replacement changes neither which P-vertices are block-vertices nor the split components of P-vertices and of pairs of P-vertices.
For a block-vertex $u$ of $H$, we let $\mathcal T_u$ denote its embedding tree in its block.

\begin{figure}
  \centering
  \begin{subfigure}[t]{0.48\textwidth}
    \centering
    \includegraphics[page=1]{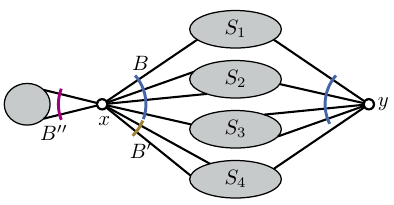}
    \caption{}
  \end{subfigure}
  \hfill
  \begin{subfigure}[t]{0.48\textwidth}
    \centering
    \includegraphics[page=2]{figures/parallelBlock}
    \caption{}
  \end{subfigure}
  \caption{A parallel $\mu$ with poles $x$ and $y$ and $\mathcal S_\mu = \{S_1, \dots, S_4\}$, where the cutvertex $x$ has an additional split component on the left.
    \textbf{(a)}~We have $\delta_\mu(B) = \{S_1, S_2, S_3\}$, $\delta_\mu(B') = \{S_4\}$, and $\delta_\mu(B'') = \emptyset$, and thus $x$ satisfies the single parallel-block property with respect to~$\mu$.
    As required by \Cref{inv:parallelBlocks}, $y$ has a block representative with the same split components as $B$, whereas no such block representative is needed for $B'$ as $|\delta_\mu(B')| = 1$.
    \textbf{(b)}~We have $\delta_\mu(B) = \{S_1, S_2\}$ and $\delta_\mu(B') = \{S_3, S_4\}$, which violates the single parallel-block property.}
  \label{fig:parallelBlock}
\end{figure}

Now let $\mu$ be a parallel of $H$ with poles $u$ and $v$, and recall that $\mathcal S_\mu$ denotes the set of split components of $\{u, v\}$ that contain edges incident to both $u$ and $v$.
For a set $X \subseteq E(u) \cup E(v)$, we let $\delta_\mu(X) \subseteq \mathcal S_\mu$ denote the set of split components of $\mathcal S_\mu$ that contain an edge of $X$; see \Cref{fig:parallelBlock}.
In particular, $\delta_\mu(X) = \emptyset$ if no edge of $X$ belongs to a split component of $\mathcal S_\mu$.
We call $\mu$ \emph{trivial} if every split component of $\mathcal S_\mu$ contains exactly one edge incident to $u$ and exactly one edge incident to $v$.
In this case, $\mu$ induces a bijection $\delta_{uv}$ from the edges incident to $u$ that belong to split components of $\mathcal S_\mu$ to the edges incident to $v$ that belong to split components of $\mathcal S_\mu$, where, for each such edge $e$ incident to $u$, $\delta_{uv}(e)$ is the edge incident to $v$ that lies in the same split component as $e$.
Note that a block-vertex $x$ has a trivial embedding tree if and only if it is the pole of a parallel $\mu$ such that the edges incident to $x$ correspond bijectively to the split components of $\mathcal S_\mu$ that contain them.
However, $\mu$ need not be trivial, as a split component of $\mathcal S_\mu$ may contain several edges incident to the other pole $y$ of $\mu$.
If $y$ is also a block-vertex with a trivial embedding tree, then $\mu$ is trivial, as $\mu$ is then the only parallel with pole $y$.

Now let $x$ be a matched vertex of $H$.
We say that $x$ satisfies the \emph{single-block property} if~$|\mathcal B_x| \leq 1$.
Moreover, $x$ satisfies the \emph{single parallel-block property} if, for every parallel $\mu$ with pole $x$, at most one block representative $B \in \mathcal B_x$ satisfies $|\delta_\mu(B)| \geq 2$; see \Cref{fig:parallelBlock}.

For a pipe that matches $u$ and $v$, $\mathcal B_v$ is the image of $\mathcal B_u$ under the bijection $\varphi_{uv}$, so $|\mathcal B_u| = |\mathcal B_v|$, which implies the following.

\begin{observation}
    \label{obs:singleBlockPipes}
    Let $\rho \in \mc P$ be a pipe that matches vertices $u$ and $v$.
    Then $u$ satisfies the single-block property if and only if $v$ does.
\end{observation}

Moreover, the single-block property trivially implies the single parallel-block property.
\begin{observation}
    \label{obs:singleBlockSingleParallelBlock}
    Let $x$ be a matched vertex of $H$.
    If $x$ satisfies the single-block property, then $x$ also satisfies the single parallel-block property.
\end{observation}

For a block-vertex $x$ with a trivial embedding tree, the edges incident to $x$ lie in distinct split components of $\mathcal S_\mu$, where $\mu$ is the unique parallel with pole $x$.
Every block representative $B \in \mathcal B_x$ thus satisfies $|\delta_\mu(B)| = |B| \geq 2$, and hence the single parallel-block property of $x$ implies its single-block property.

\begin{observation}
    \label{obs:blockPropertyTrivialEmbedding}
    Let $x$ be a matched block-vertex of $H$ that satisfies the single parallel-block property.
    If $x$ has a trivial embedding tree, then $x$ also satisfies the single-block property.
\end{observation}

\begin{figure}
  \centering
  \begin{subfigure}[t]{0.48\textwidth}
    \centering
    \includegraphics[page=1]{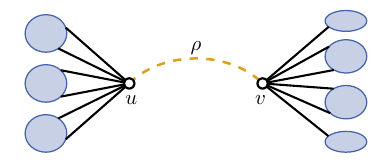}
    \caption{}
    \label{fig:pipeEquivalenceA}
  \end{subfigure}
  \hfill
  \begin{subfigure}[t]{0.48\textwidth}
    \centering
    \includegraphics[page=2]{figures/pipeEquivalence}
    \caption{}
  \end{subfigure}
  \caption{A pipe $\rho$ between two cutvertices $u$ and $v$.
    The shaded regions are the split components of $u$ and of $v$, colored by the equivalence classes of $\equiv_\rho$ that contain their edges.
    \textbf{(a)}~The split components of $u$ and of $v$ overlap alternately via $\rho$, and thus $\equiv_\rho$ has a single equivalence class.
    \textbf{(b)}~The topmost split components of $u$ and of $v$ contain the same edges with respect to $\rho$, and thus $\equiv_\rho$ has two equivalence classes.}
  \label{fig:pipeEquivalence}
\end{figure}

Finally, let $\rho = (u, v, \varphi_{uv}, \mc R_\rho) \in \mathcal P$ be a pipe.
For two edges $e, e' \in E(u)$, we let $e \equiv^u_\rho e'$ if $e$ and $e'$ belong to the same split component of $u$, and $e \equiv^v_\rho e'$ if $\varphi_{uv}(e)$ and $\varphi_{uv}(e')$ belong to the same split component of $v$.
We let $\equiv_\rho$ denote the transitive closure of ${\equiv^u_\rho} \cup {\equiv^v_\rho}$.
Intuitively, $\equiv_\rho$ plays the role of the equivalence relation $\equiv_v$ from \Cref{sec:preprocessing} for the two sides of the pipe $\rho$; see \Cref{fig:pipeEquivalence}.

\subsection{Invariants}
\label{sec:invariantList}

We now define the invariants that we maintain throughout the algorithm.
Throughout this subsection, let \acspi be an annotated instance of \CSyncPlanShort with $\mathcal I = (H, \psi, \mc P, \mc C, \mc X)$.
We say that \acspi is \emph{well-formed} if it satisfies \Cref{inv:singleBlock,inv:partialConstraints,inv:pipestructure,inv:terminal,inv:parallelBlocks,inv:sync,inv:toroidal} defined below.
\Cref{tab:invariants} in \Cref{sec:overview} gives an overview of the invariants and of what they are needed for.
For each invariant, we also show that it is satisfied by the initial annotated instance $(\mathrm{Sync}(I), \mathcal B)$ for an instance $I$ of \SEFE.
In these initialization proofs, we thus have $\mathcal I = \mathrm{Sync}(I)$, and we let $\mathrm{CCR}^*(I) = (\G1, \G2, \mc T, \mc C, \mc X)$.
Recall that then $H = \G1 + \G2$, that $\kappa_i$ denotes the inclusion map of \G{i} into $H$ for $i \in \{1,2\}$, and that $\mathcal I$ contains no C-vertices.

Our first invariant ensures that every block representative remains within a single block of~$H$, just like the shared block that it initially stems from.
This allows us to track block representatives through the operations and to confine partial constraints in \texttt{EncapsulateAndJoin}.

\begin{invariant}{\textnormal{\textbf{(single block)}}}
  \label{inv:singleBlock}
  Let $u$ be a matched vertex of $H$.
  Then the edges of every block representative $B \in \mathcal B_u$ belong to a single split component of $u$.
\end{invariant}
\begin{proof}[Initialization]
  As $H = \G1 + \G2$, we have $u = \kappa_i(v)$ for a vertex $v$ of \GI and some $i \in \{1,2\}$.
  Let $B \in \mathcal B_u$.
  By construction, we have $B = \kappa_i(E_{B'}(v))$ for a shared block $B'$ incident to $v$.
  Because \GI is a subgraph of \G{i}, the edges of $B$ belong to a single split component of $u$.
\end{proof}

As the rotation of a P-node of degree~3 is fixed up to reversal, we treat P-nodes of degree~3 of partial constraints as C-nodes from now on, and hence every P-node of a partial constraint has degree at least~4.
This convention does not apply to embedding trees.
A P-node synchronization between two nodes of degree~3 is then equivalent to an equation or an inequation between their flips, and we add it to $\mc C$ instead.

A partial constraint $R \in \mc R_x$ at a matched vertex $x$ is satisfied by every rotation of $x$ if $|L(R)| \leq 3$ or if $R$ consists of a single P-node.
If, in addition, $R$ has no inner node or its single node is not involved in any synchronization constraint, we can simply remove $R$ from the instance.

\begin{proposition}
  \label{prop:PCProperties}
  Let $x$ be a matched vertex of $H$ and let $R \in \mc R_x$.
We may assume that the following statements hold.
  \begin{enumerate}
    \item $|L(R)| \geq 3$.
    \item If $R$ consists of a single P-node, then this P-node is involved in a P-node synchronization.
    \item If $|L(R)| = 3$, then $R$ consists of a single C-node that is involved in a synchronization constraint.
  \end{enumerate}
\end{proposition}

Our second invariant ensures that every partial constraint retains the form guaranteed by \Cref{lm:CCR2}, i.e., it constrains the edges of a single block representative and possibly one further edge.
This keeps the partial constraints simple and their number polynomial.

\begin{invariant}{\textnormal{\textbf{(block-local constraints)}}}
  \label{inv:partialConstraints}
  Let $x$ be a matched vertex of $H$.
  For every partial constraint $R \in \mc R_x$, there exists a block representative $B_R \in \mathcal B_x$ with $B_R \subseteq L(R)$ and $|L(R) \setminus B_R| \leq 1$.
\end{invariant}
\begin{proof}[Initialization]
  As $H = \G1 + \G2$, we have $x = \kappa_i(v)$ for a vertex $v$ of \GI and some $i \in \{1,2\}$.
  Let $R \in \mc R_x$.
  By the second property of \Cref{lm:CCR2}, there is a shared block $B$ incident to~$v$ such that $L(R) = \kappa_i(E_B(v))$ or $L(R) = \kappa_i(E_B(v)) \cup \{e\}$ for an edge $e \notin \kappa_i(E_B(v))$.
  As $|L(R)| \geq 3$ by \Cref{prop:PCProperties}, we have $|E_B(v)| \geq 2$, and thus $B_R \coloneqq \kappa_i(E_B(v))$ is a block representative of $x$.
\end{proof}
Note that $B_R$ is unique, as, by the definition of the annotation, every other block representative of $x$ is disjoint from $B_R$ and contains at least two edges, and is thus not contained in $L(R)$.

Our third invariant restricts the structure around every pipe.
\texttt{EncapsulateAndJoin} and the toroidal case of \texttt{SimplifyMatching} rely on the single-block property, which, however, does not hold initially.
Instead, every matched vertex initially satisfies the single parallel-block property, which suffices for block-vertices.
Namely, a block-vertex with the single parallel-block property satisfies the single-block property if its embedding tree is trivial (\Cref{obs:blockPropertyTrivialEmbedding}), and otherwise, applying \texttt{PropagatePQ} to it yields only pipes whose endpoints satisfy the single-block property.
This leaves pipes between two cutvertices, to which we may have to apply \texttt{EncapsulateAndJoin} without the single-block property.
As no operation creates such pipes, they stem from the initial instance, and we can use that the \SEFE instance is locally biconnected, i.e., their split components tie all edges of the pipe together (see \Cref{fig:pipeEquivalenceA}).
This ensures that the bipartite graph that replaces the pipe in \texttt{EncapsulateAndJoin} is connected (\Cref{sec:encapsulateAndJoin}).

\begin{invariant}{\textnormal{\textbf{(pipe structure)}}}
  \label{inv:pipestructure}
  Let $\rho = (u, v, \varphi_{uv}, \mc R_\rho) \in \mathcal P$ be a pipe.
  At least one of the following three cases applies.
  \begin{enumerate}
    \item both $u$ and $v$ satisfy the single-block property,
    \item $u$ or $v$ is a block-vertex that satisfies the single parallel-block property, or
    \item $u$ and $v$ are both cutvertices that satisfy the single parallel-block property, and $\equiv_\rho$ has a single equivalence class.
  \end{enumerate}
\end{invariant}
\begin{proof}[Initialization]
  By construction of $\mathrm{Sync}(I)$, we have $\rho = \rho_z$ for a purely shared vertex $z$, i.e., $u = \kappa_1(z)$ and $v = \kappa_2(z)$.
  We first show that $u$ and $v$ satisfy the single parallel-block property.
  Let $x = \kappa_i(z)$ for some $i \in \{1,2\}$, and let $\mu$ be a parallel with poles $x$ and $y$.
  Every block representative $B \in \mathcal B_x$ with $|\delta_\mu(B)| \geq 2$ is of the form $B = \kappa_i(E_{B'}(z))$ for a shared block $B'$ whose edges belong to at least two split components of $\{x, y\}$.
  By the second statement of \Cref{lm:pnodeblocks}, applied to the subgraph $\kappa_i(\GI)$ of $H$ and the split pair $\{x, y\}$, there is at most one such shared block $B'$.
  Thus, $u$ and $v$ both satisfy the single parallel-block property.

  If $u$ or $v$ is a block-vertex, the second case applies.
  Otherwise, both $u$ and $v$ are cutvertices.
  Recall that, for $i \in \{1,2\}$, two edges $e, e' \in E(z)$ satisfy $e \equiv^i_z e'$ if and only if they belong to the same split component of $z$ in \G{i}, i.e., if and only if $\kappa_i(e)$ and $\kappa_i(e')$ belong to the same split component of $\kappa_i(z)$.
  Hence, $\equiv_\rho$ corresponds to the equivalence relation $\equiv_z$ from \Cref{sec:preprocessing}, which has a single equivalence class, as $(\G1, \G2)$ is locally biconnected by \Cref{lm:CCR2}.
  The third case therefore applies.
\end{proof}

Our fourth invariant ensures that no parallel has exactly one matched pole, which rules out the terminal case of \texttt{SimplifyMatching}.

\begin{invariant}{\textnormal{\textbf{(terminal)}}}
  \label{inv:terminal}
  Let $u$ and $v$ be the poles of a parallel of $H$.
  Then either both $u$ and $v$ are matched, or neither of them.
\end{invariant}
\begin{proof}[Initialization]
  As a parallel has at least three virtual edges, its poles have degree at least~3 in $H$.
  They are therefore copies of vertices of degree at least~3 in \GU, which are matched by construction.
\end{proof}

By \Cref{inv:singleBlock}, the edges of a block representative belong to a single block of $H$.
If they are spread over several split components of a parallel, this block contains both of its poles.
Our fifth invariant ensures that this block is then also represented at the other pole, with the same split components; see \Cref{fig:parallelBlock}(a).
This allows us to move partial constraints across the parallel in the transitive case of \texttt{SimplifyMatching} without violating \Cref{inv:partialConstraints}.

\begin{invariant}{\textnormal{\textbf{(parallel blocks)}}}
  \label{inv:parallelBlocks}
  Let $u$ and $v$ be the poles of a parallel $\mu$ of $H$ such that both $u$ and $v$ are matched.
  For every set $X \subseteq \mathcal S_\mu$ with $|X| \geq 2$, there is a block representative $B_u \in \mathcal B_u$ with $\delta_\mu(B_u) = X$ if and only if there is a block representative $B_v \in \mathcal B_v$ with $\delta_\mu(B_v) = X$.
\end{invariant}
\begin{proof}[Initialization]
  As $u$ and $v$ lie in a common block of $H$, we have $u = \kappa_i(u')$ and $v = \kappa_i(v')$ for vertices $u'$ and $v'$ of \GI and some $i \in \{1,2\}$.
  Let $B_u \in \mathcal B_u$ with $\delta_\mu(B_u) = X$.
  By construction, $B_u = \kappa_i(E_B(u'))$ for a shared block $B$ incident to $u'$.
  As $|X| \geq 2$, \Cref{lm:pnodeblocks} yields that a split component of $\mathcal S_\mu$ contains an edge of $\kappa_i(B)$ incident to $u$ if and only if it contains an edge of $\kappa_i(B)$ incident to $v$.
  In particular, $B$ is incident to $v'$ and contains at least two edges incident to $v'$, and thus $B_v \coloneqq \kappa_i(E_B(v'))$ is a block representative of $v$ with $\delta_\mu(B_v) = X$.
  The converse direction is symmetric.
\end{proof}

Initially, every P-node synchronization relates the edges of a single shared block around one or two of its vertices together with one further edge, and the part that concerns the edges of the block is already implied by the planarity of the block; see \Cref{fig:encodingGap}(b) and \Cref{fig:encodingExt}(c).
Our sixth invariant ensures that P-node synchronizations keep this form, so that they effectively only constrain the position of the further edge.
This allows us to update P-node synchronizations in \texttt{PropagatePQ} and to drop them where necessary.
To state the invariant, consider a P-node synchronization $\omega = (\mu_1, \mu_2, \lambda, x) \in \mathcal X$, where, for~$i \in \{1,2\}$, $\mu_i$ is a P-node of a partial constraint $R_i \in \mc R_{u_i}$ of a pipe with anchor $u_i$.
As in \Cref{sec:ccr}, we say that $\omega$ is \emph{block-local} if, for $i \in \{1,2\}$, we have $L(R_i) = B_i \cup \{\ell_i\}$ for a block representative $B_i \in \mathcal B_{u_i}$ and an edge $\ell_i \notin B_i$ such that the leaf $\ell_i$ is adjacent to $\mu_i$, and $\lambda$ maps the edge~$\mu_1 \ell_1$ to the edge $\mu_2 \ell_2$.
Its \emph{block part} is then defined as in \Cref{sec:ccr}, i.e., it requires that the rotations of $\mu_1$ and $\mu_2$ restricted to the edges other than $\mu_1 \ell_1$ and $\mu_2 \ell_2$ are $x$-consistent under~$\lambda$.
For a set $Y$ of P-node synchronizations or partial constraints of $\mathcal I$, we let $\mathcal I - Y$ denote the instance obtained from $\mathcal I$ by removing $Y$, together with all synchronization constraints that involve inner nodes of removed partial constraints.

\begin{invariant}{\textnormal{\textbf{(block-local synchronizations)}}}
  \label{inv:sync}
  Every P-node synchronization $\omega \in \mathcal X$ is block-local, and every solution of $\mathcal I - \mathcal X$ satisfies the block part of $\omega$.
\end{invariant}
\begin{proof}[Initialization]
  By the third property of \Cref{lm:CCR2}, every P-node synchronization is block-local in $\mathrm{CCR}^*(I)$ with respect to a shared block $B$, and thus block-local in $\mathcal I$ with $B_i = \kappa_1(E_B(v_i))$.
  Moreover, every solution of $\mathcal I - \mathcal X$ induces on $\kappa_1(\G1)$ a planar embedding of \G1 that satisfies~$\mc T$ with the same rotations of the nodes of the partial constraints.
  By the third property of \Cref{lm:CCR2}, it thus satisfies the block part of every P-node synchronization.
\end{proof}

\subparagraph{Normalizing P-node synchronizations.}
Using \Cref{inv:sync}, we can keep the set of P-node synchronizations small and well-structured.
If $\mathcal X$ contains two P-node synchronizations $\omega_1 = (\mu, \mu_1, \lambda_1, x_1)$ and $\omega_2 = (\mu, \mu_2, \lambda_2, x_2)$ that involve the same P-node $\mu$, the \emph{transitive synchronization} $\omega' = (\mu_1, \mu_2, \lambda_2 \circ \lambda_1^{-1}, (x_1 + x_2) \bmod 2)$ is satisfied by every solution of $\mathcal I$.
If~$\omega_1$ and $\omega_2$ satisfy \Cref{inv:sync}, then so does $\omega'$, as the partial constraints are kept in $\mathcal I - \mathcal X$.
We can therefore always add transitive synchronizations while maintaining well-formedness.

Now consider two P-node synchronizations $\omega_1 = (\mu, \mu', \lambda_1, x_1)$ and $\omega_2 = (\mu, \mu', \lambda_2, x_2)$ of the same pair of P-nodes, where possibly $\mu = \mu'$, and let $\pi = \lambda_2^{-1} \circ \lambda_1$.
Every solution satisfies the \emph{self-synchronization} $(\mu, \mu, \pi, (x_1 + x_2) \bmod 2)$ of $\mu$, and, by \Cref{inv:sync}, $\pi$ maps the edge between $\mu$ and its leaf $\ell$ to itself.
If $x_1 = x_2$, $\pi$ thus has to preserve a cyclic order of the edges incident to $\mu$, which is the case if and only if all cycles of $\pi$ have the same length by \Cref{prop:permutations}.
As $\pi$ has a fixpoint, this means that $\pi$ is the identity, i.e., that $\omega_1 = \omega_2$.
If $x_1 \neq x_2$, $\pi$ has to reverse such a cyclic order, which is the case if and only if all cycles of $\pi$ have length~2, except for at most two fixpoints, by \Cref{prop:permutations}.
If these conditions are violated, we report a no-instance, and we check them whenever we create new synchronizations.
Consequently, every pair of P-nodes is synchronized by at most one order-preserving and at most one order-reversing synchronization.
By the same argument, an order-preserving self-synchronization $(\mu, \mu, \pi, 0)$ is the identity, as $\pi$ fixes the edge between $\mu$ and $\ell$, and we remove it from $\mathcal X$.
We keep $\mathcal X$ \emph{transitively closed}, i.e., at the end of every operation, we add transitive synchronizations until $\mathcal X$ contains the transitive synchronization of any two of its synchronizations that involve a common P-node.
By the above, this terminates after polynomially many steps, and it maintains well-formedness.
Hence, we may assume the following at the end of every operation.

\begin{proposition}
  \label{prop:syncProperties}
  The set $\mathcal X$ of P-node synchronizations satisfies the following statements.
  \begin{enumerate}
    \item\label{it:syncClosed} $\mathcal X$ is transitively closed, i.e., for any two distinct synchronizations $(\mu, \mu_1, \lambda_1, x_1)$ and $(\mu, \mu_2, \lambda_2, x_2)$ in $\mathcal X$, we have $(\mu_1, \mu_2, \lambda_2 \circ \lambda_1^{-1}, (x_1 + x_2) \bmod 2) \in \mathcal X$.
    \item\label{it:syncUnique} Every pair of P-nodes is synchronized by at most one order-preserving and at most one order-reversing synchronization.
    \item\label{it:syncSelf} Every self-synchronization $(\mu, \mu, \pi, x) \in \mathcal X$ is order-reversing, and $\pi$ is a reflection that fixes the edge between $\mu$ and the leaf of its partial constraint that does not belong to the block representative.
  \end{enumerate}
  In particular, $|\mathcal X|$ is at most quadratic in the number of P-nodes.
\end{proposition}

\newcommand{\equivt}{\ensuremath{\equiv_{\mathcal T}}\xspace}
\newcommand{\simt}{\ensuremath{\sim_{\mathcal T}}\xspace}

\subsection{Ropes and the Toroidal Invariant}
\label{sec:ropes}

The last invariant concerns sequences of pairs of vertices that are linked by pipes and that close up to a cycle.
The transitive case of \texttt{SimplifyMatching} shortens such a sequence, and a sequence of length one yields its toroidal case, which corresponds to the toroidal instances of Fulek and Tóth~\cite{Fulek20}.

\begin{definition}
  A \emph{rope} is a sequence $\mathcal T = u_1, v_1, \dots, u_k, v_k$ of vertices of $H$ with $k \geq 1$ such that
  \begin{enumerate}
    \item for $i \in [k]$, the vertices $u_i \neq v_i$ belong to the same connected component of $H$, and
    \item for $i \in [k-1]$, the vertices $v_i$ and $u_{i+1}$ are matched by a pipe $\rho_i$.
  \end{enumerate}
\end{definition}

\begin{figure}[t]
  \centering
  \includegraphics{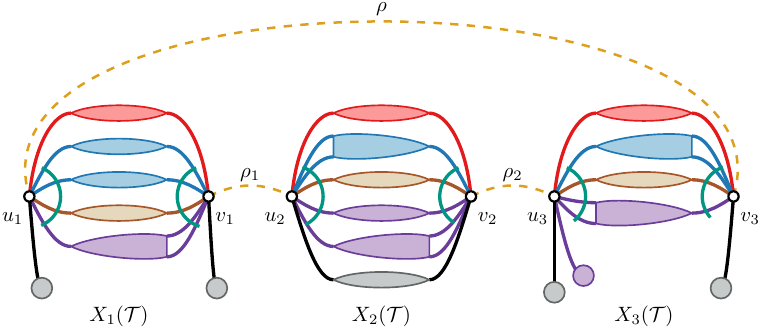}
  \caption{A circular $\rho$-rope $\mathcal T = u_1, v_1, u_2, v_2, u_3, v_3$ of length~3, whose pairs $X_i(\mathcal T)$ are linked by the pipes $\rho_1$ and $\rho_2$.
    The lenses and disks are the split components of $\mathcal S_i(\mathcal T)$, where each disk contains edges incident to only one vertex of $X_i(\mathcal T)$, and their colors indicate the equivalence classes of $\equivt$.
    For example, the two blue split components of $\mathcal S_1(\mathcal T)$ belong to the same class, as $\varphi_1$ maps their edges incident to $v_1$ into the same split component of $\mathcal S_2(\mathcal T)$.
    The violet class shows that a class may also branch into several split components and contain disks.
    The red, blue, brown, and violet classes are the strands, and hence $|\mathcal T| = 4$.
    The gray classes are not strands, as none of them contains edges incident to both $u_1$ and $v_3$.
    The block representative $B \in \mathcal B_{u_1}$ (green arc) has edges in the blue, brown, and violet strands, and thus $|\Sigma_B(\mathcal T)| = 3$.
    \Cref{inv:toroidal} is satisfied, as $\rho$ maps, e.g., the brown edge incident to $v_3$ to the brown edge incident to $u_1$.
    As stated by \Cref{lm:carriedStrands}, every vertex $u_i$, and by \Cref{inv:parallelBlocks} also every $v_i$, has a block representative with edges in these three strands.}
  \label{fig:rope}
\end{figure}

We call $k$ the \emph{length} of $\mathcal T$, and we let $X_i(\mathcal T) \coloneqq \{u_i, v_i\}$ for $i \in [k]$ and $\varphi_i \coloneqq \varphi_{v_i u_{i+1}}$ for~$i \in [k-1]$.
If $v_k$ and $u_1$ are matched by a pipe $\rho$, we call $\mathcal T$ a \emph{circular $\rho$-rope}; see \Cref{fig:rope}.
Note that the vertices of a rope need not be distinct, i.e., a rope may visit a pair of vertices or a pipe several times, and a circular $\rho$-rope may also use $\rho$ as one of its pipes $\rho_i$.

For $i \in [k]$, let $\mathcal S_i(\mathcal T)$ denote the set of split components of $X_i(\mathcal T)$, including those that contain edges incident to only one of $u_i$ and $v_i$.
For $i \in [k-1]$, $A \in \mathcal S_i(\mathcal T)$, and $A' \in \mathcal S_{i+1}(\mathcal T)$, we let $A \simt A'$ if $\varphi_i(E_A(v_i)) \cap E_{A'}(u_{i+1}) \neq \emptyset$, i.e., they meet under the bijection of the pipe~$\rho_i$.
Let $\mathcal S(\mathcal T)$ denote the disjoint union of the sets $\mathcal S_i(\mathcal T)$ for $i \in [k]$, i.e., the split components of a pair that occurs several times in $\mathcal T$ are distinct elements of $\mathcal S(\mathcal T)$.
We let $\equivt$ denote the equivalence relation on $\mathcal S(\mathcal T)$ obtained as the reflexive, symmetric, and transitive closure of $\simt$.
We let $\Sigma(\mathcal T)$ denote the set of equivalence classes of $\equivt$ that contain a split component of $\mathcal S_1(\mathcal T)$ with an edge incident to $u_1$ as well as a split component of $\mathcal S_k(\mathcal T)$ with an edge incident to $v_k$.
We call these classes the \emph{strands} of $\mathcal T$, as, intuitively, they run through the whole rope.
We call $|\mathcal T| \coloneqq |\Sigma(\mathcal T)|$ the \emph{thickness} of $\mathcal T$.
For an edge $e \in E(u_1)$, we let $\mathcal S^1_{\mathcal T}(e)$ denote the split component of $\mathcal S_1(\mathcal T)$ that contains $e$, and, for an edge $e \in E(v_k)$, we let $\mathcal S^k_{\mathcal T}(e)$ denote the split component of $\mathcal S_k(\mathcal T)$ that contains $e$.
Finally, for a block representative $B \in \mathcal B_{u_1}$, we let $\Sigma_B(\mathcal T) \coloneqq \{C \in \Sigma(\mathcal T) \mid \mathcal S^1_{\mathcal T}(e) \in C \text{ for some } e \in B\}$ denote the strands that contain edges of $B$.

Our last invariant states that, if a block representative is spread over at least three strands of a circular rope, then some strand of the rope is mapped to itself when following the rope once around.
In the initial instance, this holds as such a rope only visits the copies of two vertices of a shared block.
Every such rope of a later instance corresponds to a rope of the previous instance with corresponding strands, which allows us to maintain the invariant.
In turn, the invariant ensures that the toroidal case of \texttt{SimplifyMatching} only arises in a form that we can handle (see \Cref{lm:necessaryToroidal}).
The invariant only concerns block representatives with edges in more than two strands.
In the toroidal case, these are exactly the block representatives with at least three edges, whereas block representatives with two edges only lead to binary decisions.

\begin{figure}[t]
  \centering
  \begin{subfigure}[b]{\textwidth}
    \centering
    \includegraphics[page=1]{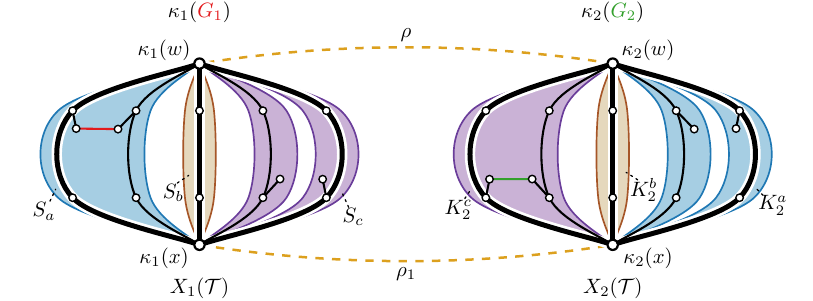}
    \caption{}
  \end{subfigure}

  \begin{subfigure}[b]{0.55\textwidth}
    \centering
    \includegraphics[page=2]{figures/toroidalInit}
    \caption{}
  \end{subfigure}
  \hfill
  \begin{subfigure}[b]{0.4\textwidth}
    \centering
    \includegraphics[page=3]{figures/toroidalInit}
    \caption{}
  \end{subfigure}
  \caption{The initialization of \Cref{inv:toroidal}.
    \textbf{(a)}~The copy $\kappa_1(\G1)$ and the mirrored copy $\kappa_2(\G2)$ in $\mathrm{Sync}(I)$, where only the pipes $\rho_1$ and $\rho$ of the circular rope $\mathcal T = \kappa_1(w), \kappa_1(x), \kappa_2(x), \kappa_2(w)$ are shown.
    The lenses are the split components of $X_1(\mathcal T)$ and $X_2(\mathcal T)$, colored by their strands $C_a$ (blue), $C_b$ (brown), and $C_c$ (violet).
    The bold paths are copies of three $wx$-paths of the shared graph, one in each of $S_a$, $S_b$, and $S_c$.
    The block representative of $\kappa_1(w)$ consists of all its edges, which belong to the three strands.
    \textbf{(b)}~The shared graph of $I$, where the $wx$-paths $\pi^a$, $\pi^b$, and $\pi^c$ whose copies are bold in~(a) are highlighted.
    \textbf{(c)}~If a pair of $\mathcal T$ consists of the copies $\kappa(w)$ and $\kappa(y)$ for a vertex $y \neq x$, here an inner vertex of $\pi^a$, the copies of $\pi^b$ and $\pi^c$ lie in a common split component $K$ of this pair (gray), which merges their strands.}
  \label{fig:toroidalInit}
\end{figure}

\begin{invariant}{\textnormal{\textbf{(toroidal)}}}
  \label{inv:toroidal}
  Let $\mathcal T = u_1, v_1, \dots, u_k, v_k$ be a circular $\rho$-rope with thickness $|\mathcal T| \geq 3$, and let $\varphi \coloneqq \varphi_{v_k u_1}$.
  If there exists a block representative $B \in \mathcal B_{u_1}$ with $|\Sigma_B(\mathcal T)| > 2$, then there exists an edge $e \in E(v_k)$ with $\mathcal S^k_{\mathcal T}(e) \equivt \mathcal S^1_{\mathcal T}(\varphi(e))$.
\end{invariant}
\begin{proof}[Initialization]
  Let $S_a$, $S_b$, and $S_c$ be split components of $\mathcal S_1(\mathcal T)$ that contain edges of $B$ and belong to pairwise distinct strands $C_a$, $C_b$, and $C_c$ of $\Sigma_B(\mathcal T)$.
  Let $w$ and $x$ be the vertices of $V(\GU) = V(\GI)$ whose copies are $u_1$ and $v_1$, respectively.
  By the definition of a rope, the two vertices of every pair $X_i(\mathcal T)$ belong to the same connected component of $H$, and thus both lie in $\kappa_1(\G1)$ or both lie in $\kappa_2(\G2)$.
  As every pipe of $\mathrm{Sync}(I)$ matches the two copies of a vertex, $v_i$ and $u_{i+1}$ are copies of the same vertex, and thus consecutive pairs lie in distinct copies.
  Without loss of generality, we assume that $X_1(\mathcal T)$ lies in $\kappa_1(\G1)$, i.e., $u_1 = \kappa_1(w)$ and $v_1 = \kappa_1(x)$.
  Then $X_i(\mathcal T)$ lies in $\kappa_{\gamma(i)}(\G{\gamma(i)})$, where $\gamma(i) = 1$ if $i$ is odd and $\gamma(i) = 2$ otherwise.
  We show that $\mathcal T$ only visits the copies of $w$ and $x$, i.e., that $X_i(\mathcal T) = \{\kappa_{\gamma(i)}(w), \kappa_{\gamma(i)}(x)\}$ for every $i \in [k]$; see \Cref{fig:toroidalInit} for an illustration.

  Recall from the definition of block representatives that $B = \kappa_1(E_{B'}(w))$ for a shared block $B'$ of \GI.
  We apply \Cref{lm:pnodeblocks} to the subgraph $\kappa_1(\GI)$ of $H$, its block $\kappa_1(B')$, and the split pair $X_1(\mathcal T) = \{u_1, v_1\}$.
  Each of $S_a$, $S_b$, and $S_c$ contains an edge of $B \subseteq \kappa_1(B')$, and thus the lemma yields, for $j \in \{a, b, c\}$, a $wx$-path $\pi^j$ in $B'$ whose copy $\kappa_1(\pi^j)$ lies in $S_j$.
  As $S_a$, $S_b$, and $S_c$ are distinct split components of $X_1(\mathcal T)$, these paths are internally disjoint.
  We use these paths to prove the following claim.

  \begin{claim}
    \label{cl:ropeCopies}
    For every $i \in [k]$, we have $X_i(\mathcal T) = \{\kappa_{\gamma(i)}(w), \kappa_{\gamma(i)}(x)\}$, and, for $j \in \{a, b, c\}$, the split component $K^j_i$ of $X_i(\mathcal T)$ that contains $\kappa_{\gamma(i)}(\pi^j)$ belongs to $C_j$.
  \end{claim}
  \begin{claimproof}
    We proceed by induction on $i$.
    For $i = 1$, the statement holds by definition.
    Now let $i \in [k-1]$, and assume that the claim holds for $i$, i.e., $X_i(\mathcal T) = \{u_i, v_i\} = \{\kappa_{\gamma(i)}(w), \kappa_{\gamma(i)}(x)\}$ and $K^j_i \in C_j$ for $j \in \{a, b, c\}$.
    As $w$ and $x$ play symmetric roles, we assume that $v_i = \kappa_{\gamma(i)}(w)$, and thus $u_{i+1} = \kappa_{\gamma(i+1)}(w)$, as $\rho_i$ matches the two copies of $w$.
    Let $y$ be the vertex of \GI with $v_{i+1} = \kappa_{\gamma(i+1)}(y)$, and assume for the sake of contradiction that $y \neq x$.
    As the paths~$\pi^a$,~$\pi^b$, and~$\pi^c$ are internally disjoint, $y$ is an inner vertex of at most one of them, say not of $\pi^b$ and~$\pi^c$.
    Then $(\pi^b \cup \pi^c) - w$ is connected and avoids $y$, and thus the copies of $\pi^b$ and $\pi^c$ belong to the same split component $K$ of $X_{i+1}(\mathcal T)$.
    As $\rho_i$ maps the edges of $\kappa_{\gamma(i)}(\pi^b)$ and $\kappa_{\gamma(i)}(\pi^c)$ incident to $v_i$ (which belong to $K^b_i$ and $K^c_i$, respectively) to the edges of their copies incident to $u_{i+1}$, we obtain $K^b_i \simt K \simt K^c_i$.
    This contradicts $C_b \neq C_c$, as $K^b_i \in C_b$ and $K^c_i \in C_c$ by the inductive hypothesis.
    Hence, $y = x$, i.e., $X_{i+1}(\mathcal T) = \{\kappa_{\gamma(i+1)}(w), \kappa_{\gamma(i+1)}(x)\}$.

    It remains to show that $K^j_{i+1} \in C_j$ for $j \in \{a, b, c\}$.
    The pipe $\rho_i$ maps the edge of $\kappa_{\gamma(i)}(\pi^j)$ incident to $v_i$, which belongs to $K^j_i$, to the edge of $\kappa_{\gamma(i+1)}(\pi^j)$ incident to $u_{i+1}$, which belongs to $K^j_{i+1}$.
    This yields $K^j_i \simt K^j_{i+1}$, and thus $K^j_{i+1} \in C_j$ by the inductive hypothesis.
  \end{claimproof}

  As $\rho$ matches $v_k$ and $u_1 = \kappa_1(w)$, we have $v_k = \kappa_2(w)$.
  Let $e$ be the edge of $\kappa_2(\pi^a)$ incident to $v_k$.
  Then $\mathcal S^k_{\mathcal T}(e) = K^a_k \in C_a$ by \Cref{cl:ropeCopies}.
  Moreover, $\varphi(e)$ is the edge of $\kappa_1(\pi^a)$ incident to $u_1$ by the construction of $\mathrm{Sync}(I)$, and thus $\mathcal S^1_{\mathcal T}(\varphi(e)) = S_a \in C_a$.
  Hence, $\mathcal S^k_{\mathcal T}(e) \equivt \mathcal S^1_{\mathcal T}(\varphi(e))$, which concludes the proof.
\end{proof}

When maintaining \Cref{inv:toroidal}, we will use the following lemma, which states that strands that contain edges of a block representative are accompanied by block representatives along the entire rope; see \Cref{fig:rope}.
Intuitively, such a rope can only pass through pairs of vertices that are the two poles of a parallel over which a block representative is spread.

\begin{lemma}
  \label{lm:carriedStrands}
  Let \acspi be an annotated instance that satisfies \Cref{inv:singleBlock,inv:parallelBlocks}, let $\mathcal T = u_1, v_1, \dots, u_k, v_k$ be a circular rope, and let $B \in \mathcal B_{u_1}$.
  Assume that three split components of $\mathcal S_1(\mathcal T)$ that contain edges of $B$ belong to pairwise distinct equivalence classes $C_a$, $C_b$, and $C_c$ of $\equivt$.
  Then $C_a, C_b, C_c \in \Sigma_B(\mathcal T)$, and, for every $i \in [k]$, there is a block representative $B_i \in \mathcal B_{u_i}$ such that each of $C_a$, $C_b$, and $C_c$ contains a split component of $\mathcal S_i(\mathcal T)$ that contains an edge of $B_i$.
\end{lemma}
\begin{proof}
  Note that all vertices of $\mathcal T$ are matched, as $\mathcal T$ is circular.
  We show by induction on $i \in [k]$ that there is a block representative $B_i \in \mathcal B_{u_i}$ such that, for $j \in \{a, b, c\}$, the class $C_j$ contains a split component $S^j_i \in \mathcal S_i(\mathcal T)$ that contains an edge of $B_i$.
  For $i = 1$, this holds for $B_1 \coloneqq B$ by assumption.

  Now assume that the statement holds for some $i \in [k]$.
  The split components $S^a_i$, $S^b_i$, and~$S^c_i$ are pairwise distinct, as $C_a$, $C_b$, and $C_c$ are.
  By \Cref{inv:singleBlock}, the edges of $B_i$ belong to a single split component of $u_i$, i.e., to a single block $\mathfrak B$ of $H$ that contains $u_i$.
  The block $\mathfrak B$ contains $v_i$, as otherwise the connected graph $\mathfrak B - u_i$ would put all edges of $B_i$ into the same split component of $X_i(\mathcal T)$.
  By \Cref{lm:pnodeblocks}, each of $S^a_i$, $S^b_i$, and $S^c_i$ contains edges incident to both $u_i$ and $v_i$.
  As these are three distinct split components, $u_i$ and $v_i$ are the poles of a parallel $\mu$ with $S^a_i, S^b_i, S^c_i \in \delta_\mu(B_i)$.
  By \Cref{inv:parallelBlocks}, there is a block representative $B'_i \in \mathcal B_{v_i}$ with $\delta_\mu(B'_i) = \delta_\mu(B_i)$, i.e., each $S^j_i$ contains an edge $b_j \in B'_i$ incident to $v_i$.
  If $i < k$, then $B_{i+1} \coloneqq \varphi_i(B'_i)$ is a block representative of $u_{i+1}$, as $\mathcal B_{u_{i+1}} = \varphi_i(\mathcal B_{v_i})$ by the definition of block representatives.
  For $j \in \{a, b, c\}$, the split component of $\mathcal S_{i+1}(\mathcal T)$ that contains the edge $\varphi_i(b_j)$ of $B_{i+1}$ is related to $S^j_i$ by $\simt$, and thus belongs to $C_j$, which completes the induction.

  Finally, for $i = k$, the split component $S^j_k$ contains the edge $b_j$ incident to $v_k$, and $S^j_1$ contains an edge of $B$ incident to $u_1$.
  Hence, $C_j$ is a strand and belongs to $\Sigma_B(\mathcal T)$ for $j \in \{a, b, c\}$.
\end{proof}

We conclude this section by noting that the reduction from \SEFE yields a well-formed annotated instance, which is the starting point for the operations in \Cref{sec:ops}.
Due to the initialization proofs above, we obtain the following.

\begin{lemma}
  \label{lm:initialWellFormed}
  Let $I$ be an instance of \SEFE.
  Then the annotated instance $(\mathrm{Sync}(I), \mathcal B)$ is well-formed.
\end{lemma}

\section{Operations for Constrained Pipes}
\label{sec:ops}
In this section, we adapt the operations of the algorithm for \SyncPlan by Bläsius et al.~\cite{Blaesius23} to constrained pipes.
As \CSyncPlanShort is NP-complete in general (\Cref{prop:cspHard}), we cannot expect to handle arbitrary partial constraints.
Instead, we rely on the invariants from \Cref{sec:invariants}, which restrict the cases that can arise.
\Cref{tab:invariants} lists what each invariant is needed for.
Throughout this section, let \acspi be a well-formed annotated instance with $\mathcal I = (H, \psi, \mc P, \mc C, \mc X)$.
We distinguish two kinds of operations.
The \emph{standard operations} \texttt{SimplifyMatching}, \texttt{EncapsulateAndJoin}, and \texttt{PropagatePQ} change the graph~$H$ and the set of pipes $\mc P$ exactly like their counterparts in \SyncPlan.
To handle the partial constraints, they additionally use \emph{auxiliary operations}, which change neither $H$ nor $\mc P$, but simplify the partial constraints of a pipe or move them between pipes.
In addition, as in \SyncPlan, \texttt{ConvertSmall} turns a P-vertex of degree at most~3, whose rotation is fixed up to reversal, into a C-vertex, such that all other operations only need to handle pipes of degree at least~4.
For every operation, we show that it yields an equivalent well-formed annotated instance in polynomial time, where the running time of a standard operation includes its applications of auxiliary operations.
Every PC-tree that an operation creates by applying restrictions or intersections is satisfied by every solution, as we show in the corresponding lemmas.
If one of them is the null tree, we thus report a no-instance without mentioning this explicitly.
We first consider \texttt{ConvertSmall}, then introduce the auxiliary operations, and finally adapt the three standard operations.

\subsection{ConvertSmall}

As in \SyncPlan, a P-vertex $u$ of degree at most~3 behaves like a C-vertex, since its rotation is fixed up to reversal.
The operation \texttt{ConvertSmall} converts such a vertex into a C-vertex as follows.
If $u$ is unmatched, we simply make $u$ a C-vertex and choose an arbitrary default rotation $\psi(u)$.
Otherwise, let $\rho = (u, v, \varphi_{uv}, \mc R_\rho)$ be the pipe that matches~$u$, where we assume without loss of generality that $u$ is the anchor of $\rho$.
We make $u$ and $v$ C-vertices with an arbitrary default rotation $\psi(u)$ and the default rotation $\psi(v) \coloneqq \overline{\varphi_{uv}(\psi(u))}$, and we add to $\mc C$ the equation that $u$ is flipped if and only if $v$ is flipped.
By \Cref{prop:PCProperties}, every partial constraint $R \in \mc R_\rho$ satisfies $L(R) = E(u)$ and consists of a single C-node $\mu_R$ of degree~3, whose flip is thus determined by the flip of $u$.
We therefore replace the variable of~$\mu_R$ in $\mc C$ by the variable of $u$, or by its negation if the default rotation of~$\mu_R$ is the reverse of~$\psi(u)$.
Finally, we remove $\rho$ together with its partial constraints and its annotation $\mathcal B(\rho)$.

\begin{lemma}
  \label{lm:convertSmall}
  Applying \texttt{ConvertSmall} to a P-vertex of degree at most~3 of a well-formed annotated instance yields an equivalent well-formed annotated instance in polynomial time.
\end{lemma}
\begin{proof}
  The operation takes polynomial time, and the statement is clear if $u$ is unmatched.
  We thus assume that $u$ is matched, and we let $\mathcal I'$ denote the resulting annotated instance.
  As $u$ and $v$ have degree at most~3, every rotation of $u$ is $\psi(u)$ or $\overline{\psi(u)}$, and every rotation of~$v$ is $\psi(v)$ or $\overline{\psi(v)}$.
  Moreover, an embedding satisfies $\varphi_{uv}(\Emb(u)) = \overline{\Emb(v)}$ if and only if $u$ and~$v$ are either both flipped or both not flipped.
  Hence, the new equation of $\mc C$ is equivalent to~$\rho$ if we ignore its partial constraints.
  Every partial constraint $R \in \mc R_\rho$ consists of a single C-node of degree~3 and is thus satisfied by every rotation of $u$, and the flip of its C-node is determined by the flip of $u$ as encoded by the substitution in $\mc C$.
  Hence, $\mathcal I$ and $\mathcal I'$ have the same solutions.

  Recall from \Cref{sec:invariants} that we replace every C-vertex with a wheel whenever we compute an SPQR-tree of $H$, which changes neither the split components of P-vertices nor those of pairs of P-vertices.
  Hence, every P-vertex of $\mathcal I'$ has the same split components as in $\mathcal I$, and every parallel of $\mathcal I'$ is a parallel of $\mathcal I$ with the same split components.
  As we only remove $\rho$ and do not change any other pipe, partial constraint, P-node synchronization, or annotation, \Cref{inv:singleBlock,inv:partialConstraints,inv:pipestructure,inv:terminal,inv:parallelBlocks} remain satisfied, and every circular rope of $\mathcal I'$ is also a circular rope of $\mathcal I$, which yields \Cref{inv:toroidal}.
  Finally, $\mathcal I - \mathcal X$ and $\mathcal I' - \mathcal X$ have the same solutions by the same argument, which yields \Cref{inv:sync}.
\end{proof}

From now on, we assume that \texttt{ConvertSmall} is applied exhaustively after every other operation, i.e., whenever we apply an operation, every P-vertex, and thus every pipe, has degree at least~4.

\subsection{Auxiliary Operations}

Next, we introduce the auxiliary operations that the three standard operations rely on.
\texttt{MakeRestrictionExplicit} replaces a partial constraint by a refinement that every solution satisfies, and \texttt{UnifyPartialConstraints} uses it to merge partial constraints with the same leaves.
\texttt{ReplaceLeaf} exchanges the leaf of a partial constraint outside of its block representative, \texttt{RemoveFreeLeaves} removes leaves whose position is only restricted by the partial constraints of their pipe, and \texttt{MovePartialConstraint} moves a partial constraint to another pipe.

\subsubsection{MakeRestrictionExplicit and UnifyPartialConstraints}

\begin{figure}
  \centering
  \begin{subfigure}[t]{0.48\textwidth}
    \centering
    \includegraphics[page=1]{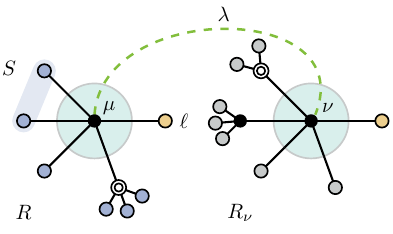}
    \caption{}
  \end{subfigure}
  \hfill
  \begin{subfigure}[t]{0.48\textwidth}
    \centering
    \includegraphics[page=2]{figures/makeRestrictionExplicit}
    \caption{}
  \end{subfigure}
  \caption{An application of \texttt{MakeRestrictionExplicit} to a partial constraint $R$ with $L(R) = B_R \cup \{\ell\}$, where the leaves of $B_R$ are blue.
    \textbf{(a)}~The P-node $\mu$ of $R$ adjacent to $\ell$ is synchronized with the P-node $\nu$ of another partial constraint $R_\nu$, where $\lambda$ maps every edge of $\mu$ to the edge of $\nu$ in the same direction.
    Applying the restriction $S$ to $R$ yields the implicit refinement $R'$.
    \textbf{(b)}~In $R'$, the subtree $K_\mu$ takes the place of $\mu$, and replacing $\nu$ with the copy $\lambda(K_\mu)$ yields $R'_\nu$.
    Nothing changes outside of the shaded disks.
    The flips of the C-nodes of $K_\mu$ and $\lambda(K_\mu)$ (purple) are synchronized via~$\mc C$, and only the P-nodes $\kappa$ and $\kappa_\nu$ remain synchronized, via $\lambda_\kappa$.}
  \label{fig:makeRestrictionExplicit}
\end{figure}

Let $\rho \in \mc P$ be a pipe with anchor $u$ and let $R \in \mc R_\rho$.
We call a refinement $R'$ of $R$ an \emph{implicit refinement} of $R$ if $\Emb(u)$ satisfies $R'$ for every solution \Emb of $\mathcal I$.
For example, if a set $S \subseteq L(R)$ is consecutive with respect to $L(R)$ in every solution, then the PC-tree obtained from $R$ by applying the restriction $S$ is an implicit refinement of $R$.
The operation \texttt{MakeRestrictionExplicit} takes an implicit refinement $R'$ of $R$ and replaces $R$ with $R'$.
While updating $R$ itself is straightforward, the difficulty lies in updating the synchronization constraints that involve $R$.

Recall that every C-node of $R$ is contained in a unique C-node of the refinement $R'$, and that every P-node $\mu$ of $R$ corresponds to a subtree $K_\mu$ of $R'$; see \Cref{fig:makeRestrictionExplicit}.
If some P-node of $R$ is involved in a P-node synchronization, then, by \Cref{inv:partialConstraints,inv:sync}, we have $L(R) = B_R \cup \{\ell\}$, and the P-node $\mu$ of $R$ adjacent to the leaf $\ell$ is the only P-node of $R$ that is involved in P-node synchronizations.
By \Cref{prop:syncProperties}, every P-node that is (indirectly) synchronized with $\mu$ is synchronized with $\mu$ directly, and $\mu$ is involved in at most one self-synchronization $(\mu, \mu, \pi, 1)$.

If $\mu$ has such a self-synchronization, we may assume that $\pi(K_\mu) = K_\mu$.
Indeed, in every solution, the rotation $\sigma_\mu$ of $\mu$ satisfies $K_\mu$, and thus $\pi(\sigma_\mu) = \overline{\sigma_\mu}$ satisfies $\pi(K_\mu)$.
Since the set of orders represented by a PC-tree is closed under reversal, $\sigma_\mu$ also satisfies $\pi(K_\mu)$.
Replacing $K_\mu$ with $K_\mu \cap \pi(K_\mu)$ in $R'$ thus yields another implicit refinement of $R$, which we use instead of $R'$, and which has the desired property, as $\pi^2$ is the identity by \Cref{prop:permutations}.

In the following, we let $\kappa$ denote the node of $K_\mu$ adjacent to the leaf that corresponds to the edge $\mu\ell$.
Note that the permutation $\pi$ of a self-synchronization fixes the edge $\mu\ell$ by \Cref{inv:sync}, and thus also the node $\kappa$.
The operation proceeds in the following steps, where only the first one applies if no P-node of $R$ is involved in a P-node synchronization.

\begin{enumerate}
  \item We add to $\mc C$ the equations that synchronize the flips of the C-nodes of $R$ with those of the C-nodes of $R'$ that contain them, and we replace $R$ with $R'$.
  \item For every P-node synchronization $(\mu, \nu, \lambda, x) \in \mc X$ with $\nu \neq \mu$, we replace $\nu$ in its partial constraint by the copy $\lambda(K_\mu)$ of $K_\mu$, whose leaves are the edges incident to $\nu$, and we let $\kappa_\nu$ denote the node of this copy that corresponds to $\kappa$.
  We add to $\mc C$ the equations and inequations that require corresponding C-nodes of $K_\mu$ and $\lambda(K_\mu)$ to be ordered $x$-consistently under $\lambda$.
  If $\nu$ is synchronized with $\mu$ by two synchronizations $(\mu, \nu, \lambda, 0)$ and $(\mu, \nu, \lambda', 1)$, their transitive synchronization is the self-synchronization of $\mu$ by \Cref{prop:syncProperties}, i.e., $\lambda = \lambda' \circ \pi$.
  As $\pi(K_\mu) = K_\mu$ and $\pi$ fixes $\kappa$, both yield the same copy $\lambda(K_\mu) = \lambda'(\pi(K_\mu)) = \lambda'(K_\mu)$ and the same node $\kappa_\nu$, and $\nu$ is replaced only once.
  \item We replace every P-node synchronization $(\mu, \nu, \lambda, x)$ with $\nu \neq \mu$ by $(\kappa, \kappa_\nu, \lambda_\kappa, x)$, where~$\lambda_\kappa$ is the bijection between the edges incident to $\kappa$ and $\kappa_\nu$ induced by $\lambda$.
  Similarly, we replace a self-synchronization $(\mu, \mu, \pi, 1)$ by $(\kappa, \kappa, \pi_\kappa, 1)$, where $\pi_\kappa$ is the permutation of the edges incident to $\kappa$ induced by $\pi$, which is well-defined as $\pi(K_\mu) = K_\mu$ and $\pi$ fixes $\kappa$.
  We analogously update the transitive synchronizations between two nodes that are both synchronized with $\mu$.
  If $\kappa$ is a C-node, every new synchronization, including a self-synchronization of $\kappa$, is equivalent to an equation or inequation between the flips of its two nodes, which we add to $\mc C$ instead.
\end{enumerate}

\begin{lemma}
  \label{lm:makeRestrictionExplicit}
  Applying \texttt{MakeRestrictionExplicit} to a well-formed annotated instance yields an equivalent well-formed annotated instance in polynomial time.
\end{lemma}
\begin{proof}
  Let $\mathcal I'$ denote the resulting instance and let $\mathcal X'$ denote its set of P-node synchronizations.
  We consider the case that $R$ has a synchronized P-node $\mu$, as the other case is a simpler version of it in which no synchronization changes.

  First, let \Emb be a solution of $\mathcal I$.
  As $R'$ is an implicit refinement of $R$, $\Emb(u)$ satisfies $R'$, and thus the rotation $\sigma_\mu$ that $\Emb(u)$ induces on $\mu$ satisfies $K_\mu$.
  The rotation of every P-node $\nu$ with $(\mu, \nu, \lambda, x) \in \mc X$ is $\lambda(\sigma_\mu)$ if $x = 0$ and $\overline{\lambda(\sigma_\mu)}$ if $x = 1$.
  In both cases, it satisfies $\lambda(K_\mu)$, and thus \Emb satisfies the partial constraint obtained by replacing $\nu$ with $\lambda(K_\mu)$.
  As the leaves~$E(\mu)$ of $K_\mu$ and the leaves $E(\nu)$ of each copy $\lambda(K_\mu)$ are ordered $x$-consistently under $\lambda$, so are their corresponding inner nodes.
  The same holds between the inner nodes of two copies and for the inner nodes of $K_\mu$ under a self-synchronization of $\mu$.
  Moreover, the rotation that $\Emb(u)$ induces on a C-node of $R$ is the restriction of the rotation that it induces on the C-node of $R'$ that contains it.
  Hence, \Emb satisfies all new constraints of $\mc C$ and all new P-node synchronizations, and it is thus a solution of $\mathcal I'$.

  Conversely, let $\Emb'$ be a solution of $\mathcal I'$.
  As every partial constraint of $\mathcal I'$ is at least as restrictive as its counterpart in $\mathcal I$, $\Emb'$ satisfies $\mathcal C$ and all partial constraints of $\mathcal I$ and is thus a solution of $\mathcal I - \mathcal X$.
  Consider a removed P-node synchronization $\omega = (\mu, \nu, \lambda, x)$ with $\nu \neq \mu$.
  The rotations of $\mu$ and $\nu$ are determined by the rotations of the inner nodes of $K_\mu$ and of the copy $\lambda(K_\mu)$ that replaced $\nu$, which correspond to each other under $\lambda$.
  The nodes $\kappa$ and~$\kappa_\nu$ are ordered $x$-consistently due to the new P-node synchronization, or due to the new equation or inequation if $\kappa$ is a C-node.
  Every other inner node of $K_\mu$ is not adjacent to the leaf that corresponds to the edge $\mu\ell$, and thus each of its subtrees contains an edge other than $\mu\ell$.
  Hence, the corresponding inner nodes of $K_\mu$ and $\lambda(K_\mu)$ are ordered $x$-consistently by the block part of $\omega$, which $\Emb'$ satisfies by \Cref{inv:sync}.
  Therefore, the rotations that $\Emb'$ induces on $\mu$ and~$\nu$ are $x$-consistent under $\lambda$.
  The synchronizations between two nodes that are synchronized with $\mu$ are satisfied analogously, and so is a possible self-synchronization~$(\mu, \mu, \pi, 1)$, where $K_\mu$ itself takes the role of the copy, since $\pi(K_\mu) = K_\mu$.
  Hence, $\Emb'$ is a solution of $\mathcal I$.

  It remains to show that $\mathcal I'$ is well-formed.
  As the graph, the pipes, the annotation, and the leaves of all partial constraints remain unchanged, \Cref{inv:singleBlock,inv:partialConstraints,inv:pipestructure,inv:terminal,inv:parallelBlocks,inv:toroidal} remain satisfied.
  For \Cref{inv:sync}, note that new P-node synchronizations only arise if $\kappa$ is a P-node.
  The node~$\kappa$ and each node $\kappa_\nu$ are adjacent to the leaf of their partial constraint that is not contained in its block representative, and $\lambda_\kappa$ maps the edges to these leaves to each other.
  Hence, the new synchronizations are block-local.
  Every solution of $\mathcal I' - \mathcal X'$ is a solution of $\mathcal I - \mathcal X$ and thus satisfies the block parts of the removed synchronizations, which imply the block parts of the new ones.
  Finally, the operation replaces each of the polynomially many synchronized P-nodes at most once, and thus runs in polynomial time.
\end{proof}

Using \texttt{MakeRestrictionExplicit}, the operation \texttt{UnifyPartialConstraints} takes a pipe $\rho \in \mc P$ and ensures that no two partial constraints of $\rho$ have the same set of leaves.
Let $R_1, R_2 \in \mc R_\rho$ be two partial constraints with $L(R_1) = L(R_2)$.
Note that we cannot simply replace $R_1$ and $R_2$ with their intersection, as their inner nodes may be involved in synchronization constraints.
Instead, observe that the intersection $R_1 \cap R_2$ is an implicit refinement of both $R_1$ and $R_2$, as every solution satisfies both.
We write $R_1 = R_2$ if $\omega(R_1) = \omega(R_2)$, i.e., if $R_1$ and $R_2$ coincide up to the default rotations of their C-nodes.
As long as $R_1 \neq R_2$, one of them, say $R_i$, differs from the intersection $R_1 \cap R_2$ of their current versions.
We then apply \texttt{MakeRestrictionExplicit} to $R_i$ with the implicit refinement $R_1 \cap R_2$.
A single application to each of them does not necessarily suffice, as \texttt{MakeRestrictionExplicit} also refines every P-node that is synchronized with a refined P-node of $R_i$, and such a P-node may belong to the other partial constraint, which then changes again.
As every application replaces one of them with a strict refinement, this happens at most $O(|L(R_1)|)$ times by \Cref{prop:strictRefinement}.
Once $R_1 = R_2$, we replace every occurrence of a C-node of $R_2$ in $\mc C$ with the corresponding C-node of $R_1$, adjusting the equations and inequations if their default rotations differ.
Moreover, we replace every occurrence of a P-node of $R_2$ in $\mc X$ with the corresponding P-node of $R_1$, treating the resulting synchronizations as described before \Cref{prop:syncProperties}.
Finally, we remove $R_2$ from $\rho$.
We repeat this for all pairs of partial constraints of $\rho$ with the same set of leaves.

\begin{lemma}
  \label{lm:unify}
  Applying \texttt{UnifyPartialConstraints} to a pipe of a well-formed annotated instance yields an equivalent well-formed annotated instance in polynomial time, in which no two partial constraints of this pipe have the same set of leaves.
\end{lemma}
\begin{proof}
  By \Cref{lm:makeRestrictionExplicit}, the applications of \texttt{MakeRestrictionExplicit} preserve equivalence and well-formedness.
  As $R_1 \neq R_2$ implies that $R_1 \cap R_2$ is a strict refinement of $R_1$ or $R_2$, every application replaces one of them with a strict refinement, while the other one is either refined or remains unchanged.
  By \Cref{prop:strictRefinement}, after $O(|L(R_1)|)$ applications for each pair, we have thus either identified a no-instance or $R_1$ and $R_2$ have become equal.
  Hence, the operation runs in polynomial time.
  Once $R_1 = R_2$, every rotation of the anchor of $\rho$ induces the same rotations on corresponding inner nodes of $R_1$ and $R_2$, up to the default rotations of their C-nodes, and thus identifying them and removing $R_2$ yields an equivalent instance.
  The graph, the pipes, the annotation, and the leaves of the remaining partial constraints are not affected, and thus \Cref{inv:singleBlock,inv:partialConstraints,inv:pipestructure,inv:terminal,inv:parallelBlocks,inv:toroidal} remain satisfied.
  As $R_1$ and $R_2$ have the same leaves, replacing a P-node of $R_2$ with the corresponding P-node of $R_1$ preserves block-locality, and the identification does not affect the solutions of $\mathcal I - \mathcal X$.
  Hence, \Cref{inv:sync} remains satisfied.
\end{proof}

We implicitly apply \texttt{UnifyPartialConstraints} to every pipe at the end of every standard operation.
In particular, no two partial constraints of a pipe have the same set of leaves after each standard operation.

\subsubsection{ReplaceLeaf}

The operation \texttt{ReplaceLeaf} exchanges the edge of a partial constraint that does not belong to its block representative.
Intuitively, if this edge always lies in the same gap between the edges of the block representative as another edge, then the partial constraint restricts both edges in the same way, and it may equally well refer to the other edge.
Let $\rho = (u, v, \varphi_{uv}, \mc R_\rho) \in \mc P$ be a pipe with anchor $u$, let $R \in \mc R_\rho$ with $L(R) = B_R \cup \{\ell\}$, and let $\ell' \in E(u) \setminus L(R)$.
The operation can be applied if $\{\ell, \ell'\}$ is consecutive with respect to $B_R$ in $\Emb(u)$ for every planar embedding \Emb of $H$ with $\varphi_{uv}(\Emb(u)) = \overline{\Emb(v)}$.
It replaces $R$ with the PC-tree $R'$ obtained from~$R$ by renaming the leaf $\ell$ to $\ell'$, where every inner node of~$R$, and thus every synchronization constraint involving it, is kept.

\begin{lemma}
  \label{lm:replaceLeaf}
  Applying \texttt{ReplaceLeaf} to a well-formed annotated instance yields an equivalent well-formed annotated instance in polynomial time.
\end{lemma}
\begin{proof}
  Let $\mathcal I'$ denote the resulting instance, which is clearly computed in polynomial time.
  Every solution of $\mathcal I$, of $\mathcal I'$, of $\mathcal I - \mathcal X$, and of $\mathcal I' - \mathcal X$ is a planar embedding \Emb of $H$ with $\varphi_{uv}(\Emb(u)) = \overline{\Emb(v)}$, as $u$ and $v$ are matched by a pipe with bijection $\varphi_{uv}$ in all four instances.
  By assumption, $\{\ell, \ell'\}$ is thus consecutive with respect to $B_R$ in $\Emb(u)$.
  Hence, $\Emb(u)$ satisfies~$R$ if and only if it satisfies $R'$, and the inner nodes of~$R$ and $R'$ have the same rotations.
  Therefore, $\mathcal I$ and $\mathcal I'$ have the same solutions, and so do $\mathcal I - \mathcal X$ and $\mathcal I' - \mathcal X$.

  As the graph, the pipes, and the annotation remain unchanged, \Cref{inv:singleBlock,inv:pipestructure,inv:terminal,inv:parallelBlocks,inv:toroidal} remain satisfied.
  As $L(R') = B_R \cup \{\ell'\}$, \Cref{inv:partialConstraints} is satisfied.
  Finally, if the P-node of $R$ adjacent to $\ell$ is synchronized, the corresponding P-node of $R'$ is adjacent to $\ell'$, and thus every synchronization remains block-local.
  As $\mathcal I - \mathcal X$ and $\mathcal I' - \mathcal X$ have the same solutions, \Cref{inv:sync} remains satisfied.
\end{proof}

\subsubsection{RemoveFreeLeaves}
\label{sec:removeFreeLeaves}

\begin{figure}[t]
  \centering
  \begin{subfigure}[t]{\textwidth}
    \centering
    \includegraphics[page=1]{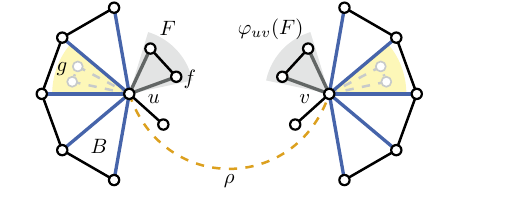}
    \caption{}
  \end{subfigure}

  \begin{subfigure}[t]{0.44\textwidth}
    \centering
    \includegraphics[page=2]{figures/freeEdges2}
    \caption{}
  \end{subfigure}
  \hfill
  \begin{subfigure}[t]{0.54\textwidth}
    \centering
    \includegraphics[page=3]{figures/freeEdges2}
    \caption{}
  \end{subfigure}
  \caption{Illustration of \texttt{RemoveFreeLeaves}.
    \textbf{(a)}~A pipe $\rho$ that matches $u$ and $v$, where the edges of the block representative $B$ of $u$ and of its image at $v$ are blue.
    The edges of the triangle at~$u$ form a free set $F$ (gray), as the triangle and its copy at $v$ can be moved consistently into any gap between the remaining edges, such as the gap $g$ (shaded).
    \textbf{(b)}~A partial constraint $R$ with a leaf $f \in F$ is replaced with its projection $R\vert_{B}$, and the synchronization of its node $\mu_f$ with a P-node~$\nu$ of another partial constraint is removed.
    \textbf{(c)}~Reinserting the edge $\mu_f f$ in the proof of \Cref{lm:removeFreeLeaves} for a given order of $\varepsilon_1, \dots, \varepsilon_4$.
    Left, $\mu_f$ is synchronized with $\nu$, and $\mu_f f$ is inserted at the position of its image under $\lambda$ at $\nu$.
    Right, $\mu_f$ only has a self-synchronization with the reflection $\pi$, and $\mu_f f$ is inserted into a gap on the axis of $\pi$ (dashed).}
  \label{fig:removeFreeLeaves}
\end{figure}

For the operation \texttt{RemoveFreeLeaves}, consider a matched vertex $u$ with a single block representative $B$.
Intuitively, a set $F$ of edges incident to $u$ is \emph{free} if the edges of $F$ always lie in a common gap between the edges of $B$, and only the partial constraints of its pipe restrict which gap this is; see \Cref{fig:removeFreeLeaves}(a).
The operation \texttt{RemoveFreeLeaves} removes such edges from the partial constraints.
\begin{definition}
  \label{def:free}
  Let $\rho = (u, v, \varphi_{uv}, \mc R_\rho) \in \mc P$ be a pipe with anchor $u$ and $\mathcal B_u = \{B\}$, i.e., $u$ satisfies the single-block property and has a block representative.
  A set $F \subseteq E(u) \setminus B$ is \emph{free up to $\rho$} if every planar embedding \Emb of $H$ with $\varphi_{uv}(\Emb(u)) = \overline{\Emb(v)}$ satisfies the following.
  \begin{enumerate}
    \item $F$ is consecutive with respect to $B$ in $\Emb(u)$.
    \item For every gap $g$ of $\Emb(u)\vert_{E(u) \setminus F}$, there is a planar embedding $\Emb'$ of $H$ with $\varphi_{uv}(\Emb'(u)) = \overline{\Emb'(v)}$ such that
    \begin{itemize}
      \item $\Emb'(w) = \Emb(w)$ for every vertex $w \notin \{u, v\}$,
      \item $\Emb'(u)\vert_{E(u) \setminus F} = \Emb(u)\vert_{E(u) \setminus F}$, and
      \item all edges of $F$ lie in the gap $g$ in $\Emb'(u)$.
    \end{itemize}
  \end{enumerate}
\end{definition}
Intuitively, the second property states that moving the edges of $F$ in \Emb into any gap between the remaining edges incident to $u$, and adjusting the rotation of $v$ consistently, yields a planar embedding $\Emb'$ that coincides with \Emb everywhere else; see \Cref{fig:removeFreeLeaves}(a).

Let $\rho$ and $B$ be as in \Cref{def:free}.
The operation \texttt{RemoveFreeLeaves} takes as input $\rho$ and a set $F$ that is free up to $\rho$, and it removes the edges of $F$ from the leaves of the partial constraints of $\rho$ as follows.
If no partial constraint of $\rho$ has a leaf in $F$, the operation does nothing.
Otherwise, by \Cref{inv:partialConstraints}, every partial constraint $R' \in \mc R_\rho$ with a leaf in $F$ satisfies $L(R') = B \cup \{\ell_{R'}\}$ for an edge $\ell_{R'} \in F$.
We fix an edge $f \in F$ and apply \texttt{ReplaceLeaf} to every such $R'$ with $\ell_{R'} \neq f$ to replace $\ell_{R'}$ with $f$, which is possible by the first property of freeness.
Afterwards, all partial constraints of $\rho$ with a leaf in $F$ have the leaves $B \cup \{f\}$, and we apply \texttt{UnifyPartialConstraints} to $\rho$, after which a single one of them remains, which we denote by $R$.
Let $\mu_f$ denote the inner node of $R$ adjacent to $f$.
We replace $R$ with its projection $R\vert_{B}$, and we add the flip constraints of $R\vert_{B}$ to $\mc C$, i.e., the equations that synchronize the flip of every C-node of $R\vert_{B}$ that stems from a C-node of $R$ with the flip of this C-node.
Finally, we remove all P-node synchronizations that involve $\mu_f$, which, by \Cref{inv:sync}, is the only node of $R$ that may be involved in P-node synchronizations; see \Cref{fig:removeFreeLeaves}(b).

\begin{lemma}
  \label{lm:removeFreeLeaves}
  Applying \texttt{RemoveFreeLeaves} to a well-formed annotated instance yields an equivalent well-formed annotated instance in polynomial time.
\end{lemma}
\begin{proof}
  By \Cref{lm:replaceLeaf,lm:unify}, the preparatory steps yield an equivalent well-formed annotated instance, and we may thus assume that $R$ is the only partial constraint of $\rho$ with a leaf in~$F$.
  Let $\mathcal I'$ denote the resulting instance, which is computed in polynomial time, and let~$\mathcal X'$ denote its set of P-node synchronizations.
  Every solution of $\mathcal I$ satisfies $R\vert_{B}$ and the new equations, and is thus a solution of $\mathcal I'$.

  For the converse direction, we have to turn every solution of $\mathcal I'$ into a solution of $\mathcal I$.
  For \Cref{inv:sync}, we additionally have to show that every solution of $\mathcal I' - \mc X'$ satisfies the block parts of the synchronizations in $\mc X'$.
  To handle both at once, let $\Emb'$ be a solution of $\mathcal I' - \mc X'$.
  We first show that moving the edges of $F$ turns $\Emb'$ into a solution of $\mathcal I - \mc X$, where we may choose the position of $f$ among the edges of $B$ within the limits of $R$, which yields the block parts by \Cref{inv:sync} for $\mathcal I$.
  If $\Emb'$ is even a solution of $\mathcal I'$, we then choose this position such that $\mu_f$ also satisfies its P-node synchronizations.

  The restriction $\Emb'(u)\vert_{B}$ determines the rotation of every inner node of $R$ other than $\mu_f$, as well as the order of the edges $\varepsilon_1, \dots, \varepsilon_l$ incident to $\mu_f$ other than $\mu_f f$.
  Let $\tau$ be a cyclic order of $L(R) = B \cup \{f\}$ that is represented by $R$ and coincides with $\Emb'(u)\vert_{B}$ on $B$, which exists as $\Emb'$ satisfies $R\vert_{B}$.
  If $\mu_f$ is a C-node of degree~3, no node of $R\vert_{B}$ stems from it, and we additionally require that its flip in $\tau$ satisfies the eliminated constraints of $\mc C$, which is possible as described in \Cref{sec:constraintDefs}.
  \begin{claim}
    \label{cl:removeFreeLeavesMove}
    There is a solution $\Emb_\tau$ of $\mathcal I - \mc X$ with $\Emb_\tau(u)\vert_{B \cup \{f\}} = \tau$ that coincides with $\Emb'$ on all vertices other than $u$ and $v$ and on $E(u) \setminus F$.
  \end{claim}
  \begin{claimproof}
    As $B \subseteq E(u) \setminus F$, some gap $g$ of $\Emb'(u)\vert_{E(u) \setminus F}$ lies in the gap between the edges of~$B$ that contains $f$ in $\tau$.
    By the second property of freeness applied to $g$, there is a planar embedding $\Emb_\tau$ of $H$ with $\varphi_{uv}(\Emb_\tau(u)) = \overline{\Emb_\tau(v)}$ that coincides with $\Emb'$ on all vertices other than $u$ and $v$ as well as on $E(u) \setminus F$, and that satisfies $\Emb_\tau(u)\vert_{B \cup \{f\}} = \tau$.
    Then $\Emb_\tau$ satisfies~$\rho$ and $R$ by construction.
    It satisfies all other pipes and partial constraints as $\Emb'$ does, as they only involve vertices other than $u$ and $v$ or edges of $E(u) \setminus F$.
    For the same reason, all C-vertices and all C-nodes of partial constraints other than $R$ have the same flips as in~$\Emb'$.
    Every C-node $\alpha$ of $R$ (except for, possibly, $\mu_f$ if it is a C-node of degree~3) has at least three subtrees that contain leaves of $B$, so some C-node $\alpha'$ of $R\vert_{B}$ stems from $\alpha$, and the flip of $\alpha$ in $\Emb_\tau$ is the flip of $\alpha'$ in $\Emb'$.
    Hence, due to the new equations, $\Emb_\tau$ satisfies every constraint of $\mc C$ that does not involve a C-node $\mu_f$ of degree~3.
    If $\mu_f$ is a C-node of degree~3,~$\Emb_\tau$ also satisfies the constraints of $\mc C$ that involve $\mu_f$, as we chose the flip of $\mu_f$ in $\tau$ such that it satisfies the eliminated constraints.
  \end{claimproof}

  As $\mathcal I$ is well-formed, \Cref{inv:sync} yields that $\Emb_\tau$ satisfies the block part of every P-node synchronization of $\mathcal I$.
  These block parts do not depend on $\tau$, as they only involve the order of $\varepsilon_1, \dots, \varepsilon_l$ and the rotations of P-nodes other than $\mu_f$, which are the same in $\Emb_\tau$ and $\Emb'$.
  In particular, $\Emb'$ satisfies the block parts of the synchronizations in $\mc X' \subseteq \mc X$.

  Now let $\Emb'$ be a solution of $\mathcal I'$.
  As $\mu_f$ is the only node of $R$ that may be involved in P-node synchronizations, $\Emb_\tau$ satisfies all P-node synchronizations that do not involve $\mu_f$, as $\Emb'$ does.
  It thus suffices to choose $\tau$ such that $\mu_f$ satisfies its synchronizations, which is only relevant if $\mu_f$ is a P-node.
  Then $\tau$ is determined by the position of $\mu_f f$ among $\varepsilon_1, \dots, \varepsilon_l$.
  If $\mu_f$ is synchronized with a P-node $\nu \neq \mu_f$ via $\omega = (\mu_f, \nu, \lambda, x)$, we choose the rotation of $\mu_f$ that is $x$-consistent with the rotation of $\nu$ under $\lambda$, which agrees with the order of $\varepsilon_1, \dots, \varepsilon_l$ by the block part of $\omega$.
  This rotation also satisfies every other synchronization of $\mu_f$ with a P-node $\nu' \neq \mu_f$, as $\mc X$ contains the transitive synchronization of $\nu$ and $\nu'$ by \Cref{prop:syncProperties}, which does not involve $\mu_f$ and is thus satisfied by $\Emb'$.
  Similarly, for a self-synchronization $(\mu_f, \mu_f, \pi, 1)$, applying \Cref{prop:syncProperties}~(\ref{it:syncClosed}) twice yields the self-synchronization $(\nu, \nu, \lambda \circ \pi \circ \lambda^{-1}, 1)$ of $\nu$, which $\Emb'$ satisfies, and thus the chosen rotation of $\mu_f$ also satisfies $(\mu_f, \mu_f, \pi, 1)$.
  If $\mu_f$ is only involved in a self-synchronization $(\mu_f, \mu_f, \pi, 1)$, then $\pi$ is a reflection that fixes the edge $\mu_f f$ by \Cref{prop:syncProperties} and reverses the order of $\varepsilon_1, \dots, \varepsilon_l$ by its block part.
  We then insert $\mu_f f$ into a gap of this order that is mapped to itself by $\pi$, which exists by \Cref{prop:permutations}, as $\pi$ fixes $\mu_f f$ and thus at most one of $\varepsilon_1, \dots, \varepsilon_l$; see \Cref{fig:removeFreeLeaves}(c).
  If $\mu_f$ is not synchronized, we insert $\mu_f f$ at an arbitrary position.
  Then $\Emb_\tau$ is a solution of $\mathcal I$.

  It remains to show that $\mathcal I'$ is well-formed.
  As the graph, the matched pairs and their bijections, and the annotation remain unchanged, \Cref{inv:singleBlock,inv:pipestructure,inv:terminal,inv:parallelBlocks,inv:toroidal} remain satisfied, and \Cref{inv:partialConstraints} holds as $L(R\vert_{B}) = B$.
  Every remaining P-node synchronization is block-local as before, and every solution of $\mathcal I' - \mc X'$ satisfies its block part, as shown above.
\end{proof}

\subsubsection{MovePartialConstraint}

\begin{figure}
  \centering
  \begin{subfigure}[t]{0.52\textwidth}
    \centering
    \includegraphics[page=1]{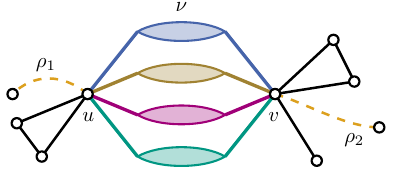}
    \caption{}
  \end{subfigure}
  \hfill
  \begin{subfigure}[t]{0.44\textwidth}
    \centering
    \includegraphics[page=2]{figures/movePartialConstraint}
    \caption{}
  \end{subfigure}
  \caption{\texttt{MovePartialConstraint} for a trivial parallel $\nu$ with poles $u$ and $v$.
    \textbf{(a)}~The four split components of $\mathcal S_\nu$ (colored) and further split components of $u$ and $v$ (black) that do not belong to~$\nu$.
    The pipes $\rho_1$ and $\rho_2$ match $u$ and $v$, respectively.
    \textbf{(b)}~A partial constraint $R$ of $\rho_2$ whose leaves belong to split components of $\mathcal S_\nu$ is moved to $\rho_1$ as $R' = \delta_{vu}(R)$, whose leaves are the edges incident to $u$ in the same split components.
    As the rotations of $u$ and $v$ are reverses of each other on these edges, $R'$ is drawn mirrored, and its C-node has the reverse rotation of the C-node of $R$.}
  \label{fig:movePartialConstraint}
\end{figure}

The operation \texttt{MovePartialConstraint} moves a partial constraint across a trivial parallel to another pipe; see \Cref{fig:movePartialConstraint}.
Let $\nu$ be a trivial parallel with poles $u$ and $v$, and, for $x \in \{u, v\}$, let $E_\nu(x)$ denote the set of edges incident to $x$ in the split components of $\mathcal S_\nu$.
Recall that $\nu$ induces a bijection $\delta_{vu}$ from $E_\nu(v)$ to $E_\nu(u)$.
As the split components of $\mathcal S_\nu$ appear in reverse orders around $u$ and $v$, every planar embedding \Emb of $H$ satisfies $\Emb(u)\vert_{E_\nu(u)} = \overline{\delta_{vu}(\Emb(v)\vert_{E_\nu(v)})}$.
Let $\rho_1 \neq \rho_2$ be the pipes that match $u$ and $v$, respectively.
If necessary, we first change the anchors of $\rho_1$ and $\rho_2$ to $u$ and $v$, respectively, as described in \Cref{sec:csp}, and we replace the annotation of each changed pipe by its image under the bijection of the pipe.
This changes neither the solutions nor the sets $\mc R_x$ and $\mathcal B_x$ for any matched vertex $x$, and thus preserves well-formedness.
Now let $R \in \mc R_{\rho_2}$ with $L(R) \subseteq E_\nu(v)$.
The operation removes $R$ from $\rho_2$ and adds to $\rho_1$ the PC-tree $R' \coloneqq \delta_{vu}(R)$ obtained from $R$ by replacing every leaf $e$ with $\delta_{vu}(e)$.
We identify the inner nodes of $R'$ with those of $R$ and keep all synchronization constraints.
As $\Emb(u)\vert_{E_\nu(u)}$ is the reverse of $\delta_{vu}(\Emb(v)\vert_{E_\nu(v)})$, in every planar embedding of~$H$, every inner node of $R'$ has the reverse rotation of the corresponding node of $R$.
We compensate for this as for a change of the anchor, by replacing the variable of every C-node of $R$ in $\mc C$ by its negation and by toggling the parity of every P-node synchronization between a P-node of $R$ and a P-node of another partial constraint.

\begin{lemma}
  \label{lm:movePartialConstraint}
  Applying \texttt{MovePartialConstraint} to an annotated instance yields an equivalent annotated instance in polynomial time, which is well-formed if the given instance is well-formed.
\end{lemma}
\begin{proof}
  Let $\mathcal I'$ denote the resulting instance, which is computed in polynomial time, and let~$\mc X'$ denote its set of P-node synchronizations.
  As the set of orders represented by a PC-tree is closed under reversal, every planar embedding \Emb of $H$ satisfies $R$ if and only if it satisfies $R'$.
  The rotations of corresponding inner nodes of $R$ and $R'$ are reverses of each other, which is compensated by the adjustment of $\mc C$ and $\mc X$.
  Hence, $\mathcal I$ and $\mathcal I'$ have the same solutions, and so do $\mathcal I - \mc X$ and $\mathcal I' - \mc X'$.

  Now assume that the given instance is well-formed.
  As the graph, the pairs of vertices matched by pipes, and the annotation remain unchanged, \Cref{inv:singleBlock,inv:pipestructure,inv:terminal,inv:parallelBlocks,inv:toroidal} remain satisfied.
  For \Cref{inv:partialConstraints}, consider the block representative $B_R$ of $v$ with $B_R \subseteq L(R) \subseteq E_\nu(v)$.
  As $\nu$ is trivial, we have $|\delta_\nu(B_R)| = |B_R| \geq 2$, and thus, by \Cref{inv:parallelBlocks}, $u$ has a block representative whose edges belong to exactly the split components of $\delta_\nu(B_R)$.
  By \Cref{inv:singleBlock}, its edges belong to a single block of $H$, which is the block that contains $u$ and $v$, and every edge incident to $u$ in this block belongs to a split component of $\mathcal S_\nu$, as every split component of $\{u, v\}$ in a block contains edges incident to both $u$ and $v$.
  As every split component of $\mathcal S_\nu$ contains exactly one edge incident to $u$, this block representative is $\delta_{vu}(B_R) \subseteq L(R')$.
  As $|L(R') \setminus \delta_{vu}(B_R)| = |L(R) \setminus B_R| \leq 1$, the partial constraint $R'$ satisfies \Cref{inv:partialConstraints}.
  Finally, if $R'$ has a leaf that is not contained in its block representative, then it is the image of the corresponding leaf of $R$ and adjacent to the same inner node.
  Thus, every synchronization remains block-local.
  As $\mathcal I - \mc X$ and $\mathcal I' - \mc X'$ have the same solutions with the same rotations of corresponding nodes up to the adjustment above, \Cref{inv:sync} remains satisfied.
\end{proof}

\subsection{SimplifyMatching}
\label{sec:simplifyMatching}

\begin{figure}
  \centering
  \begin{subfigure}[b]{0.32\textwidth}
    \centering
    \includegraphics{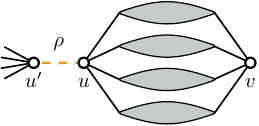}
    \caption{}
  \end{subfigure}
  \hfill
  \begin{subfigure}[b]{0.23\textwidth}
    \centering
    \includegraphics{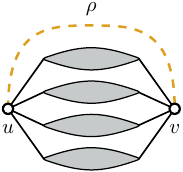}
    \caption{}
  \end{subfigure}
  \hfill
  \begin{subfigure}[b]{0.41\textwidth}
    \centering
    \includegraphics{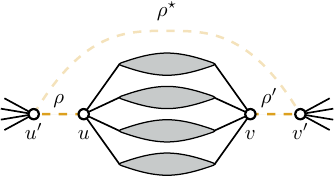}
    \caption{}
  \end{subfigure}
  \caption{The three cases of \texttt{SimplifyMatching} for a block-vertex $u$ with a trivial embedding tree that is matched by the pipe $\rho$.
    The shaded regions are the split components of the parallel~$\nu$ with poles $u$ and $v$.
    \textbf{(a)}~The terminal case, where $v$ is unmatched, which does not occur by \Cref{inv:terminal}.
    \textbf{(b)}~The toroidal case, where $\rho$ matches $u$ and $v$.
    \textbf{(c)}~The transitive case, where $v$ is matched by a pipe $\rho' \neq \rho$.
    The pipes $\rho$ and $\rho'$ are replaced with the pipe $\rho^\star$ that matches $u'$ and $v'$.}
  \label{fig:simplifyMatching}
\end{figure}

The operation \texttt{SimplifyMatching} resolves a pipe one of whose endpoints has a rotation that is not restricted by the planarity of $H$, i.e., the restrictions of the pipe are not passed on to the remaining graph.
Let $u$ be a matched block-vertex of $H$ with a trivial embedding tree, let $\rho$ be the pipe that matches $u$, let $\nu$ be the unique parallel that has $u$ as one of its poles, and let $v$ be the other pole.
As in \SyncPlan, the operation can be applied if $v$ is unmatched, or if $v$ is also a block-vertex with a trivial embedding tree.
We distinguish three cases; see \Cref{fig:simplifyMatching}.
In the \emph{terminal} case, $v$ is unmatched.
In the \emph{toroidal} case, $\rho$ matches $u$ and $v$.
In the \emph{transitive} case, $v$ is matched by a pipe $\rho' \neq \rho$.

The terminal case does not occur, as $u$ is matched, and thus $v$ is also matched by \Cref{inv:terminal}.
In the other two cases, $v$ is a block-vertex with a trivial embedding tree.
Then~$\nu$ is trivial and induces a bijection $\delta_{uv}$ from $E(u)$ to $E(v)$.
As the rotations of $u$ and $v$ are determined by the order of the split components of $\mathcal S_\nu$, which can be reordered arbitrarily, we obtain the following.

\begin{observation}
  \label{obs:freeRotation}
  In the toroidal and the transitive case, every planar embedding \Emb of $H$ satisfies $\Emb(v) = \overline{\delta_{uv}(\Emb(u))}$.
  Conversely, for every planar embedding \Emb of $H$ and every cyclic order $\sigma$ of $E(u)$, there is a planar embedding $\Emb'$ of $H$ with $\Emb'(u) = \sigma$ and $\Emb'(v) = \overline{\delta_{uv}(\sigma)}$ that coincides with \Emb on all other vertices.
\end{observation}

\subsubsection{Toroidal Case}
As $u$ and $v$ play symmetric roles, we assume without loss of generality that $u$ is the anchor of $\rho = (u, v, \varphi_{uv}, \mc R_\rho)$.
Let $\pi \coloneqq \delta_{vu} \circ \varphi_{uv}$, which is a permutation of $E(u)$.
As $\Emb(v) = \overline{\delta_{uv}(\Emb(u))}$, a planar embedding \Emb of $H$ satisfies $\varphi_{uv}(\Emb(u)) = \overline{\Emb(v)}$ if and only if $\pi(\Emb(u)) = \Emb(u)$.
A cyclic order $\sigma$ of $E(u)$ with $\pi(\sigma) = \sigma$ exists if and only if all cycles of $\pi$ have the same length $z$ by \Cref{prop:permutations}.
If this is not the case, we report a no-instance.
If $\mc R_\rho = \emptyset$, we simply remove~$\rho$ as in \SyncPlan.
Otherwise, the following lemma restricts the cases that remain.

\begin{lemma}
  \label{lm:necessaryToroidal}
  In the toroidal case, assume that $\mc R_\rho \neq \emptyset$ and that all cycles of $\pi$ have the same length $z$.
  Then $\mathcal B_u = \{B\}$ for a block representative $B$ with $\pi(B) = B$.
  Moreover, $z \leq 2$, and $z = 1$ if $|B| \geq 3$.
\end{lemma}
\begin{proof}
  We first show that $u$ satisfies the single-block property.
  As $u$ and $v$ are block-vertices,~$\rho$ satisfies the first or the second case of \Cref{inv:pipestructure}.
  If $\rho$ satisfies the first case, we are immediately done.
  Otherwise, $u$ or $v$ satisfies the single parallel-block property and thus, as it has a trivial embedding tree, the single-block property by \Cref{obs:blockPropertyTrivialEmbedding}.
  By \Cref{obs:singleBlockPipes}, $u$ thus satisfies the single-block property.

  Because $u$ satisfies the single-block property and $\mc R_\rho \neq \emptyset$, \Cref{inv:partialConstraints} yields $\mathcal B_u = \{B\}$ for a block representative $B$.
  As $\nu$ is trivial, we have $|\delta_\nu(B)| = |B| \geq 2$, and thus \Cref{inv:parallelBlocks} yields a block representative of $v$ whose edges belong to exactly the split components of~$\delta_\nu(B)$.
  As every split component of $\mathcal S_\nu$ contains exactly one edge incident to $v$, this block representative is $\delta_{uv}(B)$, and, as $\mathcal B_v = \{\varphi_{uv}(B)\}$ by definition, we obtain $\delta_{uv}(B) = \varphi_{uv}(B)$.
  Hence, $\pi(B) = \delta_{vu}(\varphi_{uv}(B)) = B$.

  If $|B| = 2$, then $B$ is the union of one or two cycles of $\pi$, as $\pi(B) = B$, and thus $z \leq 2$.
  Now assume that $|B| \geq 3$, and consider the circular $\rho$-rope $\mathcal T = u, v$ of length~1.
  As all edges incident to $u$ or $v$ belong to split components of the trivial parallel $\nu$, every split component of $\{u, v\}$ contains exactly one edge incident to $u$ and one edge incident to $v$.
  Every split component thus forms a strand of its own, which yields $|\Sigma_B(\mathcal T)| = |B| \geq 3$.
  By \Cref{inv:toroidal}, there exists an edge $e \in E(v)$ such that $e$ and $e' \coloneqq \varphi_{vu}(e)$ belong to the same split component of $\{u, v\}$, i.e., $\delta_{vu}(e) = e'$.
  Hence, we have $\pi(e') = \delta_{vu}(\varphi_{uv}(e')) = \delta_{vu}(e) = e'$, i.e., $e'$ is a fixpoint of $\pi$, and thus $z = 1$.
\end{proof}

By \Cref{lm:necessaryToroidal}, it remains to consider the cases $z = 1$ and $z = 2$, where $|B| = 2$ in the latter case.

\subparagraph{Case $z = 1$.}
Then $\pi$ is the identity, i.e., $\varphi_{uv} = \delta_{uv}$, and thus every planar embedding of $H$ satisfies the bijection of $\rho$.
Intuitively, $\rho$ thus only matters because of its partial constraints and their synchronization constraints.
By \Cref{obs:freeRotation}, every set $\{e\}$ with $e \in E(u) \setminus B$ is free up to $\rho$, where the first property of \Cref{def:free} holds trivially.
We apply \texttt{RemoveFreeLeaves} with $F = \{e\}$ for every edge $e \in E(u) \setminus B$, followed by \texttt{UnifyPartialConstraints}.
Afterwards, $\rho$ has at most one partial constraint $R$, which satisfies $L(R) = B$, and thus none of its P-nodes is synchronized by \Cref{inv:sync}.
Finally, we remove $R$ and $\rho$.

\subparagraph{Case $z = 2$.}
\begin{figure}
  \centering
  \includegraphics{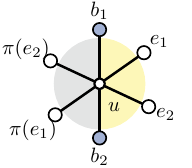}
  \caption{The rotation $\sigma$ of $u$ in the case $z = 2$ of the toroidal case, where $B = \{b_1, b_2\}$.
    The permutation $\pi$ maps every edge to the edge opposite to it, and thus $e$ and $\pi(e)$ lie in distinct gaps of $\sigma\vert_{B}$ (shaded) for every edge $e \notin B$.
    Choosing one edge of each pair $\{e, \pi(e)\}$ for the yellow gap determines which edges lie in which gap.}
  \label{fig:toroidalTwo}
\end{figure}
Let $B = \{b_1, b_2\}$.
As $z = 2$, all cycles of $\pi$ have length~2, i.e., $\pi^2$ is the identity and $\pi$ has no fixpoint.
In particular, we have $\pi(b_1) = b_2$, as $\pi(B) = B$.
Let $\sigma$ be a cyclic order of $E(u)$ with $\pi(\sigma) = \sigma$; see \Cref{fig:toroidalTwo}.
As $\pi$ preserves $\sigma$, it maps every edge to the edge that lies a fixed number $k$ of positions later in $\sigma$, and thus $k = \deg(u)/2$.
Hence, for every edge $e \in E(u) \setminus B$, the edges $e$ and $\pi(e)$ lie in distinct gaps between $b_1$ and $b_2$ in $\sigma$.
Conversely, for every choice of one edge of each pair $\{e, \pi(e)\} \subseteq E(u) \setminus B$, there is such a cyclic order $\sigma$ in which the chosen edges lie in the gap from $b_1$ to $b_2$, as we can place them there in an arbitrary order and their images under $\pi$ in the same order into the gap from $b_2$ to $b_1$.

By \Cref{inv:partialConstraints,prop:PCProperties}, every partial constraint $R \in \mc R_\rho$ satisfies $L(R) = B \cup \{\ell_R\} = \{b_1, b_2, \ell_R\}$ for an edge $\ell_R \notin B$ and consists of a single C-node $\alpha_R$, whose flip is determined by the gap between $b_1$ and $b_2$ that contains $\ell_R$.
Consider two partial constraints $R, R' \in \mc R_\rho$ with $\ell_{R'} \in \{\ell_R, \pi(\ell_R)\}$.
Then $\ell_{R'}$ lies in the same gap as $\ell_R$ if $\ell_{R'} = \ell_R$ and in the other gap otherwise, and thus it is fixed whether $\alpha_R$ and $\alpha_{R'}$ are flipped equally.
We add the corresponding equation or inequation between $\alpha_R$ and $\alpha_{R'}$ to $\mc C$.
Finally, we remove all partial constraints of $\rho$ and $\rho$ itself.

\begin{lemma}
  \label{lm:toroidal}
  Applying the toroidal case of \texttt{SimplifyMatching} to a well-formed annotated instance yields an equivalent well-formed annotated instance in polynomial time.
\end{lemma}
\begin{proof}
  By \Cref{lm:unify,lm:removeFreeLeaves}, the auxiliary operations in the case $z = 1$ preserve equivalence and well-formedness.
  It thus suffices to consider the final step, in which we possibly add constraints to $\mc C$ and then remove the remaining partial constraints of $\rho$ and $\rho$ itself.
  Let $\mathcal I'$ denote the resulting instance, which is clearly computed in polynomial time.
  Recall that we implicitly eliminate the variables of the removed C-nodes from $\mc C$.
  Every solution of $\mathcal I$ satisfies the added equations and inequations by the above discussion, and is thus a solution of $\mathcal I'$.

  Conversely, let $\Emb'$ be a solution of $\mathcal I'$.
  As described in \Cref{sec:constraintDefs}, we can extend the flips induced by $\Emb'$ to the removed C-nodes such that the binary constraint system of $\mathcal I$ and the added constraints are satisfied.
  We choose a cyclic order $\sigma$ of $E(u)$ with $\pi(\sigma) = \sigma$ that satisfies the removed partial constraints with these flips.
  If $\mc R_\rho = \emptyset$, any such $\sigma$ suffices.
  Otherwise, we have $z \in \{1, 2\}$ by \Cref{lm:necessaryToroidal}.
  
  If $z = 1$, then $\pi$ is the identity.
  Recall that the remaining partial constraint $R$ of $\rho$ (if it exists) has no synchronized P-nodes.
  We choose $\sigma$ such that it satisfies $R$ with the given flips for its C-nodes, which is possible as these flips can be chosen independently.
  
  If $z = 2$, the added constraints ensure that the flips of all C-nodes $\alpha_R$ with $\ell_R \in \{e, \pi(e)\}$ consistently prescribe the gap between $b_1$ and $b_2$ that contains $e$, for every edge $e \in E(u) \setminus B$, and such a $\sigma$ exists by the discussion of the case $z = 2$ above.

  In all cases, by \Cref{obs:freeRotation}, there is a planar embedding \Emb with $\Emb(u) = \sigma$ that coincides with $\Emb'$ on all vertices except $u$ and $v$.
  Then \Emb satisfies $\rho$ as $\pi(\sigma) = \sigma$, and it satisfies the removed partial constraints by the choice of $\sigma$.
  As none of their P-nodes is synchronized, all other constraints, including the P-node synchronizations, are satisfied as in~$\Emb'$, and thus \Emb is a solution of $\mathcal I$.

  It remains to show that $\mathcal I'$ is well-formed.
  The graph and all other pipes, partial constraints, and annotations remain unchanged, and $u$ and $v$ become unmatched.
  Hence, \Cref{inv:singleBlock,inv:partialConstraints,inv:pipestructure} remain satisfied.
  As $\nu$ is the only parallel with pole $u$ or $v$ and both of its poles are unmatched in $\mathcal I'$, \Cref{inv:terminal,inv:parallelBlocks} remain satisfied.
  Every circular rope of $\mathcal I'$ is a circular rope of $\mathcal I$ with the same strands, which yields \Cref{inv:toroidal}.
  Finally, every P-node synchronization of $\mathcal I'$ is block-local as in $\mathcal I$.
  The above argument applied to $\mathcal I - \mc X$ and $\mathcal I' - \mc X$ shows that every solution of $\mathcal I' - \mc X$ can be turned into a solution of $\mathcal I - \mc X$ by only changing the rotations of $u$ and $v$.
  As this does not change the rotations of synchronized P-nodes, \Cref{inv:sync} remains satisfied.
\end{proof}

\subsubsection{Transitive Case}

Let $u'$ and $v'$ denote the other endpoints of $\rho$ and $\rho'$, respectively.
As every vertex is matched by at most one pipe, the vertices $u$, $v$, $u'$, and $v'$ are pairwise distinct.
We first apply \texttt{MovePartialConstraint} to every partial constraint of $\rho'$, which moves it across $\nu$ to $\rho$.
Afterwards, we change the anchor of $\rho$ to $u'$ as in \texttt{MovePartialConstraint}, which preserves the solutions and well-formedness.
Hence, we may assume that $\rho = (u', u, \varphi_{u'u}, \mc R_\rho)$ and $\mc R_{\rho'} = \emptyset$.
Following Bläsius et al.~\cite{Blaesius23}, we replace $\rho$ and $\rho'$ with the pipe $\rho^\star \coloneqq (u', v', \varphi^\star, \mc R_\rho)$, where $\varphi^\star \coloneqq \varphi_{vv'} \circ \delta_{uv} \circ \varphi_{u'u}$, and we let $\mathcal B(\rho^\star) \coloneqq \mathcal B(\rho)$.

\begin{lemma}
  \label{lm:transitive}
  Applying the transitive case of \texttt{SimplifyMatching} to a well-formed annotated instance yields an equivalent well-formed annotated instance in polynomial time.
\end{lemma}
\begin{proof}
  By \Cref{lm:movePartialConstraint} and the above, we may assume that $\rho = (u', u, \varphi_{u'u}, \mc R_\rho)$ and $\mc R_{\rho'} = \emptyset$.
  Let $\mathcal I'$ denote the resulting instance.
  Let \Emb be a solution of $\mathcal I$.
  By $\rho$, $\nu$, and $\rho'$, we have $\Emb(u) = \overline{\varphi_{u'u}(\Emb(u'))}$, $\Emb(v) = \overline{\delta_{uv}(\Emb(u))}$, and $\Emb(v') = \overline{\varphi_{vv'}(\Emb(v))}$, respectively, and thus $\Emb(v') = \overline{\varphi^\star(\Emb(u'))}$.
  As the partial constraints of $\rho^\star$ are those of $\rho$ at the same anchor, \Emb satisfies $\rho^\star$ and is thus a solution of $\mathcal I'$.

  Conversely, let $\Emb'$ be a solution of $\mathcal I'$.
  By \Cref{obs:freeRotation}, there is a planar embedding \Emb with $\Emb(u) = \overline{\varphi_{u'u}(\Emb'(u'))}$ and $\Emb(v) = \overline{\delta_{uv}(\Emb(u))} = \delta_{uv}(\varphi_{u'u}(\Emb'(u')))$ that coincides with $\Emb'$ on all other vertices.
  Then \Emb satisfies $\rho$, and, as $\varphi_{vv'}(\Emb(v)) = \varphi^\star(\Emb'(u')) = \overline{\Emb'(v')}$, it also satisfies $\rho'$.
  As the rotations of $u'$ and $v'$ remain unchanged, \Emb is a solution of $\mathcal I$.

  It remains to show that $\mathcal I'$ is well-formed.
  By definition, we have $\mathcal B_u = \varphi_{u'u}(\mathcal B_{u'})$ and $\mathcal B_{v'} = \varphi_{vv'}(\mathcal B_v)$.
  As in the proof of \Cref{lm:necessaryToroidal}, \Cref{inv:parallelBlocks} and the triviality of $\nu$ yield $\mathcal B_v = \delta_{uv}(\mathcal B_u)$.
  Hence, $\varphi^\star(\mathcal B(\rho^\star)) = \mathcal B_{v'}$, i.e., every matched vertex of $\mathcal I'$ has the same block representatives as in $\mathcal I$.
  As the graph remains unchanged and the partial constraints of $v'$ are the images of those of $u'$ under $\varphi^\star$, \Cref{inv:singleBlock,inv:partialConstraints} remain satisfied.

  For \Cref{inv:pipestructure}, it suffices to consider $\rho^\star$.
  If $u'$ or $v'$ is a block-vertex that satisfies the single parallel-block property, the second case applies to $\rho^\star$.
  Otherwise, \Cref{inv:pipestructure} for $\rho$ implies that $u$ satisfies the single-block property, possibly by \Cref{obs:blockPropertyTrivialEmbedding}.
  Then $|\mathcal B_{u'}| = |\mathcal B_u| \leq 1$ and $|\mathcal B_{v'}| = |\mathcal B_v| = |\mathcal B_u| \leq 1$, and thus the first case applies to $\rho^\star$.

  As in the proof of \Cref{lm:toroidal}, $\nu$ is the only parallel with pole~$u$ or $v$, and both of its poles are unmatched in $\mathcal I'$, which yields \Cref{inv:terminal,inv:parallelBlocks}.
  For \Cref{inv:sync}, every P-node synchronization remains block-local, and using \Cref{obs:freeRotation} as above shows that every solution of $\mathcal I' - \mc X$ can be turned into a solution of $\mathcal I - \mc X$ by only changing the rotations of~$u$ and $v$, which does not affect the rotations of synchronized P-nodes.

  Finally, consider a circular rope $\mathcal T'$ of $\mathcal I'$ with thickness at least~3.
  We obtain a circular rope $\mathcal T$ of $\mathcal I$ by inserting the pair $u, v$ or $v, u$ between every two consecutive vertices of $\mathcal T'$ that are matched by $\rho^\star$, and by appending it to $\mathcal T'$ if the circular rope is closed by $\rho^\star$.
  Every split component of $\{u, v\}$ contains exactly one edge $e$ incident to $u$ and the edge $\delta_{uv}(e)$ incident to $v$.
  Hence, it relates only the split component at $u'$ that contains $\varphi_{u'u}^{-1}(e)$ and the split component at $v'$ that contains $\varphi_{vv'}(\delta_{uv}(e))$, which are exactly the split components related via $\rho^\star$ in $\mathcal T'$.
  Therefore, the strands of $\mathcal T$ correspond bijectively to those of $\mathcal T'$, where corresponding strands contain the same split components of the pairs of $\mathcal T'$, and $\mathcal T$ and $\mathcal T'$ start with the same vertex.
  If $\mathcal T'$ is closed by $\rho^\star$, consider an edge $f$ incident to its first vertex, and let $e'$ and $e$ denote the edges incident to the last vertices of $\mathcal T'$ and $\mathcal T$, respectively, that the closing pipes map to $f$.
  By the same argument, the split components that contain $e'$ and~$e$ belong to corresponding strands.
  Hence, \Cref{inv:toroidal} for $\mathcal T$ in $\mathcal I$ implies \Cref{inv:toroidal} for~$\mathcal T'$ in $\mathcal I'$.
\end{proof}

\subsection{EncapsulateAndJoin}
\label{sec:encapsulateAndJoin}

The operation \texttt{EncapsulateAndJoin} of \SyncPlan resolves a pipe that matches two cutvertices $u$ and $v$.
Before we can apply it, we have to confine the partial constraints of this pipe, i.e., the leaves of every partial constraint have to belong to a single split component of $u$ or of $v$.
This allows us to move the partial constraints to the new pipes that the operation creates.

Throughout this subsection, let $\rho = (u, v, \varphi_{uv}, \mc R_\rho) \in \mc P$ be a pipe such that $u$ and $v$ are cutvertices.
As $u$ and $v$ play symmetric roles, we assume that $u$ is the anchor of $\rho$.
As $u$ and~$v$ are cutvertices, \Cref{inv:pipestructure} yields that either $u$ and $v$ satisfy the single-block property, or they satisfy the single parallel-block property and $\equiv_\rho$ has a single equivalence class.
For a block representative $B \in \mathcal B_u$ and an edge $e \in E(u)$, we write $e \equiv^u_\rho B$ if $e \equiv^u_\rho b$ for an edge~$b \in B$, which then holds for all $b \in B$ by \Cref{inv:singleBlock}.
We analogously write $e \equiv^v_\rho B$, using that $\varphi_{uv}(B) \in \mathcal B_v$ also satisfies \Cref{inv:singleBlock}, and $e \equiv_\rho B$, as all edges of $B$ are equivalent under $\equiv^u_\rho$.

\subsubsection{Confining Partial Constraints}
\label{sec:confine}

We call a partial constraint $R \in \mc R_\rho$ \emph{confined} if $L(R)$ is contained in a single split component of $u$ or $\varphi_{uv}(L(R))$ is contained in a single split component of $v$.
By \Cref{inv:partialConstraints}, we have $L(R) = B_R$ or $L(R) = B_R \cup \{\ell_R\}$ for an edge $\ell_R \notin B_R$.
Hence, by \Cref{inv:singleBlock}, $R$ is confined if and only if $L(R) = B_R$, $\ell_R \equiv^u_\rho B_R$, or $\ell_R \equiv^v_\rho B_R$.

\begin{figure}
  \centering
  \includegraphics{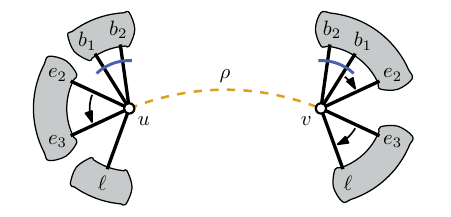}
  \caption{A pipe $\rho$ that matches two cutvertices $u$ and $v$, where corresponding edges have the same label.
    The block representative $B = \{b_1, b_2\}$ is blue.
    The edge $\ell$ satisfies $\ell \equiv_\rho B$, but neither $\ell \equiv^u_\rho B$ nor $\ell \equiv^v_\rho B$.
    The shortest switch-sequence $(b_1, e_2, e_3, \ell)$ from $B$ to $\ell$ (arrows) alternates between edges in a common split component of $v$, of $u$, and of $v$, and yields $\ell' = e_2$ in \Cref{lm:pcreplace}.}
  \label{fig:switchSequence}
\end{figure}

A \emph{switch-sequence} is a sequence $(e_1, \dots, e_k)$ of edges of $E(u)$ such that $e_i \equiv^u_\rho e_{i+1}$ or $e_i \equiv^v_\rho e_{i+1}$ for every $i \in [k-1]$; see \Cref{fig:switchSequence}.
Observe that two edges are equivalent under~$\equiv_\rho$ if and only if they are connected by a switch-sequence.
For a block representative $B \in \mathcal B_u$, a switch-sequence \emph{avoids} $B$ if none of its edges $e$ satisfies $e \equiv^u_\rho B$ or $e \equiv^v_\rho B$.
The following proposition captures how planarity restricts the edges of a switch-sequence.

\begin{proposition}
  \label{prop:avoidingSwitchSequence}
  Let $B \in \mathcal B_u$ and let $(e_1, \dots, e_k)$ be a switch-sequence that avoids $B$.
  Then $\{e_1, \dots, e_k\}$ is consecutive with respect to $B$ in $\Emb(u)$ for every planar embedding \Emb of $H$ with $\varphi_{uv}(\Emb(u)) = \overline{\Emb(v)}$.
\end{proposition}
\begin{proof}
  It suffices to show that $\{e_i, e_{i+1}\}$ is consecutive with respect to $B$ for $i \in [k-1]$.
  If $e_i \equiv^u_\rho e_{i+1}$, then $e_i$ and $e_{i+1}$ belong to a split component $S$ of $u$.
  By \Cref{inv:singleBlock}, the edges of $B$ belong to a single split component of $u$, which is distinct from $S$, as the switch-sequence avoids $B$.
  As the edges of two distinct split components of $u$ do not alternate in $\Emb(u)$, $\{e_i, e_{i+1}\}$ is consecutive with respect to $B$.
  If $e_i \equiv^v_\rho e_{i+1}$, the same argument shows that $\{\varphi_{uv}(e_i), \varphi_{uv}(e_{i+1})\}$ is consecutive with respect to $\varphi_{uv}(B)$ in $\Emb(v)$, and thus $\{e_i, e_{i+1}\}$ is consecutive with respect to $B$ in $\Emb(u)$.
\end{proof}

We confine all partial constraints of $\rho$ in two steps.
In the first step, we get rid of every leaf~$\ell_R$ that does not even satisfy $\ell_R \equiv_\rho B_R$.
This can only happen if $u$ satisfies the single-block property, as $\equiv_\rho$ otherwise has a single equivalence class by \Cref{inv:pipestructure}.
Then $B \coloneqq B_R$ is the only block representative of $u$, and $\ell_R$ belongs to an equivalence class of $\equiv_\rho$ that is disjoint from $B$.
Intuitively, such a class consists of entire split components of $u$ and of $v$, which can be moved simultaneously into any gap between the remaining edges.
The following lemma formalizes this by showing that such a class is free up to $\rho$ (see \Cref{def:free}).

\begin{lemma}
  \label{lm:freeClasses}
  Let $\mathcal B_u = \{B\}$, and let $F$ be an equivalence class of $\equiv_\rho$ that is disjoint from~$B$.
  Then $F$ is free up to $\rho$.
\end{lemma}
\begin{proof}
  Let \Emb be a planar embedding of $H$ with $\varphi_{uv}(\Emb(u)) = \overline{\Emb(v)}$.
  Any two edges of $F$ are connected by a switch-sequence in $F$, which avoids $B$, and thus $F$ is consecutive with respect to $B$ in $\Emb(u)$ by \Cref{prop:avoidingSwitchSequence}.
  For the second property, let $g$ be a gap of $\Emb(u)\vert_{E(u) \setminus F}$.
  Let~$\sigma$ be the cyclic order of $E(u)$ obtained from $\Emb(u)\vert_{E(u) \setminus F}$ by inserting $\Emb(u)\vert_{F}$ as a consecutive block into $g$.
  Let $\Emb'$ be obtained from \Emb by setting $\Emb'(u) = \sigma$ and $\Emb'(v) = \overline{\varphi_{uv}(\sigma)}$.
  By the definition of $\equiv_\rho$, $F$ is the set of edges incident to $u$ of a union of split components of $u$, and~$\varphi_{uv}(F)$ is the set of edges incident to $v$ of a union of split components of $v$.
  Changing the rotation of $u$ from $\Emb(u)$ to $\sigma$ only moves these split components of $u$ as a whole into another gap between the remaining split components of $u$, which preserves planarity, and the same holds for $v$.
  Therefore, $\Emb'$ has the required properties.
\end{proof}

In the first step, if $\mathcal B_u = \{B\}$, we thus apply \texttt{RemoveFreeLeaves} to every equivalence class~$F$ of $\equiv_\rho$ that is disjoint from $B$ and contains a leaf of a partial constraint of $\rho$.
Afterwards, every leaf $\ell_R$ satisfies $\ell_R \equiv_\rho B_R$, as either $\equiv_\rho$ has a single equivalence class, or $B_R$ is the only block representative of $u$ and no class without a block representative contains a leaf.
In the second step, we replace every leaf $\ell_R$ of a partial constraint $R$ that is not confined by an edge $\ell'$ with $\ell' \equiv^u_\rho B_R$ or $\ell' \equiv^v_\rho B_R$, which is possible by the following lemma.

\begin{lemma}
  \label{lm:pcreplace}
  Let $B \in \mathcal B_u$ and let $\ell \in E(u) \setminus B$ with $\ell \equiv_\rho B$, but $\ell \not\equiv^u_\rho B$ and $\ell \not\equiv^v_\rho B$.
  In polynomial time, we can find an edge $\ell' \in E(u) \setminus (B \cup \{\ell\})$ such that
  \begin{enumerate}
    \item\label{it:replace1} $\ell' \equiv^u_\rho B$ or $\ell' \equiv^v_\rho B$, and
    \item\label{it:replace2} $\{\ell, \ell'\}$ is consecutive with respect to $B$ in $\Emb(u)$ for every planar embedding \Emb of $H$ with $\varphi_{uv}(\Emb(u)) = \overline{\Emb(v)}$.
  \end{enumerate}
\end{lemma}
\begin{proof}
  Using breadth-first search, we compute a shortest switch-sequence $(e_1, \dots, e_k)$ with $e_1 \in B$ and $e_k = \ell$.
  By minimality, $e_2 \notin B$, and no edge $e_j$ with $j \geq 3$ satisfies $e_j \equiv^u_\rho B$ or $e_j \equiv^v_\rho B$, as $(e_1, e_j, \dots, e_k)$ would otherwise be a shorter switch-sequence.
  In particular,~$k \geq 3$, and $(e_3, \dots, e_k)$ avoids $B$.
  We set $\ell' \coloneqq e_2$, which satisfies \Cref{it:replace1} as $e_1 \in B$.

  For \Cref{it:replace2}, let \Emb be a planar embedding as in the statement.
  By \Cref{prop:avoidingSwitchSequence}, $\{e_3, \dots, e_k\}$ is consecutive with respect to $B$ in $\Emb(u)$, and it thus suffices to show that $\{e_2, e_3\}$ is consecutive with respect to $B$.
  Without loss of generality, we assume that $e_2 \equiv^u_\rho e_3$, as the other case is symmetric.
  As $(e_3, \dots, e_k)$ avoids $B$, we have $e_3 \not\equiv^u_\rho B$, and thus $e_2$ and $e_3$ belong to a split component of $u$ that does not contain the edges of $B$.
  This implies that $\{e_2, e_3\}$ is consecutive with respect to $B$ in $\Emb(u)$.
\end{proof}

For every partial constraint $R$ that is not confined, we can thus apply \texttt{ReplaceLeaf} to replace $\ell_R$ with the edge $\ell'$ given by \Cref{lm:pcreplace}, after which $R$ is confined.
By \Cref{lm:replaceLeaf,lm:removeFreeLeaves}, we obtain an equivalent well-formed annotated instance in polynomial time, in which every partial constraint of $\rho$ is confined.

\subsubsection{Encapsulating and Joining}

\begin{figure}[t]
  \centering
  \begin{subfigure}[b]{0.44\textwidth}
    \centering
    \includegraphics[page=1]{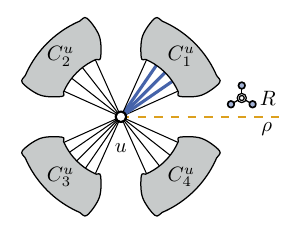}
    \caption{}
  \end{subfigure}
  \hfill
  \begin{subfigure}[b]{0.52\textwidth}
    \centering
    \includegraphics[page=2]{figures/encapsulateAndJoin}
    \caption{}
  \end{subfigure}

  \begin{subfigure}[b]{0.48\textwidth}
    \centering
    \includegraphics[page=3]{figures/encapsulateAndJoin}
    \caption{}
  \end{subfigure}
  \hfill
  \begin{subfigure}[b]{0.48\textwidth}
    \centering
    \includegraphics[page=4]{figures/encapsulateAndJoin}
    \caption{}
  \end{subfigure}
  \caption{\texttt{EncapsulateAndJoin} for a pipe $\rho$ that matches two cutvertices $u$ and $v$.
    \textbf{(a)}~The cutvertex $u$ with its four split components, where the gray regions are the components $C^u_1, \dots, C^u_4$ of $C_u - u$, and a confined partial constraint $R$ of $\rho$, whose leaves are the blue edges that lead to $C^u_1$.
    \textbf{(b)}~After encapsulating $u$, every component $C^u_i$ is attached to a new vertex $u_i$, which is matched by a new pipe to the ray $u'_i$ of the star at $u$.
    The partial constraint $R$ has been moved as $R'$ to the pipe that matches $u_1$ and $u'_1$.
    \textbf{(c)}~Two encapsulated stars at $u$ and~$v$ in a smaller example with three split components each, after all partial constraints of $\rho$ have been moved.
    The pipes at the rays lead to the split components of $u$ and of $v$, as in~(b).
    \textbf{(d)}~Joining the two stars yields the bipartite graph~$J$ between the rays of $u$ (blue) and of $v$ (purple).}
  \label{fig:encapsulateAndJoin}
\end{figure}

Now that every partial constraint of $\rho$ is confined, we apply \texttt{EncapsulateAndJoin} in three steps; see \Cref{fig:encapsulateAndJoin}.
As in \SyncPlan, we first encapsulate $u$ and $v$, which turns them into the centers of stars that are connected to their former split components via new pipes.
Then, we move every partial constraint of $\rho$ to one of these new pipes.
Finally, we join the two stars.

We first encapsulate $u$.
Let $E^u_1, \dots, E^u_{l_u}$ denote the partition of $E(u)$ into the split components of $u$, i.e., $E^u_i$ consists of the edges incident to $u$ in the $i$-th split component.
Moreover, let $C_u$ denote the connected component of $H$ that contains $u$, and, for $i \in [l_u]$, let $C^u_i$ denote the connected component of $C_u - u$ that contains the endpoints of the edges of $E^u_i$.
For every $i \in [l_u]$, we add two new vertices $u_i$ and $u'_i$, and we replace every edge $e \in E^u_i$ with endpoints $u$ and $w$ by an edge between $u$ and $u'_i$, which we again call $e$, and an edge $\hat e$ between $u_i$ and $w$.
Afterwards, $u_i$ is attached to $C^u_i$ in place of $u$, and $u$ is the center of a star with the \emph{rays} $u'_1, \dots, u'_{l_u}$, where $u$ and $u'_i$ are connected by the edges of $E^u_i$.
This corresponds to splitting $C_u$ along the cut $(V(C^u_i), V(C_u) \setminus V(C^u_i))$ as defined by Bläsius et al.~\cite{Blaesius23}.
We add the pipe $\rho^u_i \coloneqq (u_i, u'_i, \varphi^u_i, \emptyset)$ with anchor $u_i$, where $\varphi^u_i(\hat e) \coloneqq e$, and we let $\mathcal B(\rho^u_i) \coloneqq \{\hat B \mid B \in \mathcal B_u, B \subseteq E^u_i\}$, where $\hat B \coloneqq \{\hat e \mid e \in B\}$.
Note that encapsulating $u$ does not change the partition of $E(v)$ into split components.
We thus encapsulate $v$ in the same way, which yields the partition $E^v_1, \dots, E^v_{l_v}$ of $E(v)$ into the split components of $v$, the components $C^v_j$, the vertices $v_j$ and $v'_j$, and the pipes $\rho^v_j$ for $j \in [l_v]$.
In the following, we use $x \in \{u, v\}$ to refer to either of the two encapsulated vertices.

Next, consider a partial constraint $R \in \mc R_\rho$.
As $R$ is confined, we have $L(R) \subseteq E^x_i$ for $x = u$ and some $i \in [l_u]$, or $\varphi_{uv}(L(R)) \subseteq E^x_i$ for $x = v$ and some $i \in [l_v]$.
As $|E^x_i| \geq |L(R)| \geq 3$, the edges between $x$ and $x'_i$ form a trivial parallel $\nu$ with the poles $x$ and $x'_i$ and $E_\nu(x) = E^x_i$.
We apply \texttt{MovePartialConstraint} to move $R$ across $\nu$ from $\rho$ to $\rho^x_i$.

Finally, $\rho$ has no partial constraints, and we join the stars as in \SyncPlan.
That is, we remove $\rho$, $u$, and $v$, and, for every edge $e \in E(u)$, we connect the rays incident to $e$ and to $\varphi_{uv}(e)$ by an edge, which we identify with both $e$ and $\varphi_{uv}(e)$.
The rays thus induce a bipartite graph $J$, in which the edges incident to a ray $x'_i$ are exactly $E^x_i$.
If $J$ is not planar, we report a no-instance.
Let $(\mathcal I', \mathcal B')$ denote the resulting annotated instance and let $H'$ denote its graph.

\begin{lemma}
  \label{lm:encapsulateAndJoin}
  Applying \texttt{EncapsulateAndJoin} to a pipe that matches two cutvertices in a well-formed annotated instance yields an equivalent well-formed annotated instance in polynomial time.
\end{lemma}
\begin{proof}
  By \Cref{sec:confine}, we may assume that every partial constraint of $\rho$ is confined.
  Clearly, all steps take polynomial time.
  Let $\mathcal I^\star$ denote the instance after encapsulating $u$ and $v$, and let $\mathcal I^{\star\star}$ denote the instance after moving the partial constraints.
  Encapsulation does not change the edges incident to $u$ and $v$, and thus it leaves the partial constraints of $\rho$ and their synchronization constraints unchanged.
  As the argument of Bläsius et al.~\cite[Lemma~3.2]{Blaesius23} turns solutions of $\mathcal I$ and $\mathcal I^\star$ into each other without changing the rotations of $u$ and $v$, $\mathcal I$ and $\mathcal I^\star$ are equivalent.
  Moreover, $\mathcal I^\star$ and $\mathcal I^{\star\star}$ are equivalent by \Cref{lm:movePartialConstraint}, which does not require $\mathcal I^\star$ to be well-formed.
  Finally, as $\rho$ has no partial constraints in $\mathcal I^{\star\star}$, $\mathcal I^{\star\star}$ and $\mathcal I'$ are equivalent, again by the argument of Bläsius et al.~\cite[Lemma~3.2]{Blaesius23}.

  It remains to show that $(\mathcal I', \mathcal B')$ is well-formed.
  To this end, we first characterize the split components and parallels of $H'$ in terms of those of $H$, and then show the invariants one by one.
  
  \proofsubparagraph{Split components and parallels of $H'$.}
  Observe that $H' - J$ is obtained from $H$ by splitting~$u$ and $v$ along their split components; see \Cref{fig:encapsulateAndJoin}(b).
  That is, every $x \in \{u, v\}$ is replaced with the vertices $x_1, \dots, x_{l_x}$, where $x_i$ takes over every edge $e \in E^x_i$ as the edge $\hat e$.
  Whenever we compare $H' - J$ with $H$, we identify $\hat e$ with $e$.
  For a vertex $w$ of $H' - J$, we let $o(w)$ denote its original vertex of $H$, i.e., $o(w) \coloneqq x$ if $w = x_i$ for some $x \in \{u, v\}$ and $i \in [l_x]$, and $o(w) \coloneqq w$ otherwise.
  We compare split components of $H' - J$ and of $H$ via their edges incident to the respective vertex or pair, i.e., we consider two such split components to be the same if these edges coincide.

  Intuitively, the following claim states that $H' - J$ agrees with $H$ in the split components of vertices and of pairs, the parallels, and the block representatives, except that every $x \in \{u, v\}$ is replaced by the block-vertices $x_1, \dots, x_{l_x}$, where $x_i$ only keeps the split component of $x$ with the edges $E^x_i$ and the block representatives within it (\Cref{it:encSplit,it:encPairs,it:encParallels}).
  Moreover, every block representative of a ray is a bundle of parallel edges of $J$ that lead to a single ray of the other vertex, which has the same block representative (\Cref{it:encRays}); see \Cref{fig:encapsulateAndJoin}(d).

  \begin{claim}
    \label{cl:encapsulation}
    The split components, parallels, and block representatives of $H'$ satisfy the following properties.
    \begin{enumerate}
      \item\label{it:encSplit} Every vertex $x_i$ is a block-vertex whose block representatives are those of $x$ that are contained in $E^x_i$, and every other vertex of $H' - J$ has the same split components and block representatives as in $H$.
      \item\label{it:encPairs} Let $w \neq w'$ be vertices of the same connected component of $H' - J$.
      Then $o(w) \neq o(w')$, and the split components of $\{o(w), o(w')\}$ in $H$ are those of $\{w, w'\}$ in $H'$, together with, for every vertex $x_i \in \{w, w'\}$, the split components of $x$ with the edges $E^x_l$ for $l \neq i$.
      \item\label{it:encParallels} Two P-vertices $w, w'$ of the same connected component of $H' - J$ are the poles of a parallel $\mu'$ of $H'$ if and only if $o(w)$ and $o(w')$ are the poles of a parallel $\mu$ of $H$.
      In this case, the block representatives $B$ of a pole $w$ of $\mu'$ with $\delta_{\mu'}(B) \neq \emptyset$ are exactly those of~$o(w)$ with $\delta_\mu(B) \neq \emptyset$, and we have $\delta_{\mu'}(B) = \delta_\mu(B)$.
      \item\label{it:encRays} Every block representative $B$ of a ray $x'_i$ is also a block representative of a ray $y'_j$ of the other vertex (i.e., $y \in \{u, v\} \setminus \{x\}$), and all edges of $B$ are parallel between $x'_i$ and~$y'_j$.
      In particular, the edges of $B$ belong to a single split component of $\{x'_i, z\}$ for every vertex~$z \neq y'_j$.
    \end{enumerate}
  \end{claim}
  \begin{claimproof}
    Splitting a vertex along its split components does not change the split components of the other vertices, and every copy $x_i$ is a block-vertex, as $C^x_i$ is connected.
    As the block representatives of $x_i$ are those of $x$ that are contained in $E^x_i$ by definition, this yields \Cref{it:encSplit}.

    For \Cref{it:encPairs}, the copies of a vertex $x \in \{u, v\}$ lie in pairwise distinct connected components of $H' - J$, and thus $o(w) \neq o(w')$.
    Splitting $x$ along its split components does not change the split components of a pair of vertices that does not contain $x$.
    For a pair that contains $x$, it only separates the split components of $x$ that do not contain the other vertex of the pair, i.e., those with the edges $E^x_l$ for $l \neq i$, where $x_i$ is the copy of $x$ in the connected component of the other vertex.

    For \Cref{it:encParallels}, note that these separated split components only contain edges incident to one vertex of the pair.
    As parallels only take split components with edges incident to both poles into account, \Cref{it:encPairs} thus yields \Cref{it:encParallels}, because the block representatives of $x$ that are not contained in $E^x_i$ lie in the separated split components.

    For \Cref{it:encRays}, let $B \in \mathcal B_{u'_i}$, i.e., $B \in \mathcal B_u$ with $B \subseteq E^u_i$.
    By \Cref{inv:singleBlock}, $\varphi_{uv}(B) \in \mathcal B_v$ is contained in a single set $E^v_j$.
    As every edge of $J$ is identified with an edge $e \in E(u)$ and with~$\varphi_{uv}(e)$, all edges of $B$ thus connect $u'_i$ and $v'_j$, and $B$ is also a block representative of $v'_j$.
    For every vertex $z \neq v'_j$, the edges of $B$ are connected via $v'_j$ after removing $u'_i$ and $z$, and thus belong to a single split component of $\{u'_i, z\}$.
    The case of a ray of $v$ is symmetric.
  \end{claimproof}

  This claim now provides the necessary link between the two instances to show that the invariants are preserved.

  \proofsubparagraph{\Cref{inv:singleBlock}.}
  By \Cref{cl:encapsulation}~(\ref{it:encSplit}), every vertex of $H' - J$ is either a block-vertex $x_i$ or keeps its split components and block representatives.
  For a ray $x'_i$ of $J$, by \Cref{cl:encapsulation}~(\ref{it:encRays}), all edges of a block representative of $x'_i$ connect it to a single ray $y'_j$, and thus belong to a single split component of $x'_i$.

  \proofsubparagraph{\Cref{inv:partialConstraints}.}
  The partial constraints of all pipes other than the new pipes are unchanged.
  For a partial constraint $R$ that we moved to a new pipe $\rho^x_i$, the block representative $B_R \subseteq L(R) \subseteq E^x_i$ of $x$ is a block representative of the endpoints of $\rho^x_i$ by construction, and the leaves of the moved partial constraint contain at most one further edge.

  \proofsubparagraph{\Cref{inv:pipestructure}.}
  By \Cref{cl:encapsulation}~(\ref{it:encSplit}) and~(\ref{it:encParallels}), every pipe distinct from the new pipes $\rho^x_i$ matches vertices that keep their split components and block representatives, and every parallel with such a pole corresponds to a parallel of $H$ with the same sets $\delta_\mu(B)$.
  Hence, each such pipe satisfies the same case of \Cref{inv:pipestructure} as in $\mathcal I$.
  For a new pipe $\rho^x_i$, the second case of \Cref{inv:pipestructure} applies, as $x_i$ is a block-vertex that, by \Cref{cl:encapsulation}~(\ref{it:encParallels}), inherits the single parallel-block property from $x$.

  \proofsubparagraph{\Cref{inv:terminal}.}
  A P-vertex $w$ of $H' - J$ is matched if and only if $o(w)$ is matched, and thus, by \Cref{cl:encapsulation}~(\ref{it:encParallels}), every parallel of $H'$ outside $J$ satisfies \Cref{inv:terminal}, as the corresponding parallel of $H$ does.
  Every parallel of $J$ has rays as poles, which are matched by the pipes $\rho^x_i$.

  \proofsubparagraph{\Cref{inv:parallelBlocks}.}
  For a parallel $\mu'$ of $H' - J$, \Cref{inv:parallelBlocks} follows from \Cref{inv:parallelBlocks} for the corresponding parallel $\mu$ of $H$ by \Cref{cl:encapsulation}~(\ref{it:encParallels}).
  Now consider a parallel $\mu$ of $J$, and let $B$ be a block representative of one of its poles $x'_i$ with $|\delta_\mu(B)| \geq 2$.
  By \Cref{cl:encapsulation}~(\ref{it:encRays}), the other pole of $\mu$ is the ray $y'_j$ that all edges of $B$ lead to, and $B$ is also a block representative of $y'_j$.

  \proofsubparagraph{\Cref{inv:sync}.}
  Every P-node synchronization remains block-local, as moving a partial constraint keeps its leaves and inner nodes, and $B_R$ is a block representative of $x'_i$.
  The arguments for the equivalence of $\mathcal I$ and $\mathcal I'$ above also apply to $\mathcal I - \mc X$ and $\mathcal I' - \mc X'$, where $\mc X'$ denotes the P-node synchronizations of $\mathcal I'$.
  Every solution of $\mathcal I' - \mc X'$ thus corresponds to a solution of $\mathcal I - \mc X$ in which every inner node of a partial constraint has the same rotation (up to the adjustment of \texttt{MovePartialConstraint}), and thus \Cref{inv:sync} remains satisfied.

  \proofsubparagraph{\Cref{inv:toroidal}.}
  Let $\mathcal T' = a_1, b_1, \dots, a_{k'}, b_{k'}$ be a circular rope of $\mathcal I'$ and let $B \in \mathcal B'_{a_1}$ with $|\Sigma_B(\mathcal T')| > 2$.
  We proceed in three steps.
  We first lift $\mathcal T'$ to a circular rope $\mathcal T$ of $\mathcal I$ by undoing the operation along the rope.
  We then show that split components that are equivalent in $\mathcal T$ are also equivalent in $\mathcal T'$.
  Finally, we transfer the edge given by \Cref{inv:toroidal} for $\mathcal T$ back to $\mathcal T'$.

  For the lifting, we need that every pair of $\mathcal T'$ in $J$ consists of a ray of $u$ and a ray of~$v$, so that $\rho$ can take the place of this pair in $\mathcal T$.
  As $(\mathcal I', \mathcal B')$ satisfies \Cref{inv:singleBlock,inv:parallelBlocks} as shown above, \Cref{lm:carriedStrands} yields, for every $m \in [k']$, a block representative $B_m$ of $a_m$ whose edges belong to at least three split components of $X_m(\mathcal T')$ that lie in pairwise distinct classes of~$\equiv_{\mathcal T'}$.
  As every connected component of $J$ is a connected component of $H'$, every pair~$X_m(\mathcal T')$ either avoids $J$ or consists of two rays.
  In the latter case, \Cref{cl:encapsulation}~(\ref{it:encRays}) yields that~$X_m(\mathcal T')$ consists of a ray $x'_i$ of $x \in \{u, v\}$ and a ray $y'_j$ of the other vertex $y \in \{u,v\}$, as the edges of~$B_m$ belong to several split components of $X_m(\mathcal T')$.
  The pipes $\rho^x_i$ and $\rho^y_j$ thus precede and succeed this pair in $\mathcal T'$ or close $\mathcal T'$.
  As no pipe matches two rays, at most one of $b_{k'}$ and $a_1$ is a ray, i.e., $X_1(\mathcal T')$ and $X_{k'}(\mathcal T')$ do not both consist of two rays.

  We obtain a circular rope $\mathcal T$ of $\mathcal I$ from $\mathcal T'$ by removing every pair of two rays and replacing every remaining vertex $w$ with $o(w)$, where the two pipes $\rho^x_i$ and $\rho^y_j$ around a removed pair are replaced with $\rho$; see \Cref{fig:liftedRope}.

  \begin{figure}
    \centering
    \begin{subfigure}[t]{\textwidth}
      \centering
      \includegraphics[page=1]{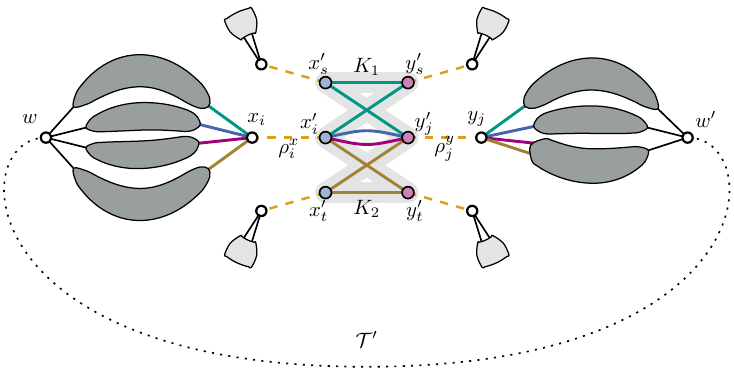}
      \caption{}
    \end{subfigure}

    \begin{subfigure}[t]{\textwidth}
      \centering
      \includegraphics[page=2]{figures/liftedRope}
      \caption{}
    \end{subfigure}
    \caption{Lifting a circular rope through $J$ in the proof of \Cref{lm:encapsulateAndJoin}, where the edges of~$J$ and the corresponding edges at the vertices of the rope are colored by the split components of $\{x'_i, y'_j\}$, and the dotted curve stands for the remaining part of the rope.
      \textbf{(a)}~A circular rope $\mathcal T' = \dots, w, x_i, x'_i, y'_j, y_j, w', \dots$ of $\mathcal I'$.
      The pair $\{x'_i, y'_j\}$ of rays has four split components, namely the blue edge, the purple edge, and the shaded split components $K_1$ and $K_2$.
      The rope has three strands, which contain the green edges, the blue edges, and the purple and brown edges, respectively.
      \textbf{(b)}~The lifted rope $\mathcal T$ of $\mathcal I$, where the pair of rays is removed and $x_i$ and $y_j$ are replaced with $x$ and $y$.
      The pairs $\{w, x\}$ and $\{y, w'\}$ inherit their split components from~(a) (dark) and additionally have private ones (light).
      The inherited split components $A_0$ and $A_3$ are related via $\rho$ through the private split components $A_1$ and $A_2$ along the green edges $e_1$, $e_2$, and $e_3$, which corresponds to the walk $x'_i, y'_s, x'_s, y'_j$ in $K_1$.}
    \label{fig:liftedRope}
  \end{figure}
  We call the split components of the pairs of $\mathcal T'$ that are not removed \emph{inherited}.
  By \Cref{cl:encapsulation}~(\ref{it:encPairs}), every split component of a pair of $\mathcal T$ is either an inherited split component of the corresponding pair of $\mathcal T'$, or it is a split component of a vertex $x \in \{u, v\}$ of this pair whose edges incident to $x$ form a set $E^x_l$.
  We call the latter split components \emph{private}, as they belong to $x$ alone and have no counterpart in $\mathcal T'$.
  They are only related to other split components via $\rho$, and they are not related to any split component if $x$ is the first or the last vertex of $\mathcal T$.

  Intuitively, the relations via $\rho$ between the two pairs of $\mathcal T$ around a removed pair $\{x'_i, y'_j\}$ mirror the adjacencies of $J$, where the inherited split components take the role of $x'_i$ and~$y'_j$, and every private split component takes the role of another ray.
  A chain of private split components between two inherited ones thus corresponds to a walk in $J$ that avoids $x'_i$ and~$y'_j$ except at its ends, and such a walk stays within one split component of $\{x'_i, y'_j\}$; see \Cref{fig:liftedRope}.

  \begin{claim}
    \label{cl:liftedRope}
    Two inherited split components that are equivalent under $\equivt$ are equivalent under $\equiv_{\mathcal T'}$.
  \end{claim}
  \begin{claimproof}
    By the definition of $\equivt$, two equivalent inherited split components are connected by a sequence $A_0, \dots, A_p$ of split components of $\mathcal S(\mathcal T)$ with $A_{q-1} \simt A_q$ or $A_q \simt A_{q-1}$ for every $q \in [p]$.
    By splitting this sequence at its inherited split components, we may assume that only $A_0$ and $A_p$ are inherited, i.e., that $A_1, \dots, A_{p-1}$ are private; see \Cref{fig:liftedRope}(b).
    If $p = 1$ and $A_0$ and $A_1$ belong to consecutive pairs of $\mathcal T'$, then they are also related by $\sim_{\mathcal T'}$.
    Otherwise, as private split components are only related via $\rho$, all relations of the sequence are via a single occurrence of $\rho$ in $\mathcal T$, which replaces a removed pair $\{x'_i, y'_j\}$ of $\mathcal T'$ and matches the vertex $x$ of the pair before it with the vertex $y$ of the pair after it.
    We assign to every $A_q$ a ray $\eta(A_q)$ as follows.
    If $A_q$ is private, its edges incident to $x$ or to $y$ form a set $E^x_l$ or $E^y_l$ for some $l$, and we let $\eta(A_q)$ be $x'_l$ or $y'_l$, respectively.
    Otherwise, we let $\eta(A_q)$ be $x'_i$ if $A_q$ is a split component of the pair before this occurrence of $\rho$, and $y'_j$ if it is one of the pair after it.
    In both cases, the edges of $A_q$ incident to $x$ or $y$ are, as edges of $J$, incident to $\eta(A_q)$.

    Now consider the relation between $A_{q-1}$ and $A_q$ for $q \in [p]$.
    It is given by an edge $e_q$ of $J$ that is contained in $A_{q-1}$ as an edge incident to $x$ and in $A_q$ as an edge incident to~$y$, or vice versa.
    Hence, $e_q$ connects $\eta(A_{q-1})$ and $\eta(A_q)$ in $J$, and $e_1, \dots, e_p$ form a walk from $\eta(A_0)$ to $\eta(A_p)$ in $J$.
    Its inner vertices $\eta(A_1), \dots, \eta(A_{p-1})$ are rays other than $x'_i$ and~$y'_j$, and thus all edges of the walk belong to the same split component $K$ of $\{x'_i, y'_j\}$; see \Cref{fig:liftedRope}.
    Finally, $\rho^x_i$ or $\rho^y_j$ relates $A_0$ to $K$ via $e_1$, and analogously $A_p$ to $K$ via $e_p$, which yields $A_0 \equiv_{\mathcal T'} K \equiv_{\mathcal T'} A_p$.
  \end{claimproof}

  It remains to transfer \Cref{inv:toroidal} from $\mathcal T$ to $\mathcal T'$.
  We first show that $\mathcal T$ satisfies its precondition.
  Let $X_{m_0}(\mathcal T')$ with $m_0 \in \{1, 2\}$ be the first pair of $\mathcal T'$ that is not removed.
  Recall that three inherited split components of $X_{m_0}(\mathcal T')$ that contain edges of $B_{m_0}$ belong to pairwise distinct classes of $\equiv_{\mathcal T'}$, and thus, by \Cref{cl:liftedRope}, of $\equivt$.
  By \Cref{cl:encapsulation}~(\ref{it:encSplit}), $B_{m_0}$ is also a block representative of the first vertex $o(a_{m_0})$ of $\mathcal T$, and thus \Cref{lm:carriedStrands} yields $|\Sigma_{B_{m_0}}(\mathcal T)| \geq 3$.
  Let $k$ denote the length of $\mathcal T$, and let $\varphi$ denote the bijection of its closing pipe.
  By \Cref{inv:toroidal} for $\mathcal T$, there exists an edge $e$ incident to its last vertex such that $\mathcal S^k_{\mathcal T}(e) \equivt \mathcal S^1_{\mathcal T}(\varphi(e))$.
  Recall that a private split component of the first or of the last vertex of $\mathcal T$ is not related to any split component, and thus forms an equivalence class of its own, which is not a strand.
  As $\mathcal S^k_{\mathcal T}(e)$ and $\mathcal S^1_{\mathcal T}(\varphi(e))$ contain edges incident to the last and to the first vertex of $\mathcal T$, respectively, and belong to a common strand, both are inherited.

  We now transfer the edge $e$ to $\mathcal T'$.
  If neither $X_1(\mathcal T')$ nor $X_{k'}(\mathcal T')$ is removed, $\mathcal T'$ and~$\mathcal T$ have the same closing pipe, and \Cref{cl:liftedRope} yields $\mathcal S^{k'}_{\mathcal T'}(e) \equiv_{\mathcal T'} \mathcal S^1_{\mathcal T'}(\varphi(e))$, i.e., \Cref{inv:toroidal} for~$\mathcal T'$.
  Otherwise, we assume without loss of generality that $X_1(\mathcal T') = \{x'_i, y'_j\}$ is removed, i.e., $a_1 = x'_i$, $b_1 = y'_j$, $a_2 = y_j$, and $b_{k'} = x_i$, as the other case is symmetric.
  Then the closing pipe of $\mathcal T$ is $\rho$, and, as the split components that contain $e$ and $\varphi(e)$ are inherited, we have $e \in E^x_i$ and $\varphi(e) \in E^y_j$, i.e., $e$ is an edge of $J$ between $x'_i$ and $y'_j$.
  Hence, $\{e\}$ is a split component of $X_1(\mathcal T')$.
  It contains the image of $\hat e$ under the closing pipe $\rho^x_i$ of $\mathcal T'$, and $\rho^y_j$ relates it to the split component of $X_2(\mathcal T')$ that contains $\widehat{\varphi(e)}$, i.e., to $\mathcal S^1_{\mathcal T}(\varphi(e))$.
  As $\mathcal S^{k'}_{\mathcal T'}(\hat e) = \mathcal S^k_{\mathcal T}(e)$, \Cref{cl:liftedRope} yields $\mathcal S^{k'}_{\mathcal T'}(\hat e) \equiv_{\mathcal T'} \mathcal S^1_{\mathcal T'}(\varphi^x_i(\hat e))$.
\end{proof}

\subsection{PropagatePQ}
\label{sec:propagatePQ}

The operation \texttt{PropagatePQ} communicates the embedding restrictions of a block across a pipe.
It replaces a matched block-vertex $u$ with a non-trivial embedding tree by a copy of this tree, the other endpoint of its pipe by a mirrored copy, and synchronizes the corresponding inner nodes of the two copies via new pipes and equations in $\mc C$; see \Cref{fig:propagatePQ}.
As this removes the pipe, we have to break down its partial constraints into partial constraints of the new pipes.

\subsubsection{Localized Partial Constraints}

\begin{figure}
  \centering
  \begin{subfigure}[b]{0.3\textwidth}
    \centering
    \includegraphics[page=1]{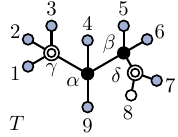}
    \caption{}
  \end{subfigure}
  \qquad
  \begin{subfigure}[b]{0.3\textwidth}
    \centering
    \includegraphics[page=2]{figures/brokenDown}
    \caption{}
  \end{subfigure}

  \begin{subfigure}[b]{\textwidth}
    \centering
    \includegraphics[page=3]{figures/brokenDown}
    \caption{}
  \end{subfigure}
  \caption{Localized partial constraints.
    \textbf{(a)}~A PC-tree $T$ with the P-nodes $\alpha$ and $\beta$ and the C-nodes $\gamma$ and $\delta$, where the leaves of $L(R)$ are blue.
    \textbf{(b)}~A PC-tree $R$ that refines $T^R$, as it requires the edges of $\alpha$ towards $\gamma$ and towards the leaf~$4$ to be consecutive.
    \textbf{(c)}~The localized partial constraints of $R$ at $\gamma$, $\alpha$, and $\beta$, whose leaves are the edges incident to these nodes, each labeled with the smallest leaf of $L(R)$ that it separates from its node.
    For example, the leaf~$1$ of $R^\alpha$ is the edge of $\alpha$ towards $\gamma$, and the leaves~$1$ and~$7$ of $R^\beta$ are the edges of $\beta$ towards $\alpha$ and $\delta$, respectively.
    There is no localized partial constraint at $\delta$, as $\delta$ is not an inner node of $T^R$.
    The two inner nodes of~$R^\alpha$ stem from the two inner nodes of $R$ that replace $\alpha$, and the P-node $\nu'$ of $R^\beta$ stems from the P-node $\nu$ of $R$.}
  \label{fig:brokenDown}
\end{figure}

Let $T$ be a PC-tree, and let $R$ be a partial constraint with $L(R) \subseteq L(T)$ that is a refinement of the projection $T^R \coloneqq T\vert_{L(R)}$; see \Cref{fig:brokenDown}.
Recall that, for an inner node $\alpha$ of $T$ and an edge $\varepsilon$ incident to $\alpha$, $L_\alpha(\varepsilon)$ denotes the set of leaves that $\varepsilon$ separates from $\alpha$.
The inner nodes of $T^R$ are the inner nodes $\alpha$ of $T$ for which at least three of these sets intersect $L(R)$, and the edges incident to $\alpha$ in $T^R$ are the edges $\varepsilon$ with $L_\alpha(\varepsilon) \cap L(R) \neq \emptyset$.
Recall that, as $R$ is a refinement of $T^R$, every inner node $\alpha$ of $T^R$ corresponds to the subtree $K_\alpha$ of $R$ that is obtained by contracting, for every edge $\varepsilon$ incident to $\alpha$ in $T^R$, the leaves $L_\alpha(\varepsilon) \cap L(R)$ into a single leaf, which we identify with $\varepsilon$.
We call $R^\alpha \coloneqq K_\alpha$ the \emph{localized partial constraint} of $R$ at~$\alpha$.
It represents exactly the rotations of $\alpha$ that the orders of $\omega(R)$ induce.
In particular,~$R^\alpha$ consists of a single C-node if $\alpha$ is a C-node.
As $R^\alpha$ is a projection of $R$ up to renaming its leaves, every inner node $\nu'$ of $R^\alpha$ stems from a unique inner node $\nu$ of $R$, whose rotation determines the rotation of $\nu'$.
Moreover, recall that the flip constraints of $R^\alpha$ synchronize the flip of every C-node of $R^\alpha$ that stems from a C-node of $R$ with the flip of this C-node.
We call the union of the flip constraints of all localized partial constraints of $R$ the \emph{localized flip constraints} of $R$.

In \texttt{PropagatePQ}, we break down every partial constraint $R$ into its localized partial constraints and its localized flip constraints.
While the localized flip constraints keep the flips of the C-nodes of $R$ consistent across the localized partial constraints, there are no such constraints for the P-nodes of $R$.
The following lemma shows that they are not necessary, as every P-node of $R$ appears with its full degree in exactly one localized partial constraint.

\begin{lemma}
  \label{lm:correspondingPNode}
  Let $T$ and $R$ be as above, and let $\nu$ be a P-node of $R$.
  Then there is a unique inner node $\alpha$ of $T^R$ such that $R^\alpha$ contains a node $\nu'$ that stems from $\nu$.
  Moreover,
  \begin{enumerate}
    \item\label{it:cpnDegree} $\alpha$ and $\nu'$ are P-nodes and $\nu'$ has the same degree as $\nu$, and
    \item\label{it:cpnSubtree} for every edge $\varepsilon$ incident to $\alpha$, the set $L_\alpha(\varepsilon) \cap L(R)$ is contained in a single subtree of $\nu$.
  \end{enumerate}
\end{lemma}
\begin{proof}
  Let $S_1, \dots, S_d$ denote the leaf sets of the subtrees of $\nu$, where $d \geq 4$ as we treat P-nodes of degree~3 as C-nodes, and let $Y$ contain one leaf of every set $S_i$.
  As $R\vert_{Y}$ consists of a single P-node and $R$ refines $T^R$, the projection $T^R\vert_{Y}$ represents all cyclic orders of $Y$, and thus it also consists of a single P-node.
  Let $\alpha$ be the inner node of $T^R$ that this P-node stems from, i.e., the leaves of $Y$ belong to pairwise distinct subtrees of $\alpha$.
  In particular, $\alpha$ is a P-node, as a C-node would project to a C-node.

  The node $\alpha$ does not depend on the choice of $Y$.
  Indeed, replacing one leaf of $Y$ with another leaf of the same set $S_i$ preserves $d - 1 \geq 3$ leaves of $Y$, and only one node of $T^R$ has three given leaves in pairwise distinct subtrees.
  Hence, any two leaves of distinct sets~$S_i$ belong to distinct subtrees of $\alpha$, i.e., for every edge $\varepsilon$ incident to $\alpha$, the set $L_\alpha(\varepsilon) \cap L(R)$ is contained in a single set $S_i$, which shows \Cref{it:cpnSubtree}.
  As the non-empty sets $L_\alpha(\varepsilon) \cap L(R)$, which correspond to the leaves of $R^\alpha$, partition $L(R)$, every set $S_i$ contains one of them.
  Hence,~$R^\alpha$ contains a node of degree $d \geq 4$ that stems from $\nu$ and is thus a P-node like $\nu$, which shows \Cref{it:cpnDegree}.

  It remains to show that $\alpha$ is unique.
  Consider another inner node $\beta$ of $T^R$, and let $\varepsilon$ be the edge incident to $\alpha$ towards $\beta$.
  For every leaf $\varepsilon'$ of $R^\beta$ except the one towards $\alpha$, the set $L_\beta(\varepsilon') \cap L(R)$ is contained in $L_\alpha(\varepsilon)$, and thus in a single set $S_i$.
  Hence, $R^\beta$ contains no node that stems from $\nu$, which shows the uniqueness of $\alpha$.
\end{proof}

As a consequence, the localized partial constraints and the localized flip constraints of $R$ together express $R$ exactly, as long as we only consider orders that are represented by $T$.

\begin{lemma}
  \label{lm:brokenDownPCs}
  Let $T$ and $R$ be as above, and let $\sigma$ be a cyclic order of $L(T)$ that is represented by $T$.
  Then $\sigma\vert_{L(R)}$ is represented by $R$ if and only if
  \begin{enumerate}
    \item\label{it:bdProj} for every inner node $\alpha$ of $T^R$, the rotation of $\alpha$ induced by $\sigma\vert_{L(R)}$ is represented by $R^\alpha$, and
    \item\label{it:bdFlips} the flips that these rotations induce on the C-nodes of the localized partial constraints extend to flips of the C-nodes of $R$ that satisfy the localized flip constraints of $R$.
  \end{enumerate}
  In this case, this extension is unique and coincides with the flips induced by $\sigma\vert_{L(R)}$.
\end{lemma}
\begin{proof}
  This essentially follows from a result by Bläsius and Rutter~\cite[Lemma~3.2]{Blaesius16}, using \Cref{lm:correspondingPNode}.
  For completeness, we give a self-contained proof.

  If $\sigma\vert_{L(R)}$ is represented by $R$, then the rotation that it induces at an inner node $\alpha$ of $T^R$ is represented by $R^\alpha$, and the flips induced by $\sigma\vert_{L(R)}$ satisfy the localized flip constraints of $R$.
  For the converse direction, assume that both conditions hold, and fix an extension as in \Cref{it:bdFlips}.

  We obtain a cyclic order $\tau$ of $L(R)$ that is represented by $R$ by choosing the rotation of every inner node $\nu$ of $R$ as follows.
  If $\nu$ is a C-node, we choose the rotation given by its flip.
  If $\nu$ is a P-node, \Cref{lm:correspondingPNode} yields a localized partial constraint $R^\alpha$ with a node $\nu'$ of the same degree that stems from $\nu$, and we choose the rotation of $\nu$ that corresponds to the rotation of $\nu'$ induced by the rotation of $\alpha$ that $\sigma\vert_{L(R)}$ induces.
  
  We show that $\tau = \sigma\vert_{L(R)}$, which implies that $\sigma\vert_{L(R)}$ is represented by $R$.
  To this end, we first show that $\tau$ and $\sigma\vert_{L(R)}$ induce the same rotation at every inner node $\alpha$ of $T^R$.
  Let $\nu'$ be an inner node of a localized partial constraint $R^\alpha$, and let $\nu$ be the inner node of $R$ that $\nu'$ stems from.
  If $\nu$ is a C-node, then $\tau$ and $\sigma\vert_{L(R)}$ induce the same flip at $\nu'$, as the localized flip constraints synchronize it with the flip of $\nu$.
  If $\nu$ is a P-node, then $R^\alpha$ is the unique localized partial constraint from \Cref{lm:correspondingPNode}, and $\tau$ and $\sigma\vert_{L(R)}$ induce the same rotation at $\nu'$ by the choice of the rotation of $\nu$.
  As a rotation represented by $R^\alpha$ is determined by the rotations of the inner nodes of $R^\alpha$, $\tau$ and $\sigma\vert_{L(R)}$ induce the same rotation at $\alpha$.
  As both $\tau$ and $\sigma\vert_{L(R)}$ are represented by $T^R$ and are determined by the rotations they induce at the inner nodes of $T^R$, we obtain $\tau = \sigma\vert_{L(R)}$.
  Finally, $\tau$ induces the flips of the considered extension on the C-nodes of $R$, which therefore coincide with the flips induced by $\sigma\vert_{L(R)}$.
  As this holds for every such extension, the extension is unique.
\end{proof}

\subsubsection{The Operation}

\begin{figure}[t]
  \centering
  \begin{subfigure}[b]{\textwidth}
    \centering
    \includegraphics[page=1]{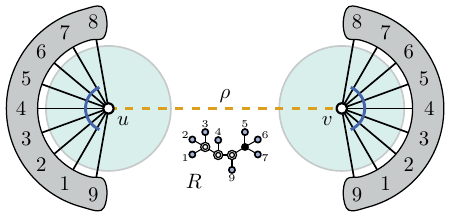}
    \caption{}
  \end{subfigure}

  \begin{subfigure}[b]{\textwidth}
    \centering
    \includegraphics[page=2]{figures/propagatePQ}
    \caption{}
  \end{subfigure}
  \caption{\texttt{PropagatePQ} for a pipe $\rho$ that matches a block-vertex $u$, whose embedding tree is the PC-tree $T$ from \Cref{fig:brokenDown}, and a vertex $v$.
    The edges are labeled as the leaves of $T$, where corresponding edges at $u$ and $v$ have the same label, and the gray regions contain the remaining graph.
    \textbf{(a)}~The pipe $\rho$ with the partial constraint $R$ from \Cref{fig:brokenDown}, where $L(R) = B \cup \{9\}$ for the block representative $B = \{1, \dots, 7\}$ of $u$ (blue arc).
    \textbf{(b)}~The vertices $u$ and $v$ are replaced by a copy~$T_u$ of the embedding tree and a mirrored copy $T_v$ (green disks).
    The copies of the P-nodes~$\alpha$ and~$\beta$ are matched by the new pipes $\rho_\alpha$ and $\rho_\beta$, which carry the partial constraints~$\kappa_u(R^\alpha)$ and~$\kappa_u(R^\beta)$.
    The flips of the two copies of each of the C-nodes $\gamma$ (purple) and $\delta$ (yellow) are synchronized, and the flip of the C-node of $R^\gamma$ is the flip of the copy of $\gamma$ in $T_u$.
    The blue arcs show the block representatives~$\kappa_u(\xi_\alpha(B))$ and $\kappa_u(\xi_\beta(B))$ at the copies of $\alpha$ and $\beta$ in $T_u$, and their images in $T_v$.}
  \label{fig:propagatePQ}
\end{figure}

Let $\rho$ be a pipe that matches a block-vertex $u$ with a non-trivial embedding tree $\mathcal T_u$, and let~$v$ denote the other endpoint of $\rho$; see \Cref{fig:propagatePQ}.
Our adaptation of the operation requires that~$u$ satisfies the single parallel-block property.
By the following proposition, we can otherwise apply the operation to $v$ instead.

\begin{proposition}
  \label{prop:propagateOtherSide}
  Let $\rho$ be a pipe of a well-formed annotated instance that matches a block-vertex $u$ with a non-trivial embedding tree and a vertex $v$.
  If $u$ violates the single parallel-block property, then $v$ is a block-vertex with a non-trivial embedding tree that satisfies the single parallel-block property.
\end{proposition}
\begin{proof}
  By \Cref{obs:singleBlockSingleParallelBlock}, $u$ violates the single-block property, and thus so does $v$ by \Cref{obs:singleBlockPipes}.
  As $u$ is a block-vertex, the only case of \Cref{inv:pipestructure} that $\rho$ can satisfy is thus the second one due to $v$, i.e., $v$ is a block-vertex that satisfies the single parallel-block property.
  Moreover, the embedding tree of $v$ is non-trivial by \Cref{obs:blockPropertyTrivialEmbedding}, as $v$ violates the single-block property.
\end{proof}

In the following, we thus assume that $u$ is a block-vertex that satisfies the single parallel-block property and has a non-trivial embedding tree $\mathcal T_u$.
By changing the anchor of $\rho$ if necessary, we further assume that $\rho = (u, v, \varphi_{uv}, \mc R_\rho)$.

Recall that the P-nodes of $\mathcal T_u$ correspond to the parallels with pole $u$~\cite{Blaesius16}.
More precisely, for a P-node $\alpha$ of $\mathcal T_u$ and the corresponding parallel $\mu_\alpha$, the edges $\varepsilon$ incident to $\alpha$ correspond bijectively to the split components of $\mathcal S_{\mu_\alpha}$, where $L_\alpha(\varepsilon)$ is the set of edges incident to $u$ in the corresponding split component.
For an inner node $\alpha$ of $\mathcal T_u$ and a set $X \subseteq E(u)$, we let~$\xi_\alpha(X)$ denote the set of edges $\varepsilon$ incident to $\alpha$ with $L_\alpha(\varepsilon) \cap X \neq \emptyset$.
In particular, we have $|\xi_\alpha(X)| = |\delta_{\mu_\alpha}(X)|$ if $\alpha$ is a P-node.

As the rotation of $u$ in every solution of $\mathcal I$ satisfies $\mathcal T_u$, for every $R \in \mc R_\rho$, the intersection $R \cap \mathcal T_u\vert_{L(R)}$ is an implicit refinement of $R$.
We first apply \texttt{MakeRestrictionExplicit} to every $R \in \mc R_\rho$ in turn, where we use the intersection $R \cap \mathcal T_u\vert_{L(R)}$ of the current version of~$R$, which may have been modified by previous applications.
Afterwards, every $R \in \mc R_\rho$ is a refinement of $\mathcal T_u\vert_{L(R)}$, as later applications only make the partial constraints more restrictive.
In the following, all localized partial constraints and localized flip constraints of the partial constraints of $\rho$ are taken with respect to $T = \mathcal T_u$.
We then obtain the annotated instance~$(\mathcal I', \mathcal B')$ with graph $H'$ as follows.

\begin{enumerate}
  \item As in \SyncPlan, we replace $u$ with a copy $T_u$ of $\mathcal T_u$, whose P-nodes become P-vertices and whose C-nodes become C-vertices with their default rotations, where every leaf $e$ is identified with the edge $e$.
  Similarly, we replace $v$ with a copy $T_v$ of~$\mathcal T_u$, where we identify every leaf $e$ with the edge $\varphi_{uv}(e)$ and reverse all default rotations.
  For an inner node $\alpha$ and an edge $\varepsilon$ of $\mathcal T_u$, we let $\kappa_u(\alpha)$, $\kappa_u(\varepsilon)$ and $\kappa_v(\alpha)$, $\kappa_v(\varepsilon)$ denote their copies in $T_u$ and $T_v$, respectively.
  \item For every C-node $\alpha$ of $\mathcal T_u$, we add to $\mc C$ the equation that $\kappa_u(\alpha)$ is flipped if and only if $\kappa_v(\alpha)$ is flipped.
  \item Consider a P-node $\alpha$ of $\mathcal T_u$.
  For a localized partial constraint $R^\alpha$, we let $\kappa_u(R^\alpha)$ denote the PC-tree obtained from $R^\alpha$ by renaming every leaf $\varepsilon$ to $\kappa_u(\varepsilon)$.
  Let $\mc R_\alpha$ consist of the PC-trees $\kappa_u(R^\alpha)$ for all $R \in \mc R_\rho$ such that $\alpha$ is an inner node of $\mathcal T_u\vert_{L(R)}$, i.e., with $|\xi_\alpha(L(R))| \geq 3$.
  We add the pipe $\rho_\alpha \coloneqq (\kappa_u(\alpha), \kappa_v(\alpha), \varphi_\alpha, \mc R_\alpha)$ with $\varphi_\alpha(\kappa_u(\varepsilon)) \coloneqq \kappa_v(\varepsilon)$.
  Moreover, we let $\mathcal B'(\rho_\alpha) \coloneqq \{\kappa_u(\xi_\alpha(B)) \mid B \in \mathcal B_u, |\xi_\alpha(B)| \geq 2\}$.
  Intuitively, $\kappa_u(\xi_\alpha(B))$ consists of the edges incident to $\kappa_u(\alpha)$ whose subtrees contain edges of $B$, i.e., that lead towards the split components of $\mu_\alpha$ that contain edges of $B$.
  We only keep such a set as a block representative if it contains at least two edges, as required by the definition of an annotation.
  As $u$ satisfies the single parallel-block property, at most one block representative $B \in \mathcal B_u$ satisfies $|\xi_\alpha(B)| = |\delta_{\mu_\alpha}(B)| \geq 2$, and thus $\mathcal B'(\rho_\alpha)$ contains at most one set.
  \item For every C-node $\alpha$ of $\mathcal T_u$ and every $R \in \mc R_\rho$ with $|\xi_\alpha(L(R))| \geq 3$, the localized partial constraint $R^\alpha$ consists of a single C-node as noted above.
  We do not add $R^\alpha$ as a partial constraint, as it is already enforced by the C-vertex $\kappa_u(\alpha)$.
  Instead, $\kappa_u(\alpha)$ takes the role of the C-node of $R^\alpha$ in the localized flip constraints of $R$, i.e., the flip of this C-node is the one induced by the rotation of $\kappa_u(\alpha)$.
  \item For every $R \in \mc R_\rho$, we add the localized flip constraints of $R$ to $\mc C$.
  \item We update the P-node synchronizations that involve a P-node $\nu$ of a partial constraint $R \in \mc R_\rho$ as follows.
  By \Cref{lm:correspondingPNode}, there is a unique P-node $\alpha$ of $\mathcal T_u\vert_{L(R)}$ such that $R^\alpha$ contains a P-node $\nu'$ that stems from $\nu$ and has the same degree as $\nu$.
  In particular, $\nu'$ belongs to $\kappa_u(R^\alpha)$.
  In every P-node synchronization, we replace $\nu$ with $\nu'$, adjusting its bijection along the natural bijection between their incident edges.
  \item Finally, we remove $\rho$.
  Let $\mc C^+$ denote the binary constraint system obtained from $\mc C$ by the above steps.
  The binary constraint system $\mc C'$ of $\mathcal I'$ is obtained from $\mc C^+$ by eliminating the variables of the C-nodes of the partial constraints of $\rho$, as described in \Cref{sec:constraintDefs}.
\end{enumerate}

\begin{lemma}
  \label{lm:propagatePQ}
  Let $u$ be a matched block-vertex of a well-formed annotated instance such that $u$ has a non-trivial embedding tree and satisfies the single parallel-block property.
  Then applying \texttt{PropagatePQ} to $u$ yields an equivalent well-formed annotated instance in polynomial time.
\end{lemma}
\begin{proof}
  The embedding tree can be computed in polynomial time~\cite{Blaesius16}, and so can all other steps.
  By \Cref{lm:makeRestrictionExplicit}, we may assume that every partial constraint $R \in \mc R_\rho$ is a refinement of $\mathcal T_u\vert_{L(R)}$.
  Let \Emb be a solution of $\mathcal I$.
  As $\Emb(u)$ is represented by $\mathcal T_u$ and $\Emb(v)$ is the reverse of $\varphi_{uv}(\Emb(u))$, inserting $T_u$ and $T_v$ with the rotations induced by $\Emb(u)$ and their reverses, respectively, yields a planar embedding $\Emb'$ of $H'$ that satisfies the new pipes and the new equations between C-vertices~\cite[Lemma~3.3]{Blaesius23}.
  By \Cref{lm:brokenDownPCs}, $\Emb'$ satisfies every new partial constraint.
  Moreover, by \Cref{lm:brokenDownPCs}, the flips that $\Emb(u)$ induces on the C-nodes of the partial constraints of $\rho$ satisfy the localized flip constraints together with the flips induced by $\Emb'$.
  As~\Emb satisfies $\mc C$ and $\Emb'$ satisfies the equations between C-vertices, these flips thus satisfy $\mc C^+$, and $\Emb'$ satisfies $\mc C'$.
  Every P-node that replaces a P-node $\nu$ of a partial constraint of $\rho$ in a P-node synchronization has the same rotation as $\nu$, and thus $\Emb'$ is a solution of $\mathcal I'$.

  Conversely, let $\Emb'$ be a solution of $\mathcal I'$, and let \Emb be obtained by contracting $T_u$ and $T_v$ into~$u$ and $v$.
  Then \Emb is a planar embedding that satisfies the bijection of $\rho$~\cite[Lemma~3.3]{Blaesius23}, and $\sigma \coloneqq \Emb(u)$ is represented by $\mathcal T_u$.
  As $\Emb'$ satisfies $\mc C'$, we can extend the flips induced by $\Emb'$ to the eliminated variables such that $\mc C^+$ is satisfied, as described in \Cref{sec:constraintDefs}.
  Let $R \in \mc R_\rho$.
  For every P-node $\alpha$ of $\mathcal T_u$ that is an inner node of $\mathcal T_u\vert_{L(R)}$, the rotation of $\alpha$ induced by $\sigma\vert_{L(R)}$ is represented by $R^\alpha$, as it corresponds to the rotation of $\kappa_u(\alpha)$ in $\Emb'$, which satisfies $\kappa_u(R^\alpha)$.
  The same holds for every such C-node $\alpha$, as $R^\alpha$ is then a single C-node.
  By \Cref{lm:brokenDownPCs}, $\sigma$ thus satisfies $R$ and induces on the C-nodes of $R$ the flips of the above extension, which satisfy $\mc C \subseteq \mc C^+$.
  As every P-node of $R$ has the same rotation as the P-node that replaces it in the P-node synchronizations, \Emb is a solution of $\mathcal I$.

  It remains to show that $(\mathcal I', \mathcal B')$ is well-formed.
  To this end, we first relate the split components, parallels, and block representatives of $H'$ to those of $H$ via the vertices and edges they stem from, and then transfer the invariants one by one.

  \proofsubparagraph{Split components and parallels of $H'$.}
  Recall that $H'$ is obtained from $H$ by replacing $u$ and $v$ with the trees $T_u$ and $T_v$, whose leaves are identified with the edges incident to $u$ and~$v$, so that every edge of $H$ is also an edge of $H'$.
  For a vertex $w$ of $H'$, let $o(w) \coloneqq u$ if $w$ is an inner vertex of $T_u$, $o(w) \coloneqq v$ if $w$ is an inner vertex of $T_v$, and $o(w) \coloneqq w$ otherwise.
  An edge $\kappa_u(\varepsilon)$ incident to a vertex $\kappa_u(\alpha)$ \emph{corresponds} to the set $L_\alpha(\varepsilon) \subseteq E(u)$, an edge $\kappa_v(\varepsilon)$ incident to $\kappa_v(\alpha)$ corresponds to $\varphi_{uv}(L_\alpha(\varepsilon)) \subseteq E(v)$, and every other edge corresponds to itself.
  By the definition of $\mathcal B'$, every block representative of a vertex $x \in \{\kappa_u(\alpha), \kappa_v(\alpha)\}$ arises from a block representative $\hat B$ of $o(x)$ that intersects the corresponding sets of at least two edges incident to $x$, and it consists of exactly the edges incident to $x$ whose corresponding sets intersect $\hat B$.
  Recall that this block representative $\hat B$ is unique, as $u$ satisfies the single parallel-block property.
  For a block representative $B$ of a vertex $x$ of $H'$, we let $\hat B$ denote this block representative of $o(x)$, where $\hat B \coloneqq B$ if $x$ belongs to neither $T_u$ nor $T_v$.

  \begin{figure}
    \centering
    \begin{subfigure}[t]{0.48\textwidth}
      \centering
      \includegraphics[page=1]{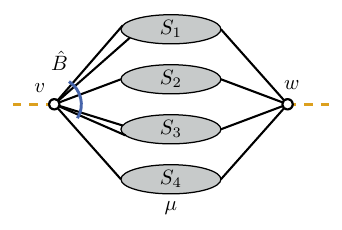}
      \caption{}
    \end{subfigure}
    \hfill
    \begin{subfigure}[t]{0.48\textwidth}
      \centering
      \includegraphics[page=2]{figures/propagateStems}
      \caption{}
    \end{subfigure}
    \caption{\Cref{it:ppqPairs,it:ppqParallels} of \Cref{cl:propagateStems} for a vertex $\kappa_v(\alpha)$ of $T_v$ and a parallel $\mu$ of $H$ with poles $v$ and $w$.
      \textbf{(a)}~The split components $S_1, \dots, S_4$ of $\mu$ (gray) and a block representative $\hat B$ of $v$ (blue) with $\delta_\mu(\hat B) = \{S_1, S_2, S_3\}$.
      \textbf{(b)}~In $H'$, the vertex $v$ is replaced by $T_v$, of which only $\kappa_v(\alpha)$ and its subtrees are shown.
      As $T_v$ is a copy of the embedding tree of $u$, one of these subtrees leads to both~$S_1$ and $S_2$, which thus merge into a single split component $\zeta(S_1) = \zeta(S_2)$ of the parallel $\mu'$ with poles $\kappa_v(\alpha)$ and $w$ (shaded).
      The block representative $B$ of $\kappa_v(\alpha)$ consists of the two edges whose subtrees contain edges of $\hat B$, and $\delta_{\mu'}(B) = \zeta(\delta_\mu(\hat B)) = \{\zeta(S_1), \zeta(S_3)\}$.}
    \label{fig:propagateStems}
  \end{figure}

  Using these correspondences, we derive the following properties of $H'$ from those of $H$.
  Intuitively, every parallel of $H'$ whose poles stem from distinct vertices of $H$ corresponds to a parallel of $H$, except that the subtrees of $T_u$ and $T_v$ may merge some of its split components; see \Cref{fig:propagateStems}.

  \begin{claim}
    \label{cl:propagateStems}
    The split components, parallels, and block representatives of $H'$ satisfy the following properties.
    \begin{enumerate}
      \item\label{it:ppqSplit} Every vertex of $T_u$ is a block-vertex, and the edges of every block representative of a vertex of $T_v$ belong to a single split component of this vertex.
      Every vertex of $H'$ that belongs to neither $T_u$ nor $T_v$ has the same split components and block representatives as in $H$.
      \item\label{it:ppqPairs} Let $x \neq y$ be vertices of the same connected component of $H'$ with $o(x) \neq o(y)$.
      Then every split component $A$ of $\{o(x), o(y)\}$ in $H$ is contained in a split component $\zeta(A)$ of $\{x, y\}$ in $H'$, and an edge incident to $x$ or $y$ belongs to the split component of $\{x, y\}$ that contains its corresponding set.
      \item\label{it:ppqParallels} Let $\mu'$ be a parallel of $H'$ with poles $x$ and $y$ such that $o(x) \neq o(y)$.
      Then $o(x)$ and $o(y)$ are the poles of a parallel $\mu$ of $H$, and we say that $\mu'$ \emph{stems} from $\mu$.
      For every block representative $B$ of $x$ or $y$ with $|\delta_{\mu'}(B)| \geq 2$, we have $\delta_{\mu'}(B) = \zeta(\delta_\mu(\hat B))$.
    \end{enumerate}
  \end{claim}
  \begin{claimproof}
    For \Cref{it:ppqSplit}, the vertices of $T_u$ are block-vertices, as $u$ is a block-vertex.
    The edges of a block representative $B_x$ of a vertex $x$ of $T_v$ lead to subtrees of $T_v - x$ that contain leaves of $\hat B_x$, which belongs to a single split component of $v$ by \Cref{inv:singleBlock}.
    All other vertices keep their block representatives, and they keep their split components, as $T_u$ and $T_v$ are connected.

    For \Cref{it:ppqPairs}, every path of $H - \{o(x), o(y)\}$ that passes through $u$ or $v$ yields a path of $H' - \{x, y\}$ via the connected tree $T_u$ or $T_v$.
    Moreover, if $x = \kappa_u(\alpha)$, then the edge $\kappa_u(\varepsilon)$ is connected to the leaves $L_\alpha(\varepsilon)$ via $T_u - x$, and analogously for $T_v$.

    For \Cref{it:ppqParallels}, note that $T_u$ only connects split components of $\{o(x), o(y)\}$ with edges incident to $u$, which coincide unless $u \in \{o(x), o(y)\}$, and analogously for $T_v$.
    Hence, any two such split components that are consecutive along a path in a split component of $\{x, y\}$ have edges incident to a common vertex of $\{o(x), o(y)\}$.
    As every split component of $\mathcal S_{\mu'}$ has edges incident to both $x$ and $y$, it contains a split component of $\{o(x), o(y)\}$ with edges incident to both $o(x)$ and $o(y)$, and thus $o(x)$ and $o(y)$ are the poles of a parallel $\mu$ of $H$.
    Let $B$ be a block representative of $x$, where the case of $y$ is symmetric.
    By \Cref{inv:singleBlock}, $\hat B$ lies in a single split component $Y$ of $o(x)$.
    If $Y$ contains $o(y)$, every split component of $\{o(x), o(y)\}$ that contains an edge of $\hat B$ lies in $Y$ and thus also has edges incident to $o(y)$, i.e., it belongs to $\mathcal S_\mu$.
    \Cref{it:ppqPairs} then yields $\delta_{\mu'}(B) = \zeta(\delta_\mu(\hat B))$.
    Otherwise, we have $\delta_\mu(\hat B) = \emptyset$, and the edges of $B$ are connected via $Y$ in $H' - \{x, y\}$, which yields $|\delta_{\mu'}(B)| \leq 1$.
  \end{claimproof}

  Parallels whose poles $x$ and $y$ satisfy $o(x) = o(y)$ are handled by the following claim.

  \begin{figure}
    \centering
    \includegraphics{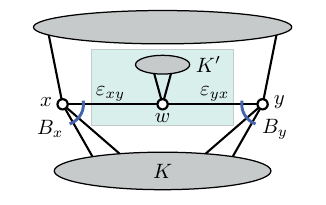}
    \caption{The situation of \Cref{cl:newParallels}, where $x$, $w$, and $y$ form the path between $x$ and $y$ in $T_v$, and every other edge incident to one of them stands for a subtree of $T_v$.
      The gray ellipses are the parts of the split components of $v$ in $H$ that these subtrees lead to, where the leaves of $\varphi_{uv}(B)$ belong to the bottom one.
      The pair $\{x, y\}$ has three split components with edges incident to both $x$ and $y$, namely $K$, $K'$ (shaded), and the top one.
      The block representatives $B_x$ and $B_y$ (blue arcs) have edges in exactly $K$ and $K'$.}
    \label{fig:newParallels}
  \end{figure}

  \begin{claim}
    \label{cl:newParallels}
    The pairs of vertices of $T_u$ and of $T_v$ satisfy the following properties.
    \begin{enumerate}
      \item\label{it:npTu} A pair of vertices of $T_u$ has at most two split components.
      \item\label{it:npBlock} Let $x \neq y$ be P-vertices of $T_v$ and let $B_x \in \mathcal B'_x$.
      Then the edges of $B_x$ belong to at most two split components of $\{x, y\}$.
      \item\label{it:npParallel} If, in addition, $x$ and $y$ are the poles of a parallel $\mu'$ with $|\delta_{\mu'}(B_x)| = 2$, then there is a block representative $B_y \in \mathcal B'_y$ with $\delta_{\mu'}(B_y) = \delta_{\mu'}(B_x)$.
    \end{enumerate}
  \end{claim}
  \begin{claimproof}
    For \Cref{it:npTu}, let $x$ and $y$ be vertices of $T_u$ and let $C_u$ denote the connected component of $H$ that contains $u$.
As $u$ is a block-vertex, $C_u - u$ is connected.
    Hence, all edges other than the edge $xy$ (if it exists) belong to a single split component of $\{x, y\}$, and thus $\{x, y\}$ has at most two split components.

    For \Cref{it:npBlock}, let $x$ and $y$ be vertices of $T_v$, let $\alpha$ and $\beta$ be such that $x = \kappa_v(\alpha)$ and $y = \kappa_v(\beta)$, and let $\hat B_x = \varphi_{uv}(B)$ for $B \in \mathcal B_u$; see \Cref{fig:newParallels}.
    By \Cref{inv:singleBlock}, $\varphi_{uv}(B)$ belongs to a single split component of $v$.
    Let $\varepsilon_{xy}$ and $\varepsilon_{yx}$ denote the edges of $T_v$ incident to $x$ and $y$ on the path between $x$ and $y$.
    The edges of $B_x \setminus \{\varepsilon_{xy}\}$ lead to subtrees of $T_v - x$ that contain leaves of $\varphi_{uv}(B)$, which are connected in $H - v$, and thus belong to a single split component~$K$ of $\{x, y\}$.
    Hence, the edges of $B_x$ belong to $K$ and possibly to the split component $K'$ that contains $\varepsilon_{xy}$.
    Note that $K'$ also contains $\varepsilon_{yx}$, and that $K'$ contains the inner vertices of the path between $x$ and $y$ and their subtrees, or $K' = \{xy\}$.

    For \Cref{it:npParallel}, let $x$ and $y$ be the poles of a parallel $\mu'$ with $|\delta_{\mu'}(B_x)| = 2$, i.e., $\delta_{\mu'}(B_x) = \{K, K'\}$ with $K \neq K'$ by the above; see \Cref{fig:newParallels}.
    Then $\varepsilon_{xy} \in B_x$, i.e., the subtree of $\varepsilon_{xy}$ contains a leaf of $\varphi_{uv}(B)$.
    As the leaves of $\varphi_{uv}(B)$ are connected in $H - v$ and $K \neq K'$, no such leaf belongs to $K'$, and this leaf thus lies in a subtree of $y$ that does not contain $x$.
    Moreover, the subtree of $\varepsilon_{yx}$ contains the leaves of $\varphi_{uv}(B)$ in the subtrees of $x$ that do not contain $y$, which exist as $|B_x| \geq 2$.
    Hence, $y$ has a block representative $B_y$ with $\hat B_y = \varphi_{uv}(B)$ and $\varepsilon_{yx} \in B_y$, and, by the same argument as above, $\delta_{\mu'}(B_y) = \{K, K'\}$.
  \end{claimproof}

  \proofsubparagraph{\Cref{inv:singleBlock}.}
  This follows directly from \Cref{cl:propagateStems}~(\ref{it:ppqSplit}).

  \proofsubparagraph{\Cref{inv:partialConstraints}.}
  Consider a new partial constraint $\kappa_u(R^\alpha) \in \mc R_\alpha$ for $R \in \mc R_\rho$.
  As $L(\kappa_u(R^\alpha)) = \kappa_u(\xi_\alpha(L(R)))$ and $L(R) = B_R$ or $L(R) = B_R \cup \{\ell_R\}$, we have $\kappa_u(\xi_\alpha(B_R)) \subseteq L(\kappa_u(R^\alpha))$ and $|L(\kappa_u(R^\alpha)) \setminus \kappa_u(\xi_\alpha(B_R))| \leq 1$.
  As $|L(\kappa_u(R^\alpha))| \geq 3$, this yields $|\xi_\alpha(B_R)| \geq 2$, and thus $\kappa_u(\xi_\alpha(B_R))$ is a block representative of $\kappa_u(\alpha)$.

  \proofsubparagraph{\Cref{inv:pipestructure}.}
  Consider a new pipe $\rho_\alpha$.
  As noted above, $\mathcal B'(\rho_\alpha)$ contains at most one block representative, and thus $\rho_\alpha$ satisfies the first case.
  By \Cref{cl:propagateStems}~(\ref{it:ppqSplit}), every other pipe matches vertices that keep their split components and block representatives.
  By \Cref{cl:propagateStems}~(\ref{it:ppqParallels}), every parallel with such a pole $w$ stems from a parallel $\mu$ with pole $w$, and $|\delta_{\mu'}(B)| \geq 2$ implies $|\delta_\mu(B)| \geq 2$ for $B \in \mathcal B_w$.
  Hence, the single parallel-block property is preserved, and \Cref{inv:pipestructure} remains satisfied.

  \proofsubparagraph{\Cref{inv:terminal}.}
  Recall that C-vertices are replaced with wheels when computing SPQR-trees, and thus the poles of every parallel are P-vertices.
  Note that a P-vertex $x$ of $H'$ is matched if and only if $o(x)$ is matched.
  Hence, \Cref{inv:terminal} holds for every parallel that stems from a parallel of $H$ by \Cref{cl:propagateStems}~(\ref{it:ppqParallels}), and every other parallel has two P-vertices of $T_v$ as poles by \Cref{cl:newParallels}~(\ref{it:npTu}), which are matched.

  \proofsubparagraph{\Cref{inv:parallelBlocks}.}
  First consider a parallel $\mu'$ with poles $x$ and $y$ that stems from a parallel $\mu$, and let $B_x \in \mathcal B'_x$ with $\delta_{\mu'}(B_x) = X$ and $|X| \geq 2$.
  By \Cref{cl:propagateStems}~(\ref{it:ppqParallels}), we have $\zeta(\delta_\mu(\hat B_x)) = X$ and thus $|\delta_\mu(\hat B_x)| \geq 2$.
  By \Cref{inv:parallelBlocks} for $\mu$, there is a block representative $\hat B_y$ of $o(y)$ with $\delta_\mu(\hat B_y) = \delta_\mu(\hat B_x)$.
  By \Cref{cl:propagateStems}~(\ref{it:ppqPairs}), the edges of $y$ whose corresponding sets intersect $\hat B_y$ belong to the at least two split components of $X$, and thus form a block representative $B_y$ of $y$ with $\delta_{\mu'}(B_y) = \zeta(\delta_\mu(\hat B_y)) = X$.
  For all other parallels, \Cref{inv:parallelBlocks} holds by \Cref{cl:newParallels}~(\ref{it:npBlock}) and~(\ref{it:npParallel}).

  \proofsubparagraph{\Cref{inv:sync}.}
  Consider a P-node synchronization $\omega$ of $\mathcal I$ that involves a P-node $\nu$ of a partial constraint $R \in \mc R_\rho$.
  By \Cref{inv:sync}, we have $L(R) = B_R \cup \{\ell\}$, and $\nu$ is adjacent to the leaf $\ell$.
  Let $\nu'$ be the P-node of $\kappa_u(R^\alpha)$ that replaces $\nu$, where $\alpha$ is the node from \Cref{lm:correspondingPNode}.
  As the subtree of $\nu$ that contains $\ell$ only contains the leaf $\ell$, \Cref{lm:correspondingPNode}~(\ref{it:cpnSubtree}) yields that the edge $\varepsilon_\ell$ incident to $\alpha$ with $\ell \in L_\alpha(\varepsilon_\ell)$ satisfies $L_\alpha(\varepsilon_\ell) \cap L(R) = \{\ell\}$.
  Hence, $L(\kappa_u(R^\alpha)) = \kappa_u(\xi_\alpha(B_R)) \cup \{\kappa_u(\varepsilon_\ell)\}$, where $\kappa_u(\xi_\alpha(B_R))$ is the block representative of $\kappa_u(\alpha)$ as shown above, and $\nu'$ is adjacent to the leaf $\kappa_u(\varepsilon_\ell)$.
  Thus, every P-node synchronization of $\mathcal I'$ is block-local.
  Let $\mc X'$ denote the P-node synchronizations of $\mathcal I'$.
  Both directions of the above equivalence proof of $\mathcal I$ and $\mathcal I'$ use $\mc X$ and $\mc X'$ only in their last step, and thus also apply to $\mathcal I - \mc X$ and $\mathcal I' - \mc X'$ while preserving the rotations of corresponding P-nodes.
  Hence, \Cref{inv:sync} remains satisfied.

  \proofsubparagraph{\Cref{inv:toroidal}.}
  Consider a circular rope $\mathcal T' = a_1, b_1, \dots, a_k, b_k$ of $\mathcal I'$ and $B \in \mathcal B'_{a_1}$ with $|\Sigma_B(\mathcal T')| > 2$.
  As $(\mathcal I', \mathcal B')$ satisfies \Cref{inv:singleBlock,inv:parallelBlocks} as shown above, \Cref{lm:carriedStrands} yields, for every $m \in [k]$, a block representative of $a_m$ with edges in at least three split components of $X_m(\mathcal T')$, and thus $o(a_m) \neq o(b_m)$ by \Cref{cl:newParallels}~(\ref{it:npTu}) and~(\ref{it:npBlock}).
  Hence, replacing every vertex $w$ of $\mathcal T'$ with $o(w)$ yields a circular rope $\mathcal T$ of $\mathcal I$, where every pipe $\rho_\alpha$ is replaced with $\rho$.
  By \Cref{cl:propagateStems}~(\ref{it:ppqPairs}), for every $m \in [k]$, every split component $A$ of $X_m(\mathcal T)$ is contained in the split component $\zeta(A)$ of $X_m(\mathcal T')$, and $A \simt A'$ implies $\zeta(A) \sim_{\mathcal T'} \zeta(A')$, as $\varphi_\alpha$ maps an edge corresponding to a set $Y$ to an edge corresponding to $\varphi_{uv}(Y)$.
  Hence, $A \equivt A'$ implies $\zeta(A) \equiv_{\mathcal T'} \zeta(A')$.
 
  As $|\Sigma_B(\mathcal T')| > 2$, three split components of $X_1(\mathcal T')$ that contain edges of $B$ belong to distinct classes of $\equiv_{\mathcal T'}$.
  Each of them contains an edge of $B$, whose corresponding set contains an edge of $\hat B$, and thus, by \Cref{cl:propagateStems}~(\ref{it:ppqPairs}), it contains the split component of $X_1(\mathcal T)$ that contains this edge.
  As $A \equivt A'$ implies $\zeta(A) \equiv_{\mathcal T'} \zeta(A')$, these three split components of $X_1(\mathcal T)$ belong to distinct classes of $\equivt$.
  By \Cref{lm:carriedStrands}, $|\Sigma_{\hat B}(\mathcal T)| \geq 3$, and \Cref{inv:toroidal} for~$\mathcal T$ yields an edge $e$ incident to $o(b_k)$ such that $\mathcal S^k_{\mathcal T}(e) \equivt \mathcal S^1_{\mathcal T}(\varphi(e))$, where $\varphi$ denotes the bijection of the closing pipe of $\mathcal T$.
  Let $e'$ be the edge incident to $b_k$ whose corresponding set contains $e$.
  Then the edge $\varphi'(e')$ of $a_1$, where $\varphi'$ denotes the bijection of the closing pipe of~$\mathcal T'$, corresponds to a set that contains $\varphi(e)$, and we obtain $\mathcal S^k_{\mathcal T'}(e') \equiv_{\mathcal T'} \mathcal S^1_{\mathcal T'}(\varphi'(e'))$.
\end{proof}

\subsection{Solving Pipe-Free Instances}
\label{sec:pipeFree}

Once all pipes have been removed, the remaining instance can be solved efficiently.
Let $\mathcal I = (H, \psi, \emptyset, \mc C, \mc X)$ be an instance of \CSyncPlanShort without pipes.
As every partial constraint belongs to a pipe, $\mathcal I$ contains no partial constraints, and thus $\mc X = \emptyset$, as P-node synchronizations only involve P-nodes of partial constraints.
Moreover, as the variables of removed C-nodes are eliminated, $\mc C$ only contains equations and inequations between the flips of C-vertices.
Hence, a planar embedding of $H$ is a solution of $\mathcal I$ if and only if every C-vertex~$c$ has rotation $\psi(c)$ or $\overline{\psi(c)}$ and the flips of the C-vertices satisfy $\mc C$.
This is exactly a pipe-free instance of \SyncPlan, except that $\mc C$ may also contain inequations, whereas the Q-constraints of \SyncPlan only require Q-vertices to be flipped equally.
We turn every C-vertex of degree at most~2 into a P-vertex, as its rotation is unique, but we keep its variable in $\mc C$ together with all equations that involve it.

\begin{lemma}
  \label{lm:pipeFree}
  An instance of \CSyncPlanShort without pipes can be solved in linear time.
\end{lemma}
\begin{proof}
  We follow the proof of Bläsius et al.\ for \SyncPlan~\cite[Lemma~3.6]{Blaesius23}.
  We compute the SPQR-trees of the blocks of $H$, where we replace C-vertices with wheels as usual, and we reject the instance if the resulting graph is not planar.
  Every wheel is contained in a single rigid, and the rotation of the corresponding C-vertex is determined by the flip of this rigid.
  The planar embeddings of the resulting graph are obtained by choosing the flips of all rigids and the orders of the virtual edges of all parallels independently.
  We thus construct an instance of 2-SAT with the variables of $\mc C$ and a variable for the flip of every rigid.
  For every C-vertex, we add the clauses that synchronize its flip with the flip of its rigid, and, for every equation or inequation of $\mc C$, we add the two clauses that express it.
  This instance has linear size and can be solved in linear time, and its solutions correspond to the solutions of $\mathcal I$ as in~\cite[Lemma~3.6]{Blaesius23}.
\end{proof}

\subsection{Finding a Reduced Instance}
\label{sec:reduced}

We call an annotated instance \emph{reduced} if no standard operation can be applied to it.
Our algorithm applies the standard operations exhaustively and then solves the resulting instance using \Cref{lm:pipeFree}.

\begin{lemma}
  \label{lm:reduced}
  A well-formed annotated instance is reduced if and only if it contains no pipes.
\end{lemma}
\begin{proof}
  The operations are applicable under the same conditions as in \SyncPlan, except that we apply \texttt{PropagatePQ} only to block-vertices that satisfy the single parallel-block property.
  However, by \Cref{prop:propagateOtherSide}, if a matched block-vertex with a non-trivial embedding tree does not satisfy this property, then the other endpoint of its pipe is a block-vertex with a non-trivial embedding tree that does.
  Moreover, whenever \texttt{SimplifyMatching} is applicable, its transitive or its toroidal case applies, as the terminal case does not occur by \Cref{inv:terminal}.
  The statement thus follows from the proof of~\cite[Lemma~3.5]{Blaesius23}.
\end{proof}

\begin{theorem}
  \label{thm:csyncplan}
  A well-formed annotated instance \acspi of \CSyncPlanShort can be solved in polynomial time.
\end{theorem}
\begin{proof}
  Let $\mathcal I = \cspi$.
  We exhaustively apply the standard operations together with \texttt{ConvertSmall}, each of which yields an equivalent well-formed annotated instance by \Cref{lm:convertSmall,lm:toroidal,lm:transitive,lm:encapsulateAndJoin,lm:propagatePQ}.
  As they change $H$ and $\mc P$ exactly like their counterparts in \SyncPlan, the potential function of Bläsius et al.\ shows that we apply $O(m)$ standard operations, where $m$ is the number of edges of $H$, and that the graph of every intermediate instance has polynomial size~\cite[Lemmas~3.8 and~3.9 and Theorem~3.10]{Blaesius23}.

  It remains to bound the size of the partial constraints and synchronization constraints.
  Recall that no two partial constraints of a pipe have the same set of leaves after every standard operation.
  By \Cref{inv:partialConstraints}, the leaves of a partial constraint at a vertex $x$ consist of a block representative and at most one further edge, and thus, as the block representatives of $x$ are disjoint, $x$ has $O(\deg(x)^2)$ partial constraints, each of size $O(\deg(x))$.
  The binary constraint system has a variable for every C-vertex and every C-node of a partial constraint, and it contains at most one constraint for every pair of variables, as we otherwise either remove a duplicate or report a no-instance, and $\mc X$ has polynomial size by \Cref{prop:syncProperties}.
  Hence, every intermediate instance has polynomial size, and every standard operation takes polynomial time.
  By \Cref{lm:reduced}, the final instance contains no pipes and can be solved by \Cref{lm:pipeFree}.
\end{proof}

Combining this with the reduction from \SEFE, we obtain the following.

\begin{theorem}
  \label{thm:sefe}
  \SEFE can be solved in polynomial time.
\end{theorem}
\begin{proof}
  Let $I$ be an instance of \SEFE.
  By \Cref{lm:CCR2}, we can compute an equivalent instance $\mathrm{CCR}^*(I)$ of \CCR in polynomial time, and, by \Cref{lm:cspEquivalence}, the instance $\mathrm{Sync}(I) = \mathrm{Sync}(\mathrm{CCR}^*(I))$ of \CSyncPlanShort, which is computed in polynomial time, is equivalent to it.
  By \Cref{lm:initialWellFormed}, $(\mathrm{Sync}(I), \mathcal B)$ is a well-formed annotated instance, which can thus be solved in polynomial time by \Cref{thm:csyncplan}.
\end{proof}

\section{Running Time}
\label{sec:runningTime}
In this section, we show how our algorithm can be implemented to run in $O(n^3)$ time, where $n$ denotes the number of vertices of the given instance of \SEFE.
As we can reject the instance in linear time if $\G1$ or $\G2$ is not planar, we may assume that it has $O(n)$ edges.
We first consider the reduction from \SEFE to a well-formed annotated instance of \CSyncPlanShort.
To solve this instance in cubic time, we need it to have size $O(n^2)$, including its partial constraints and synchronization constraints.
To this end, we show that a linear number of common-face constraints suffices in the reduction, each of which yields constraints of linear size.
Subsequently, we show that we can solve the annotated instance in $O(n^3)$ time.

\subsection{The Reduction}
\label{sec:rtReduction}

Let $I$ be an instance of \SEFE.
Recall that $I$ admits a simultaneous embedding if and only if the simultaneous graphs induced by the blocks of its union graph do~\cite[Lemma~1]{BlasiusKR18}.
These blocks can be computed in linear time and have total size $O(n)$, and we may thus assume that the union graph of $I$ is biconnected.
We now go through the steps of the reduction in order.

\subparagraph{Preprocessing (\Cref{sec:preprocessing}).}
In the proof of \Cref{lm:preprocessing}, making $I$ tidy and exclusive-connected adds $O(n)$ vertices and edges, each of them in $O(n)$ time.
Afterwards, every split of a vertex decreases the sum $\sum_{u} \max(\deg_{\GU}(u) - 3, 0) \in O(n)$ by 1, and there are thus $O(n)$ splits.
For each of them, the block-cut trees of \G1, \G2, and the shared components yield the relations $\equiv_v$ of all vertices $v$ and the split components $S(A)$, and the connected components of $\GU - S(A)$ yield the class $K$ along which we split.
A split thus takes $O(n)$ time, and the whole preprocessing takes $O(n^2)$ time and yields an instance of size $O(n)$.

\subparagraph{Common-face constraints (\Cref{sec:commonFace}).}
For every shared component $C$ and $i \in \{1,2\}$, a breadth-first search in \G{i} that starts at all vertices of $C$ reaches every other shared component~$H$ for the first time via a path that we choose as its fixation path.
As there are $O(n)$ shared components, we obtain the $O(n^2)$ constraints of $\mc F_I$ in $O(n^2)$ time.
We do not need all of them.
Recall from the proof of \Cref{lm:fixationEdges} that every vertex of a fixation pair with respect to $C$ is incident to only one face of $\EmbI[C]$.
For these vertices, sharing a face is thus transitive.
Consider the graph on the vertices of $C$ whose edges are the constraints of $\mc F_I$ in~$C$.
It suffices to keep the constraints that form a spanning forest of this graph, which leaves $O(n)$ constraints over all shared components.

The normalization of \Cref{lm:normalization} removes $O(n)$ bridges.
Each removal finds $v$, $C_v$, and $C_w$ in $O(n)$ time and replaces the crossing constraints in time linear in the total size of all constraints.
This total size is in $O(n)$ initially and grows by at most two with every removal, as $F_v$ and $F_w$ only add $v$ and $w$ to the vertices of the crossing constraints.
The normalization therefore takes $O(n^2)$ time.

\Cref{lm:decompose} replaces a constraint $F$ that does not lie in a single block by all pairs of its vertices that do not belong to a common block, which may be quadratically many.
Again, we do not need all of them.
Let $x_1, x_2 \in F$ be two vertices that do not belong to a common block, let $c$ be a cutvertex that separates them, and let $S_1$ and $S_2$ be the split components of~$c$ that contain $x_1$ and $x_2$, respectively.
We only keep the pairs that contain $x_1$ or $x_2$.
To see that this suffices, assume that the two vertices of each of these pairs share a face.
As shown in the proof of \Cref{lm:decompose}, the face $f$ shared by $x_1$ and $x_2$ is the only face that is incident to vertices of both $S_1 - c$ and $S_2 - c$, and it is also incident to $c$.
Now consider a vertex $y \in F \setminus \{x_1, x_2, c\}$.
If~$y$ lies in $S_1$, the face that it shares with $x_2$ is $f$, and the case that~$y$ lies in $S_2$ is symmetric.
Otherwise, $x_1$, $x_2$, and $y$ lie in three distinct split components of $c$ and pairwise share a face, and the proof of \Cref{lm:decompose} shows that these three faces coincide.
Hence, $f$ is incident to all vertices of $F$.
As the block-cut tree of a shared component tells us in constant time whether two of its vertices belong to a common block, we can replace~$F$ by these at most $2|F|$ pairs in $O(|F|^2)$ time.
This sums to $O(n^2)$ time and leaves $O(n)$ constraints.

\subparagraph{Partial constraints (\Cref{sec:partialConstraints,sec:ccr}).}
For each of the remaining constraints $F$, the block-cut tree yields the blocks $B_1, \dots, B_k$ and the cutvertices $c_1, \dots, c_{k-1}$ in $O(n)$ time.
For the gap property, every cutvertex $c_i$ receives two partial constraints with $|E_{B''}(c_i)| + 1$ leaves for every further block $B''$ incident to $c_i$, and $\mc T^1_F$ and $\mc X^1_F$ thus have total size $O(\sum_i \deg(c_i)) \subseteq O(n)$.
For the face property, the SPQR-tree of $U + s$ can be computed in $O(n)$ time~\cite{Gutwenger00}, and so can the embedding trees of all of its vertices, as every node of the SPQR-tree only contributes to the embedding trees of the vertices of its skeleton~\cite{Blaesius16}.
Every vertex of $U$ then receives at most two projections of its embedding tree, and $\mc T^2_F$, $\mc C_F$, and $\mc X^2_F$ thus also have size $O(n)$ and can be computed in $O(n)$ time.
Over all $O(n)$ constraints, we obtain an instance of \CCR in $O(n^2)$ time and with size $O(n^2)$.
The corresponding instance of \CSyncPlanShort (\Cref{sec:csp}) and its initial annotation (\Cref{sec:invariants}) can be computed in time linear in this size, and its graph $\G1 + \G2$ has $O(n)$ edges.

Note that we use fewer common-face constraints than in \Cref{sec:relPos}.
However, the proof of \Cref{lm:CCR2} considers every common-face constraint separately, and the initialization proofs of the invariants depend on the common-face constraints only via the properties stated in \Cref{lm:CCR2}.
The resulting annotated instance is therefore well-formed, and it is equivalent to~$I$ by \Cref{lm:ccrEquivalence,lm:cspEquivalence}.

\subsection{Solving Annotated Instances}
\label{sec:rtAnnotated}

Let \acspi with $\mc I = \cspi$ be the well-formed annotated instance obtained in \Cref{sec:rtReduction}.
Its graph $H$ has $O(n)$ edges, and its partial constraints and synchronization constraints have total size $O(n^2)$.
As our standard operations change $H$ and $\mc P$ exactly like their counterparts in \SyncPlan, the analysis of Bläsius et al.\ shows that we apply $O(n)$ standard operations, and that each of them changes $H$ and $\mc P$ in $O(n)$ time, including the computation of the embedding trees that it requires~\cite[Lemmas~3.8 and~3.9 and Theorem~3.10]{Blaesius23}.
\texttt{ConvertSmall} changes $H$ and $\mc P$ in constant time and is applied at most once to every vertex, and thus $O(n)$ times, as the standard operations create $O(n)$ vertices in total.
Our operations additionally use the split components of the matched vertices that they involve and the parallels with these vertices as poles, which can be computed in $O(n)$ time as well, as every connected component of $H$ has $O(n)$ edges throughout.
Moreover, no operation creates a pipe of larger degree than the pipe that it is applied to, and hence every pipe has degree $O(n)$.
It remains to bound the time spent on the partial constraints and the synchronization constraints.
We argue that this is $O(n^2)$ time per operation, except for two steps that concern the P-node synchronizations, which we bound over all operations together.

\subparagraph{Partial constraints.}
Consider a pipe $\rho$ of degree $d$ with anchor $u$.
By \Cref{inv:partialConstraints}, the leaves of every partial constraint $R \in \mc R_\rho$ consist of its block representative $B_R$ and at most one further edge incident to $u$.
Recall that, after every standard operation, no two partial constraints of $\rho$ have the same set of leaves.
For every block representative $B \in \mc B_u$, the pipe $\rho$ thus has at most $d + 1$ partial constraints $R$ with $B_R = B$, each with at most $|B| + 1$ leaves.
As the block representatives of $u$ are disjoint and the size of a PC-tree is linear in the number of its leaves, the partial constraints of $\rho$ have total size $O(d^2) \subseteq O(n^2)$.

Apart from the refinements discussed below, every standard operation and every application of \texttt{ConvertSmall} handles each partial constraint $R$ of the pipes that it is applied to, and each partial constraint that it creates from $R$, a constant number of times in $O(|L(R)|)$ time.
In addition, it spends $O(n)$ time for every block representative of these pipes, e.g., to find the switch-sequences in \texttt{EncapsulateAndJoin}.
This relies on two standard techniques~\cite{BlasiusKR18,MunchRS24}.
A bucket sort finds the partial constraints with the same set of leaves, to which we apply \texttt{UnifyPartialConstraints}.
Moreover, in \texttt{PropagatePQ}, we can compute the projections~$\mc T_u\vert_{L(R)}$ for all $R \in \mc R_\rho$ in time linear in their total size using lowest common ancestor queries on~$\mc T_u$~\cite{HarelT84}, and the localized partial constraints of $R$ have $O(|L(R)|)$ leaves in total.

\subparagraph{Synchronization constraints.}
We store the binary constraint system $\mc C$ as a list of equations and inequations and never eliminate a variable, i.e., the variables of removed C-nodes also appear in the instance of 2-SAT in the proof of \Cref{lm:pipeFree}.
Replacing a variable $y$ by a variable $z$ or by its negation then only adds $y = z$ or $y \neq z$ to the list, and instead of negating the variable of a C-node, we reverse its default rotation.

Similarly, we do not store the transitively closed set $\mc X$ explicitly.
We call a P-node \emph{synchronized} if it is involved in a P-node synchronization.
By \Cref{inv:sync}, a partial constraint~$R$ has at most one synchronized P-node, namely the node adjacent to the leaf of $L(R) \setminus B_R$.
By \Cref{prop:syncProperties}, the synchronized P-nodes are partitioned into \emph{synchronization classes} such that two of them are synchronized with each other if and only if they belong to the same class, and all P-nodes of a class $\mc Q$ have the same degree $d_{\mc Q}$.
Instead of storing the P-node synchronizations within $\mc Q$ pairwise, we synchronize every P-node of $\mc Q$ with a single \emph{abstract P-node} of degree $d_{\mc Q}$, whose incident edges we call \emph{slots}, i.e., for every P-node of $\mc Q$, we store a bijection from its incident edges to the slots and a bit for the parity.
By \Cref{prop:syncProperties}, $\mc Q$ contains further P-node synchronizations only if one, and thus every, P-node of $\mc Q$ has a self-synchronization.
In this case, we additionally store a self-synchronization of the abstract P-node, from which, together with the synchronizations via the abstract P-node, all synchronizations within $\mc Q$ follow by transitivity.
This representation has size linear in the total degree of the synchronized P-nodes, and it can be computed from the given P-node synchronizations in $O(n^2)$ time, including the checks described before \Cref{prop:syncProperties}.

Most changes that the operations make to $\mc X$ are local in this representation.
Removing a P-node from its class, or toggling the parity of all its synchronizations as when changing an anchor, takes constant time.
When \texttt{PropagatePQ} replaces a P-node $\nu$ in all P-node synchronizations by the P-node of a localized partial constraint that stems from $\nu$, the new node takes over the bit and the bijection of $\nu$ in $O(d_{\mc Q})$ time.
The two exceptions are \texttt{MakeRestrictionExplicit}, which propagates a refinement to a whole synchronization class, and \texttt{UnifyPartialConstraints}, which may merge two classes.
Both can be expensive, and we therefore bound their running time over all operations together in the following.

\subparagraph{Propagating refinements.}
Consider an application of \texttt{MakeRestrictionExplicit} to a partial constraint $R$ with an implicit refinement $R'$, and recall that every P-node $\mu$ of $R$ corresponds to a subtree $K_\mu$ of $R'$.
We call the application \emph{productive} if $R$ has a synchronized P-node $\mu$ with $K_\mu \neq \mu$.
An application that is not productive only replaces $R$ with $R'$, which takes $O(|L(R)|)$ time.
A productive application additionally replaces every P-node~$\nu$ of the synchronization class $\mc Q$ of $\mu$ by a copy of the refined subtree in $O(\deg(\nu))$ time, and thus takes $O(n \cdot |\mc Q|)$ time in total.
In return, for every $\nu \in \mc Q$, the node that takes over the synchronizations of $\nu$ is a P-node of smaller degree or a C-node, which is no longer synchronized.
Let $D$ denote the total degree of all synchronized P-nodes.
A productive application thus decreases $D$ by at least $|\mc Q|$, i.e., it takes $O(n)$ time for every unit by which~$D$ decreases.
All other steps of the operations only remove synchronized P-nodes or replace them by P-nodes of the same degree, and hence~$D$ never increases.
As $D$ is bounded by the total size of the partial constraints, it is in $O(n^2)$ initially, and all productive applications together take $O(n^3)$ time.

\texttt{UnifyPartialConstraints} applies \texttt{MakeRestrictionExplicit} repeatedly to two partial constraints $R_1$ and $R_2$ with the same set $L$ of leaves, where every iteration computes $R_1 \cap R_2$ and compares it with $R_1$ and $R_2$ in $O(|L|)$ time~\cite{Booth75}.
An application to $R_i$ that is not productive makes $R_i$ equal to $R_1 \cap R_2$ and changes nothing else.
The next application, if there is one, is then to $R_{3-i}$, and if it is not productive either, we have $R_1 = R_2$ afterwards.
Hence, all but at most two of the applications that are not productive are followed by a productive one, whose running time also covers their iteration, as $|L| \in O(n)$.
Apart from the productive applications, unifying $R_1$ and $R_2$ thus takes $O(|L|)$ time.

Once $R_1 = R_2$, identifying their nodes takes $O(|L|)$ time, unless their synchronized P-nodes belong to distinct synchronization classes, which we then have to merge.
To this end, we express the bijections of the P-nodes of one class in terms of the slots of the other class, which takes $O(d_{\mc Q})$ time for each P-node of the former.
A single merge may thus take $O(n^2)$ time, as the total degree of the P-nodes of a class is only bounded by $D \in O(n^2)$.
Moreover, there may be $O(n^2)$ merges, as each of them removes one of the $O(n^2)$ synchronized P-nodes, and merging naively thus only yields a bound of $O(n^4)$.
Instead, we always rewrite the smaller class, where the size of a class also counts the P-nodes that have been removed from it.
Whenever the bijection of a P-node is rewritten, the size of its class then at least doubles.
As the number of synchronized P-nodes is in $O(n^2)$ initially and never increases, every class has size $O(n^2)$, and every bijection is thus rewritten $O(\log n)$ times.
As the bijections have total size $D \in O(n^2)$, all merges together take $O(n^2 \log n) \subseteq O(n^3)$ time.

\subparagraph{Total running time.}
Initially, we apply \texttt{UnifyPartialConstraints} to all pipes after computing the synchronization classes, which takes $O(n^2)$ time apart from productive applications and merges.
Afterwards, each of the $O(n)$ standard operations and applications of \texttt{ConvertSmall} takes $O(n^2)$ time, again apart from productive applications and merges, which take $O(n^3)$ time in total by the above.
Finally, by \Cref{lm:pipeFree}, solving the resulting pipe-free instance takes time linear in its size, which is in $O(n^2)$ for its graph~\cite[Theorem~3.10]{Blaesius23} and bounded by the previous running time for the list of equations and inequations.
Together with the reduction of \Cref{sec:rtReduction}, we obtain our main result.

\thmSefeCubic*

\section{Conclusion}
\label{sec:conclusion}

We have shown that \SEFE can be solved in polynomial time, which settles the complexity of the problem.
As a wide range of constrained planarity problems reduces to \SEFE, this also yields a single polynomial-time algorithm for all problems of \Cref{fig:hierarchy}.
Our algorithm builds on the characterization of Jünger and Schulz~\cite{Juenger09} and, for the first time, handles consistent edge orderings and consistent relative positions together in full generality.
To this end, we expressed consistent relative positions as partial constraints on the edge orderings and synchronized these constraints across different vertices, which yields an instance of \CSyncPlan.
Although this problem is NP-complete in general, the instances that arise from \SEFE remain tractable, as they satisfy a set of invariants that every operation of the \SyncPlan algorithm can be adapted to maintain.

We see two directions for future research.
First, it would be interesting to better understand the instances of \CSyncPlan that stem from \SEFE, which might lead to a structural characterization of the instances of \SEFE that admit a simultaneous embedding.
Some of the notions behind our invariants may be useful for this, in particular ropes, which capture all problematic toroidal cases of the algorithm.
Second, our approach of expressing constraints as partial constraints at the pipes of \SyncPlan and maintaining invariants that keep the operations applicable is not specific to \SEFE, and it would be interesting to see which other constraints on planar embeddings can be handled in this way.

\bibliography{bibliography}

\end{document}